\documentclass[journal]{IEEEtran}
\usepackage{amsmath}
\usepackage{cite}
\usepackage{graphicx}
\usepackage{booktabs}
\usepackage[table,xcdraw]{xcolor}
\usepackage{multirow}
\usepackage{hyperref}
\usepackage{dsfont}
\usepackage{tabularx,booktabs}
\usepackage{lipsum}
\usepackage{ amssymb }
\usepackage{mathrsfs}
\usepackage{xcolor}
\usepackage{stmaryrd}
\usepackage[normalem]{ulem}
\usepackage[labelfont=bf]{caption}
\usepackage{lettrine}
\usepackage{tipa}
\usepackage{subcaption}
\usepackage{array}
\usepackage{siunitx}
\usepackage{listings}
\usepackage{makecell}
\usepackage{tabularx}
\usepackage{graphicx}
\usepackage{amsfonts}
\usepackage{algorithm}
\usepackage{algorithmic}
\usepackage{ esint }
\usepackage{ textcomp }

\usepackage{cuted}
\usepackage{capt-of}

\newcommand{\cmark}{\ensuremath{\checkmark}}

\definecolor{DarkGreen}{RGB}{39,134,39}
\definecolor{Magenta}{RGB}{255,0,255}
\definecolor{PURPLE}{RGB}{121,6,109}

\usepackage{makecell}

\usepackage{pifont} 

\usepackage{bookmark}
\usepackage{threeparttable}

\usepackage{mleftright}
\global\delimitershortfall=5.5pt
\global\delimiterfactor=880
\renewcommand*{\left}{\mleft}
\renewcommand*{\right}{\mright}
\newcommand{\braced}[1]
{ \left( #1 \right) 
    \mskip-1.5mu \vphantom{ \mathop{
       \raisebox{2.5pt}{ \(\left(\displaystyle #1 \right)\) } } }
}

\usepackage{array, tabularx}
\newcolumntype{Y}{>{\centering\arraybackslash}X}

\AtBeginDocument{
    \setlength{\abovedisplayskip}{3pt}
    \setlength{\belowdisplayskip}{3pt}
    \setlength{\abovedisplayshortskip}{2pt}
    \setlength{\belowdisplayshortskip}{2pt}
}

\newcommand{\BaseHW}{\ensuremath{\bullet}}
\newcommand{\BaseSW}{\ensuremath{\blacksquare}}
\newcommand{\MFLHW}{\ensuremath{\blacktriangle}}
\newcommand{\MFLSW}{\ensuremath{\blacklozenge}}
\newcommand{\MFLHH}{\ding{72}}
\newcommand{\ZeroMAPE}{\textemdash}

\begin{document} 
\bstctlcite{IEEEexample:BSTcontrol}
\bstctlcite{IEEEexample:BSTcontrol}
\title{MFL-HLS: \underline{M}ulti-\underline{F}idelity \underline{L}earning for GNN-Based Quality-of-Result Prediction and Design Space Exploration in \underline{H}igh-\underline{L}evel \underline{S}ynthesis}

\markboth{Preprint -- Submitted for Publication (Under Review)}{}


\author{
Pouya Taghipour,~\IEEEmembership{Student Member,~IEEE}, Mahdi Alehdaghi,~\IEEEmembership{Student Member,~IEEE}, Nairouz Mrabah,~\IEEEmembership{Member,~IEEE}, Eric Granger,~\IEEEmembership{Member,~IEEE},
and Yves Blaquière,~\IEEEmembership{Member,~IEEE}
\thanks{
Manuscript received --- ------- ----- ; revised --- --------- -----; accepted --- ------- -----. Date of publication --- ------- -----; date of current version --- ------- -----.

P. Taghipour and Y. Blaquière are affiliated with the Dept. of Electrical Engineering, and M. Alehdaghi, N. Mrabah and E. Granger are associated with the Dept. of Systems Engineering, \'Ecole de technologie sup\'erieure, Canada.
(e-mail: pouya.taghipour.1@ens.etsmtl.ca; mahdi.alehdaghi.1@ens.etsmtl.ca; nairouz.mrabah@gmail.com; eric.granger@etsmtl.ca; yves.blaquiere@etsmtl.ca;)

Digital Object Identifier -.-/------.-.-----.}}
\maketitle 

\begin{abstract}
Graph neural networks (GNNs) have been widely used for high-level synthesis (HLS) quality-of-results (QoR) prediction and design space exploration (DSE). Despite their effectiveness, GNNs alone are limited by message-passing issues like over-smoothing coupled with complexity of HLS graphs. This motivates more expressive learning frameworks that exploit HLS-specific characteristics and complementary information sources. Most state-of-the-art (SOTA) frameworks directly map graph representations to post\nobreakdash-implementation (PIMP) QoR, overlooking valuable cross-stage relationships with lower-fidelity estimates available at the HLS and post-synthesis stages. This paper introduces MFL-HLS\footnote{The code and dataset are available at: \url{https://github.com/pouya-taghipour/MFL-HLS}}, a novel GNN\nobreakdash-based multi\nobreakdash-fidelity learning (MFL) framework that learns cross-stage and cross-metric relationships to improve PIMP QoR prediction and DSE quality. An open-source HLS graph dataset is also introduced, comprising $\sim$29K configurations across 15 HLS designs, with two distinct graph representations and comprehensive QoR annotations across all fidelity stages. Experimental results demonstrate that our best-performing model reduces MAPE on transformed QoR targets by 38.25\%, 26.98\%, and 17.03\% compared with the baseline (without MFL), the best-performing established GNN architecture, and the SOTA GNN\nobreakdash-based HLS framework, respectively, averaged across four resource and three performance metrics. Compared with the HLS tool and the best-performing competing GNN\nobreakdash-based methods, it improves Pareto-optimal configuration recall by 54.0\% and 11.89\%, precision by 8.78\% and 21.60\%, and reduces first-rank Pareto front approximation error by 98.63\% and 57.60\%, respectively.
\end{abstract}
\begin{IEEEkeywords}
Electronic Design Automation, High-Level Synthesis, Domain-Specific Accelerators, Design Space Exploration, Graph Neural Networks, Field-Programmable Gate Arrays.
\end{IEEEkeywords}

\section{Introduction}
\label{Sec_Introduction}
\IEEEPARstart{D}{omain-specific} hardware accelerators (DSAs) based on field-programmable gate arrays (FPGAs) and application-specific integrated circuits (ASICs) have gained widespread adoption across industries in the past decade due to their higher performance and energy efficiency~\cite{peccerillo2022survey, dally2020domain}. However, the complexity of DSA design flows, coupled with the conventional register-transfer level (RTL) paradigm based on hardware description languages (e.g., VHDL and Verilog), remains a significant barrier to agile DSA development. This challenge is especially pronounced for software engineers who lack deep digital hardware design expertise.

\begin{figure*}[!t]
\centering
\includegraphics[width=6.5 in]{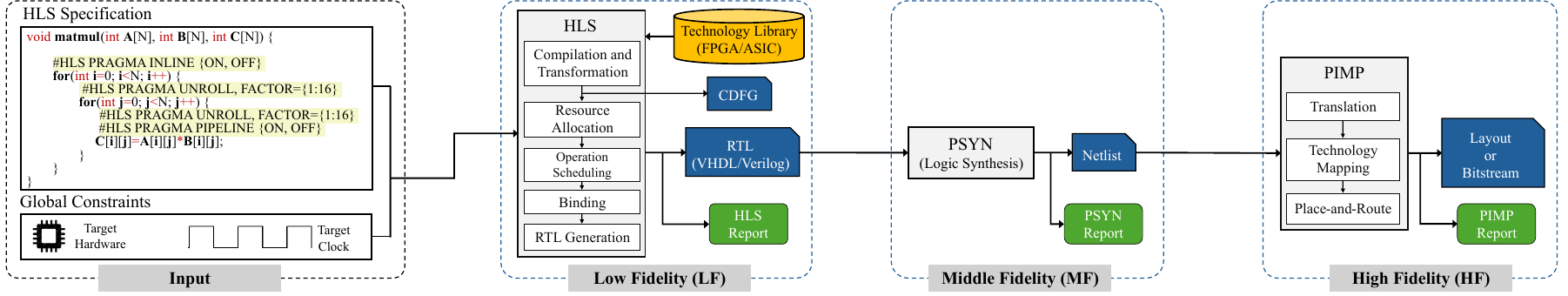}
\caption{An overview of the HLS-based domain-specific hardware accelerator design flow.}
\label{Fig_Hardware_Design_Flow}
\end{figure*}

High-level synthesis (HLS)~\cite{cong2022fpga, numan2020towards} has significantly improved the DSA development process by enabling untimed or loosely timed behavioral description of hardware using high-level programming languages (e.g., C/C++/SystemC). Additionally, HLS \emph{optimization directives} or \emph{pragmas} allow design refinement without extensive low-level code modifications~\cite{rashid2023fast, de2020transformations}. Thus, hundreds of functionally equivalent micro-architectures can be generated from an HLS design, with varying hardware costs (e.g., resource utilization) and performance (e.g., latency). Despite significant productivity gains, several challenges hinder the broader HLS adoption:

\noindent\textbullet \textbf{High running time and computation costs for accurate quality-of-results (QoR) estimation}. The DSA's design flow comprises HLS, post-synthesis (PSYN), and post\nobreakdash-implementation (PIMP) stages, as shown in Fig.~\ref{Fig_Hardware_Design_Flow}. The HLS stage offers rapid feedback on resource usage and performance based on high-level abstractions. The PSYN stage provides more detailed information on logic synthesis and hardware mapping, improving estimation accuracy. Finally, the PIMP stage delivers actual resource utilization and performance, accounting for routing congestion, clock distribution, and timing closure. However, later stages require longer runtimes and more computational resources. Users often rely on costly PIMP QoR for informed design trade-off decisions.

\noindent\textbullet\textbf{Highly non-linear relationships across HLS, PSYN, and PIMP QoR}.
A design configuration that satisfies a constraint at the HLS stage may fail to meet it after PIMP~\cite{sun2022correlated}, making early-stage trade-offs misleading.

\noindent\textbullet\textbf{Dependence on user expertise}. Current commercial HLS tools automate RTL generation and do not inherently guarantee a highly optimized solution. This requires careful selection of pragma combinations, which still largely relies on user knowledge and experience. This dependence is at odds with a central objective of HLS.

\noindent\textbullet\textbf{Design space exploration (DSE)}. As the number of pragmas, $n$, and the exploration set for each pragma, $\mathcal{D}_i$, increase, design space size grows as $\prod_{i=1}^{n} |\mathcal{D}_i|$. For instance, the given  design in Fig.~\ref{Fig_Hardware_Design_Flow}, yield a design space of 1,024 configurations. Implementing all configurations to obtain PIMP QoR is prohibitive. Furthermore, HLS DSE is inherently a multi-objective optimization problem (MOOP), where only a small subset of design configurations is Pareto-optimal.

\noindent\textbullet \textbf{Non-monotonic effects of pragma on QoR}.
The effect of pragmas on QoR is inherently nonlinear and non-monotonic~\cite{sohrabizadeh2024harnessing}, especially when applied in combination.

Over the past decade, extensive research has addressed these challenges. Analytical model-based methods~\cite{choi2018hls, wang2017flexcl, zhao2017comba, motamedi2016design, chi2018soda} mathematically modeled relationships among design, pragmas, and QoR, enabling rapid evaluation. However, these methods often support limited pragma types~\cite{choi2018hls, wang2017flexcl}, regular code structures~\cite{choi2018hls}, or specific application domains~\cite{motamedi2016design}. Even more comprehensive frameworks, such as FlexCL~\cite{wang2017flexcl} and COMBA~\cite{zhao2017comba}, face limitations in generalization and maintenance because domain-specific knowledge is explicitly embedded in their analytical models. For instance, changes to HLS tools or target hardware may require revising these models to reflect the updated synthesis behavior.

Alternatively, refinement-based~\cite{ferretti2018lattice} and cluster-based heuristic~\cite{ferretti2018cluster} DSE algorithms iteratively explore the design space by sampling configurations, analyzing the resulting feedback, and progressively steering the search towards Pareto-optimal solutions. However, the design-specific nature of these optimization strategies limits the transferability of the knowledge acquired during exploration. Furthermore, these methods focus solely on DSE without addressing QoR prediction.

Advances in machine learning (ML), particularly graph neural networks (GNNs)~\cite{ju2024comprehensive}, HLS QoR prediction and DSE automation have notably improved~\cite{sohrabizadeh2022autodse,  ferretti2022graph, wu2021program, jamal2023graph,   wu2021ironman, sohrabizadeh2024harnessing, taghipour2024hybrid, gao2024hierarchical}. These methods model HLS specifications often as control/data flow graphs (CDFGs), one of the natural forms of program representation in compilers, and leverage GNNs to learn a CDFG-to-PIMP QoR mapping function. Once trained, it enables rapid QoR prediction and DSE, while offering the knowledge transferring to unseen designs.

Given their better performance and compiler compatibility, this work focuses specifically on GNN\nobreakdash-based approaches, examining their existing limitations and opportunities for further improvement. To begin with, standard message-passing GNNs may struggle to capture long-range dependencies in graphs due to over-smoothing and over-squashing bottlenecks~\cite{alon2020bottleneck}, which matters for QoR prediction. For example, the latency of nested loops in HLS designs is affected by pipelining or unrolling pragmas, and the associated nodes that determine memory or loop-carried dependencies may be far apart~\cite{sohrabizadeh2024harnessing}. Capturing distant dependencies requires deeper GNNs, which risk over-smoothing as node embeddings become similar and over-squashing as information from many nodes is compressed into fixed-size representations. These challenges limit the QoR prediction performance of GNNs.

Prior studies have proposed various strategies to improve GNN accuracy, as reviewed in Section~\ref{Sec_RelatedWorks}. Beyond improving representation learning, another opportunity lies in exploiting information from different stages of the HLS design flow. However, to our knowledge, most state-of-the-art (SOTA) works focus primarily on learning the CDFG directly to PIMP QoR. Indeed, they overlook potential relational information between PIMP and early-stage (e.g., HLS and PSYN) metrics, even though these are inaccurate on their own. This observation motivates the central \emph{hypothesis} of this work: exploiting the relationships between intermediate-stage QoR estimates and final PIMP metrics can improve the predictive performance of GNN\nobreakdash-based models. Importantly, this does not mean feeding tool-generated intermediate QoR as input features, as in ~\cite{wu2022high}, which requires generating those estimates for every configuration, presenting substantial data-generation overhead. Instead, we exploit cross-stage QoR relationships through a learned multi-stage strategy. This strategy incurs no additional data-generation cost during transfer learning to a new domain, since the HLS and PSYN reports corresponding to the required PIMP samples are already available.

To this end, we present \emph{MFL-HLS}: a multi\nobreakdash-fidelity learning (MFL) framework for early HLS QoR prediction and DSE. In science and engineering~\cite{fernandez2016review, wang2023exploring}, fidelity refers to the accuracy or resolution with which data or models represent a system's underlying behavior. Within the HLS-based DSA design flow (Fig.~\ref{Fig_Hardware_Design_Flow}), the HLS, PSYN, and PIMP stages correspond to low-, mid-, and high-fidelity levels, each offering varying degrees of accuracy.

Multi\nobreakdash-fidelity methods requires a dataset with ground-truth QoR from all stages. However, existing datasets such as DB4HLS~\cite{ferretti2021db4hls}, HLSyn~\cite{bai2023towards}, HLSDataset~\cite{wei2023hlsdataset}, and HLSFactory~\cite{abi2024hlsfactory} lack in part or entirely. We fill this gap as well. The main contributions of this study are summarized as follows:

\begin{itemize}
    \item An end-to-end GNN\nobreakdash-based model with novel cross-stage and cross-metric learning methods using a multi\nobreakdash-fidelity, multi-task learning architecture. By jointly modeling and incorporating the HLS and PSYN stages,  MFL-E2E improves PIMP QoR prediction and DSE;

    \item A hierarchical hybrid multi\nobreakdash-fidelity GNN model (MFL-HH) that sequentially benefits from integrating two distinct CDFGs and stage-wise refinement of multi\nobreakdash-fidelity predictions, leading to improved accuracy of QoR prediction and DSE quality;
    
    \item An open-source MFL-HLS graph dataset with complete QoR reports for all fidelity stages. A key feature is that this dataset provides two distinct graph representations: software-level and hardware-level CDFGs. The former is generated using general-purpose compilers, whereas the latter is directly extracted and constructed from the HLS compiler front end. These complementary representations enable evaluating models independently of the input graph representation. Built upon the widely recognized MachSuite~\cite{reagen2014machsuite} benchmark, the MFL-HLS dataset comprises $\sim$29,000 design configurations (averaging $\sim$1,921 per design) across 15 HLS designs spanning diverse application domains.    
\end{itemize}

The remainder of this paper is organized as follows. Section~\ref{Sec_Preliminary} presents the definitions and formulations, while Section~\ref{Sec_RelatedWorks} reviews related work. Section~\ref{Sec_Methodology} details our methodology. Section~\ref{Sec_Experimental_Setup} outlines the experimental setup, and Section~\ref{Sec_Results} presents the results,  analysis, and discussion. \footnote{Readers are encouraged to refer to the \textbf{Supplemental Material} for additional details, experimental results, and supporting analyses.}
\section{Definitions and Formulation}
\label{Sec_Preliminary}
\subsection{Graph Definition}
\label{Sec_Graph_Def}
Let a graph be \(\mathcal{G}=(\mathcal{V}, \mathcal{E}) \), where \( \mathcal{V} = \{v_1, v_2, v_3, \dots, v_{|\mathcal{V}|}\} \) is the node set, \(|\mathcal{V}|\) denotes the number of nodes, and \( \mathcal{E}\subseteq \mathcal{V}\times\mathcal{V} \) is the edge set. An edge \( e_{ij} = (v_i, v_j) \in \mathcal{E} \) represents a directed connection from \( v_i \) to \( v_j \). The neighborhood of \( v \) is defined as \( \mathcal{N}(v) = \{u \in \mathcal{V} \mid (u, v) \in \mathcal{E}\} \).

Node connectivity is denoted by \( |\mathcal{V}| \times |\mathcal{V}| \) adjacency matrix \( \boldsymbol{A}= (a_{ij}) \), where $a_{ij}=1$ if an edge exists and $0$ otherwise. Each node \( v \in \mathcal{V} \) has a feature vector \( \boldsymbol{x}_{v} \in \mathbb{R}^{\delta_n} \), where \( \delta_n \) is the node feature dimension. Stacking these vectors yields the graph node feature matrix \( \boldsymbol{X}\in \mathbb{R}^{|\mathcal{V}| \times \delta_n} \), used as GNN input. Similarly, each $e_{ij} =(v_i, v_j) \in \mathcal{E}$ has an associated feature vector represented by the edge feature vector \(\boldsymbol{x}^e_{ij} \in \mathbb{R}^{\delta_{e}}\), where \( \delta_e \) is the edge feature dimension. Accordingly,  \( \boldsymbol{X}^e\in \mathbb{R}^{|\mathcal{E}| \times \delta_e} \) denotes the graph edge feature matrix.

\subsection{Graph Neural Networks}
In supervised graph-level regression, the objective is to learn a parameterized function that maps graph-structured inputs to continuous-valued target variables. Graphs are treated as independent and identically distributed (i.i.d.) data points.

A key component of GNNs is the message-passing mechanism (i.e., spatial convolution on graphs), which propagates messages between nodes and iteratively updates node features (hidden states) through neighbor aggregation. At each iteration (or layer) denoted by $\ell$ and for every node $v_{i}$, it is defined as:
\begin{equation}
\begin{split}
&\boldsymbol{h}_{\mathcal{N}\left(v_{i}\right)}^{\left(\ell\right)}={\Lambda}\braced{ \{ \boldsymbol{h}_{j}^{\left(\ell\right)}, \, \forall j \in\mathcal{N}\left(v_{i}\right)\}},\\
&\boldsymbol{h}_{i}^{\left(\ell+1\right)}=\Psi_{\Theta^{\left(\ell\right)}}\left(\boldsymbol{h}_{i}^{\left(\ell\right)}, \, \boldsymbol{h}_{\mathcal{N}\left(v_i\right)}^{\left(\ell\right)}\right),
\end{split}
\end{equation}
\noindent where $\boldsymbol{h}_{i}^{(\ell)} \in\mathbb{R}^{\mathfrak{f}}$ is the hidden state of node $v_{i}$ at iteration $\ell$; $\boldsymbol{h}_{\mathcal{N}\left(v_{i}\right)}^{\left(\ell\right)} \in\mathbb{R}^{\mathfrak{f}}$ is the hidden state of the aggregated neighborhood of node $v_{i}$ at iteration $\ell$; $\mathfrak{f}$ is the dimension of the hidden feature vectors, which is fixed across layers in this work;  $\Lambda$ is the \emph{AGGREGATE} function; $\Psi_{\Theta^{\left(\ell\right)}}$ is the \emph{UPDATE} operation, a differentiable function with trainable parameters $\Theta^{\left(\ell\right)}$ that integrates the aggregated message with the node’s previous hidden state and projects it into a latent space.

The graph node hidden state matrix at layer \( \ell \) is denoted as \( \boldsymbol{H}^{(\ell)} \in \mathbb{R}^{|\mathcal{V}| \times \mathfrak{f}} \). The initial hidden state of each node is set to its input feature vector $\boldsymbol{h}_{i}^{(0)} = \boldsymbol{x}_{i}$, $\quad \forall v_{i} \in \mathcal{V}$, or in matrix form $\boldsymbol{H}^{(0)} = \boldsymbol{X}$. After \( L \) layers, the final graph representation \( \boldsymbol{z} \in \mathbb{R}^{\mathfrak{f}} \) is obtained via a readout function \( \Omega \), $\boldsymbol{z} = \Omega (\boldsymbol{H}^{(L)})$, which is typically implemented as a permutation-invariant global pooling function (e.g., sum, max). The \( \boldsymbol{z} \) is then passed through a multi-layer perceptron (MLP), denoted as $\xi_{\Theta'}$, with parameter \( \Theta' \), which maps \( \boldsymbol{z} \) to the QoR prediction output.

\subsection{GNN-Based QoR Model for HLS}
HLS QoR prediction is formulated as graph-level multi-task regression. Let $D = \{(\mathcal{G}_i, \mathbf{y}_i)\}_{i=1}^{N}$ be a graph dataset with $N$ samples. The objective is to learn $f_{\boldsymbol{\theta}}: \mathcal{G} \rightarrow \mathbb{R}^{T}$, where $f_{\boldsymbol{\theta}}$ is a GNN parameterized by learnable weights $\boldsymbol{\theta}$. The optimal parameters are obtained by minimizing the regression loss:
\begin{equation}
\boldsymbol{\theta}^* =
\arg\min_{\boldsymbol{\theta}}
\frac{1}{N}
\sum_{i=1}^{N}
\sum_{\tau=1}^{T}
\mathcal{L}_{\tau}
\left(
\hat{y}_{i,\tau}, y_{i,\tau}
\right),
\end{equation}
\noindent where $\hat{y}_{i,\tau} = [f_{\boldsymbol{\theta}}(\mathcal{G}_i)]_{\tau}$ and $y_{i,\tau}$ are the predicted and ground-truth QoR values for task $\tau$ of sample $i$, respectively, and $\mathcal{L}_{\tau}$ denotes the task-specific loss function.
\section{Related Works}
\label{Sec_RelatedWorks}
\subsection{GNN-Based Frameworks}
Sohrabizadeh et al.~\cite{sohrabizadeh2022automated} proposed \emph{GNN-DSE}, which compiles kernels using a software compiler and augments the resulting CDFGs with pragma information. Pragmas are represented as dedicated nodes linked to relevant nodes through specific edges. However, this work builds on the Merlin HLS compiler and considers only a limited set of pragmas. Subsequently, Sohrabizadeh et al.~\cite{sohrabizadeh2024harnessing} introduced HARP, which incorporates auxiliary nodes to encode program semantics and pragmas, achieving denser graphs and capturing hierarchical structures and long-range dependencies.

Ferretti et al.~\cite{ferretti2022graph} proposed \emph{gnn4hls}, introducing a CDFG representation supporting richer optimization directives. Their GNN is pre-trained on a large dataset and uses transfer learning for DSE on unseen designs. In another work, Jamal et al.~\cite{jamal2023graph} represented designs as CDFGs, encoding pragma options as global graph attributes.

Gao et al.~\cite{gao2024hierarchical} incorporated hardware-specific features such as iteration latency and initiation interval into a hierarchical GNN model to improve accuracy. 
Wu et al.~\cite{wu2021program} proposed Program-to-Circuit, using CDFGs extracted from the Vitis HLS front end. However, it primarily considers randomly generated C-based designs and does not account for pragmas. Subsequently, they introduced IronMan~\cite{ferretti2022graph}, combining GNNs and reinforcement learning for constrained DSE. However, its exploration focuses on resource metrics within a limited design space.

Our previous work~\cite{taghipour2024hybrid} investigated the impact of software- versus HLS-compiler-generated CDFGs on GNN prediction accuracy and introduced a hybrid learning method that fuses both graph representations. 
Murphy et al.~\cite{murphy2024balor} introduced \emph{Balor}, a framework for HLS QoR estimation that generates compact graphs preserving relevant information. It employs analytical information propagation to enable lightweight, localized GNNs with competitive accuracy. Balor also exploits the HLS kernel hierarchy through basic-block-level clustering.

Recently, Zhu et al.~\cite{zhu2025post} proposed a QoR prediction framework with a specialized \emph{Graph Builder} that constructs directive-aware graphs by modeling compiler directives and resource reuse. It integrates edge features into node representations and employs a transformer-based architecture with aggregation pooling to improve accuracy and generalization.

Existing works mainly improve QoR prediction accuracy through different methods, yet further gains are still needed. Moreover, while a few studies evaluate DSE performance in terms of Pareto frontier approximation, these models' ability to correctly identify Pareto-optimal configurations remains unexplored. Furthermore, to the best of our knowledge, most SOTA GNN\nobreakdash-based models primarily focus on direct PIMP QoR prediction without explicitly exploiting cross-stage design knowledge. This motivates our investigation of multi\nobreakdash-fidelity graph learning to capture relationships across HLS, PSYN, and PIMP stages and improve prediction accuracy and DSE.

\subsection{Large Language Model (LLM)-Based HLS Frameworks}
Beyond GNN-based frameworks, recent LLM approaches, including AI4DSE~\cite{xu2026ai4dse} and ECoGNNs-LLMMHs~\cite{xu2025intelligent4dse}, integrate GNNs and LLMs to improve QoR prediction and DSE. Nontheless, Their substantial memory and training requirements, intricate co-design, and dependence on large labeled datasets limit their practicality.

\subsection{Multi-Fidelity Learning for HLS QoR Prediction and DSE}
Lo et al.~\cite{lo2018multi} show how estimates from the HLS and PSYN stages can guide optimizers to efficiently find optimal configurations. Similarly, Sun et al.~\cite{sun2022correlated} presented a correlated multi-objective non-linear optimization algorithm to explore Pareto-optimal solutions in HLS. Despite these contributions, existing Gaussian Process (GP)- based methods for HLS DSE suffer from several limitations. Approaches in Lo et al.~\cite{lo2018multi} and Sun et al.~\cite{sun2022correlated} rely on an online, design-specific optimization process in which a surrogate model is rebuilt for each new benchmark through repeated tool evaluations. Flat vector representations for directives also overlook structural information in HLS designs, such as loop hierarchies and data dependencies, which are represented in CDFGs.
\section{Proposed Methodology}
\label{Sec_Methodology}
This section presents the proposed methodology, beginning with the MFL-HLS graph dataset and analysis of cross-stage QoR relationships, followed by the MFL-E2E and MFL-HH prediction models.

\subsection{MFL-HLS Graph Dataset}
\label{Sec_Dataset}
\begin{figure}[!t]
\centering
\includegraphics[width=2.2in]{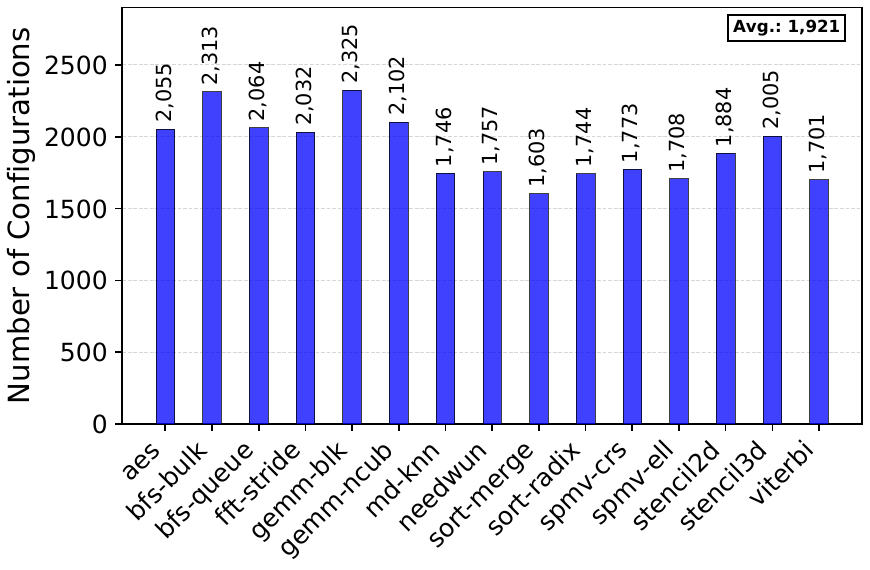}
\caption {Benchmark designs and associated configuration counts in our MFL-HLS graph dataset.}
\label{Dataset_Configuration} 
\end{figure}

The MFL-HLS graph dataset is constructed from \SI{15}{HLS} designs from the MachSuite~\cite{reagen2014machsuite} HLS benchmark. This dataset remains widely used in FPGA and HLS research communities because of its diverse computational kernels, varying algorithmic complexity, and compatibility with modern HLS tools. Figure~\ref{Dataset_Configuration} summarizes the benchmark designs and their corresponding design configuration counts.

To this end, for each design, a large design space was considered by using different types of applicable HLS pragmas, such as \textsf{\small loop unrolling}, \textsf{\small array partitioning}, \textsf{\small function inlining}, \textsf{\small dataflow}, and \textsf{\small interface}, each with various parameters. Targeting a clock period of \SI{10}{\nano\second} and the XCZU9EG FPGA from the AMD Zynq UltraScale+ family, each configuration was synthesized and implemented using AMD VitisHLS (v23.1) and Vivado (v23.1). HLS reports were extracted from VitisHLS, while PSYN and PIMP reports were extracted from Vivado.

Two distinct forms of CDFGs were generated to represent HLS configurations, since the type of CDFG can directly impact GNN learning performance~\cite{taghipour2024hybrid}. The first form, similar to ~\cite{sohrabizadeh2022automated, ferretti2022graph, jamal2023graph}, was obtained by compiling designs with a generic software compiler (in our case: Clang,~v9~\cite{clang}) and denoted as $G_{\text{sw}}$. We created CDFGs using PrograML~\cite{cummins2021programl} and integrated pragma information as node features using our framework. As software compilers cannot process HLS pragmas, the resulting CDFGs maintain identical structure and size across design configurations, with node features varying according to the applied pragmas.

\begin{figure}[!t]
\centering
\includegraphics[width=2.7in]{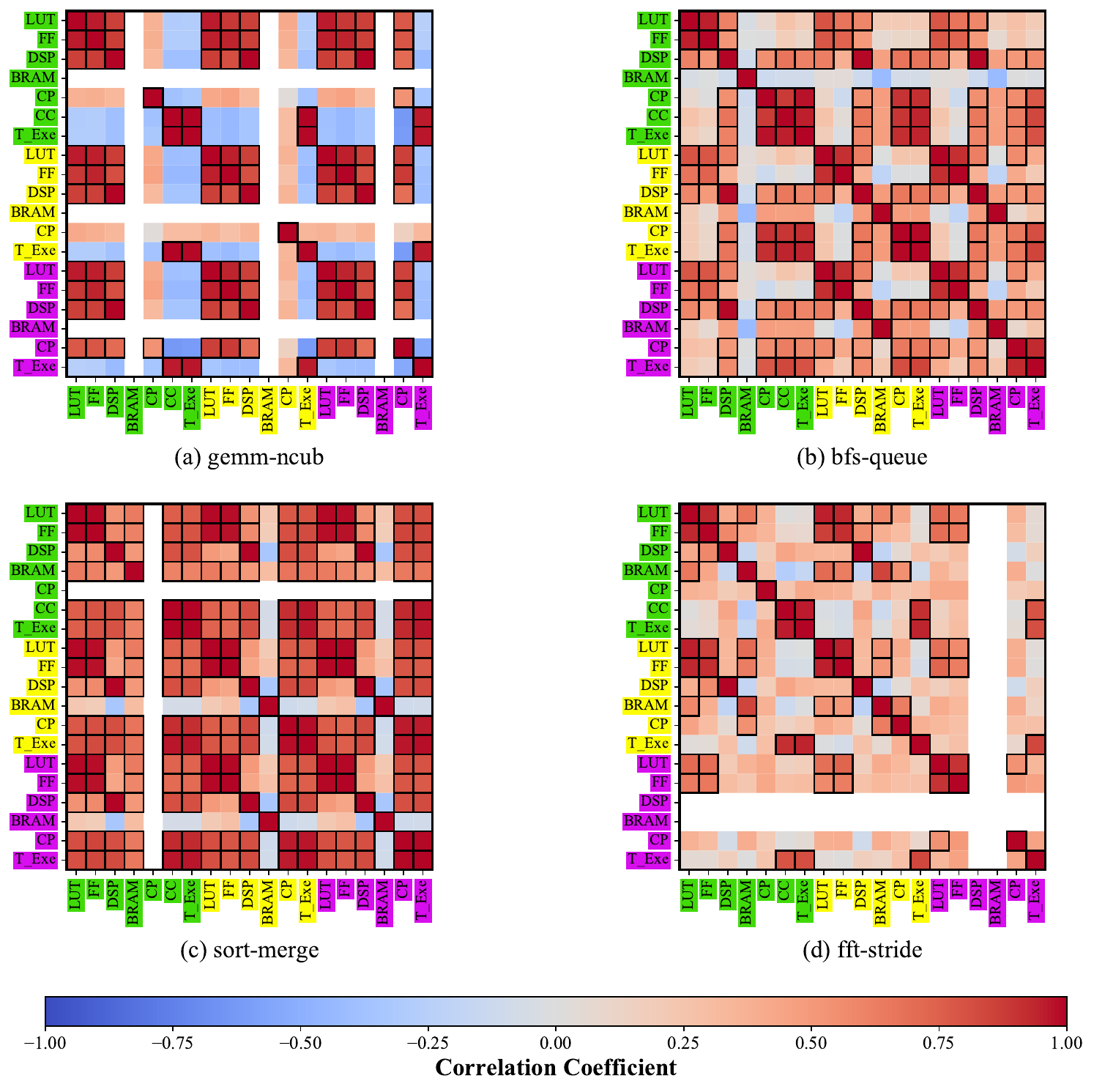}
\caption{Spearman correlation matrices showing the relationships among HLS, PSYN, and PIMP resource and performance metrics, distinguished by green, yellow, and violet text backgrounds on both axes, respectively. In each heatmap, cells exhibiting a correlation above 0.5 are outlined in black. Also, cells with ``undefined" correlations are shown in white.}
\label{Dataset_Correlation} 
\end{figure}

The second form, denoted as $G_{\text{hw}}$, is extracted from the front end of the open-source \emph{VitisHLS} compiler, following the method used in~\cite{wu2021program}. Due to hardware-specific optimizations and transformations~\cite{koch2016fpgas}, different configurations of an HLS design yield CDFGs that vary in structure, size, and features. However, both $G_{\text{sw}}$ and $G_{\text{hw}}$ operate in tandem with the low-level virtual machine (LLVM)~\cite{lattner2004llvm}.

\subsection{Cross-Stage Cross-Metric Correlation Analysis}
\label{Sec_Spearman_Analysis}
The central hypothesis of MFL-HLS is that QoR across metrics within the LF, MF, and HF stages may exhibit correlations, despite the lower accuracy of LF and MF estimates relative to the final PIMP results. These relationships may exist between the same metric across different stages (e.g., PIMP LUT and HLS LUT) or between distinct metrics (e.g., PIMP FF and PSYN LUT). To investigate this hypothesis, we analyze cross-metric and cross-stage relationships using Spearman's rank correlation coefficient~\cite{xiao2016using}. Spearman's correlation is a non-parametric measure that quantifies monotonic relationships between two variables based on their ranks, capturing both linear and nonlinear monotonic associations without assuming normality. For two QoR metrics $X$ and $Y$, the coefficient is calculated as: 
\begin{equation}
\rho_{X,Y} =
\frac{
\sum_{i=1}^{N}(R_{X,i}-\bar{R}_X)
(R_{Y,i}-\bar{R}_Y)
}{
\sqrt{
\sum_{i=1}^{N}(R_{X,i}-\bar{R}_X)^2
\sum_{i=1}^{N}(R_{Y,i}-\bar{R}_Y)^2
}
},
\end{equation}
\noindent where $N$ is the number of configurations, $R_{X,i}$ and $R_{Y,i}$ are the ranks of the corresponding QoR values, and $\bar{R}_X$ and $\bar{R}_Y$ are their mean ranks. The coefficient ranges from $-1$ to $+1$. Values closer to $\pm1$ indicate stronger monotonic associations.

Figure~\ref{Dataset_Correlation} presents Spearman correlation analysis for four HLS designs in the MFL-HLS dataset: \textsf{\small gemm-ncub}, \textsf{\small bfs-queue}, \textsf{\small sort-merge}, and \textsf{\small fft-stride}. This analysis reveal both consistent and design-dependent relationships. In these designs, resource metrics, particularly LUT, FF, and DSP, exhibit strong positive correlations across different stages. However, performance-related correlations are more heterogeneous. For instance, PIMP CP exhibits stronger correlations with PSYN resource metrics in \textsf{\small gemm-ncub} than in \textsf{\small bfs-queue}. Moreover, \textsf{\small sort-merge} displays broadly positive correlations across metrics, whereas \textsf{\small fft-stride} exhibits more varied relationships, including weak and negative correlations. These observations support the hypothesis that there are potential relationships among intermediate and PIMP stage QoR metrics, which may be potentially useful for improving PIMP QoR prediction accuracy, while highlighting the design-dependent nature of these relationships.

\begin{figure*}[t]
\centering  
\includegraphics[width=6.5 in]{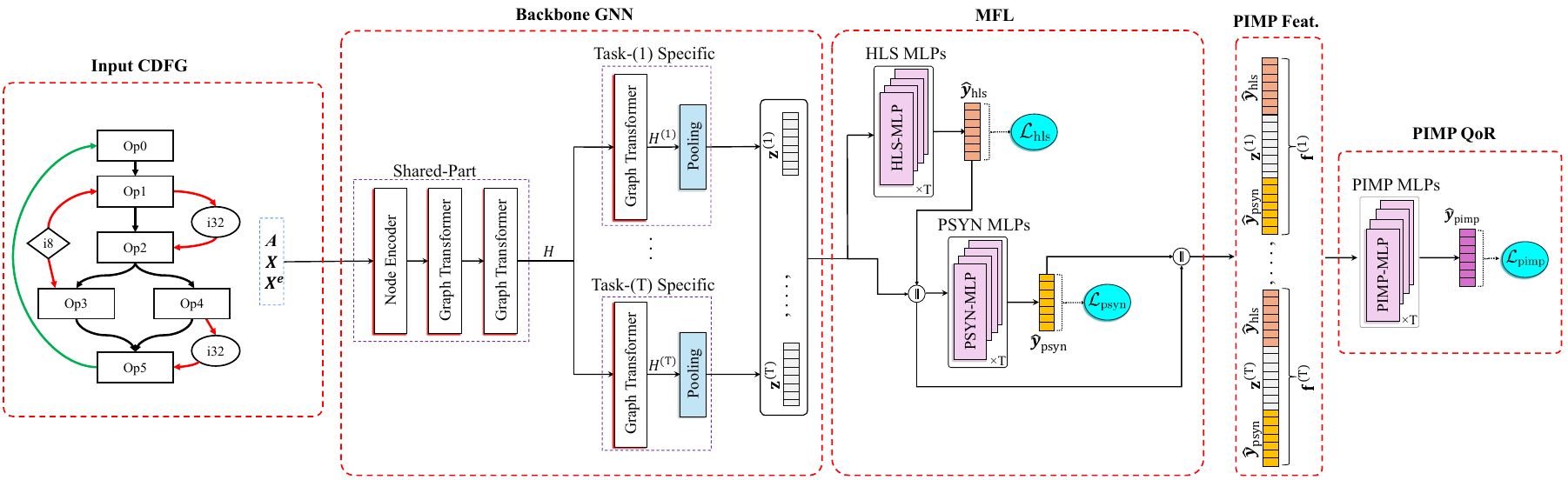}
\caption{Overall architecture of MFL-E2E HLS QoR prediction model.}
\label{fig_MFT_E2E}
\end{figure*}

\subsection{MFL-E2E Learning Model}
\label{Sec_E2E}
Based on the observations in~\ref{Sec_Spearman_Analysis}, the MFL-E2E model is presented in this section. MFL-E2E jointly learns QoR metrics across multiple fidelity levels using a multi-task learning architecture with hard parameter sharing~\cite{ruder2017overview}. The high-level architecture of this model is depicted in Fig.~\ref{fig_MFT_E2E}. The model incorporates a backbone graph embedding block consisting of a shared part and $T$ task-specific branches, where $T$ denotes the number of regression tasks~\cite{taghipour2024hybrid}. The node encoder is used to project the original node features into a fixed-dimensional latent embedding space before the GNN layers\footnote{An ablation study on the contribution of each fidelity level 
to MFL-E2E is presented in the supplementary material.}

Following the notation in Sec.~\ref{Sec_Graph_Def}, the input of the model includes $\boldsymbol{X}$, $\boldsymbol{X}^e$, and $\boldsymbol{A}$. The graph node's hidden state ($H$) is processed by a shared part and each task-specific branch, ending with global pooling, yielding a set of $T$ graph-level embeddings, \(\boldsymbol{z}^{(\tau)}, \forall \tau \in \left\{1, \dots, T \right\}\). These embeddings are then passed through two distinct sets of MLPs, which map $\boldsymbol{z}^{(\tau)}$ to QoR predictions for HLS and PSYN stages: \(\hat{\boldsymbol{y}}_{\text{hls}} \in \mathbb{R}^{T}\) and \(\hat{\boldsymbol{y}}_{\text{psyn}} \in \mathbb{R}^{T}\), respectively. For PSYN, $\hat{\boldsymbol{y}}_{\text{hls}}$ also serves as an auxiliary feature, since PSYN metrics can have a relationship with HLS metrics. 

The QoR prediction model in this work addresses seven regression tasks ($T=7$), comprising four resource utilization metrics—look-up tables (LUTs), flip-flops (FFs), digital signal processing (DSP) units, and block RAMs (BRAMs)—and three performance metrics: clock period (CP), latency in clock cycles (CC), and execution time ($T_{\text{exe}}$), calculated as $\text{CP}\times \text{CC}$.

The graph embeddings $\boldsymbol{z}^{(\tau)}$ are concatenated with the intermediate outputs $\hat{\boldsymbol{y}}_{\text{hls}}$ and $\hat{\boldsymbol{y}}_{\text{psyn}}$, forming enriched feature vectors $\boldsymbol{f}^{(\tau)}, \forall \tau \in \left\{1, \dots, \text{T}\right\}$ for each PIMP prediction task. These enriched feature vectors are then passed through the PIMP MLPs, which generate the final PIMP QoR predictions, $\hat{\boldsymbol{y}}_{\text{pimp}} \in \mathbb{R}^{\text{T}}$. In this model, each fidelity level has its own loss function, denoted as \(\mathcal{L}_{\text{total}}^{\text{hls}}\), \(\mathcal{L}_{\text{total}}^{\text{psyn}}\), and \(\mathcal{L}_{\text{total}}^{\text{pimp}}\), while the model is optimized based on the total loss function defined as:
\begin{equation}
\label{eq_loss_e2e}
\mathcal{L}_{\text{total}}^\text{mft}=\mathcal{L}_{\text{total}}^{\text{hls}}+\mathcal{L}_{\text{total}}^{\text{psyn}}+\mathcal{L}_{\text{total}}^{\text{pimp}}
\end{equation}
Comparing to a GNN model without MFL modeling, in MFL-E2E, the final predictions are not derived solely from graph embeddings; they also incorporate intermediate estimates from preceding stages.

\subsection{Graph Transformer}
Our proposed models use GraphTransformer~\cite{shi2020masked}, which extends traditional message-passing GNNs with attention-based neighbor aggregation. This mechanism accounts for graph connectivity and edge features, enabling the model to learn the relative importance of neighboring nodes during information aggregation. At layer $\ell$, the multi-head attention mechanism for each directed edge $e_{ij}$ from node $v_{i}$ to node $v_{j}$ is :
\begin{equation}
\begin{aligned}
    \boldsymbol{q}_{c,i}^{(\ell)} &= \boldsymbol{W}_{c}^{(Q, \, \ell)} \, \boldsymbol{h}_i^{(\ell)} + \boldsymbol{b}_{c}^{(Q, \,\ell)}, \\
    \boldsymbol{k}_{c,j}^{(\ell)} &= \boldsymbol{W}_{c}^{(K, \, \ell)} \, \boldsymbol{h}_j^{(\ell)} + \boldsymbol{b}_{c}^{(K, \,\ell)}, \\
    \boldsymbol{x}^e_{c,ij} &= \boldsymbol{W}_{c}^{(E)} \, \boldsymbol{x}^e_{ij} + \boldsymbol{b}_{c}^{(E)}, \\
\end{aligned}
\end{equation}
\begin{equation}
\begin{aligned}
        \alpha_{c, ij}^{(\ell)} &= \frac{\exp \left(\left\langle \boldsymbol{q}_{c, i}^{(\ell)}, \, \boldsymbol{k}_{c, j}^{(\ell)}  \right\rangle / \sqrt{\mathfrak{d}_{c}} + \boldsymbol{x}^e_{c,ij} \right)}
    {\sum_{u \in \mathcal{N}(v_i)} \exp \left(\left\langle \boldsymbol{q}_{c, i}^{(\ell)}, \, \boldsymbol{k}_{c, u}^{(\ell)}  \right\rangle / \sqrt{\mathfrak{d}_{c}}  +  \boldsymbol{x}^e_{c,iu} \right)}
\end{aligned}
\end{equation}
\noindent where $\boldsymbol{q}_{c,i}^{(\ell)} \in \mathbb{R}^{\mathfrak{d}_{c}}$ and $\boldsymbol{k}_{c,j}^{(\ell)} \in \mathbb{R}^{\mathfrak{d}_{c}}$ are the query and key vectors, respectively, for the $c$-th attention head; $\mathfrak{d}_{c}$ is the hidden dimension of the $c$-th attention head; \( \langle \boldsymbol{q},\, \boldsymbol{k} \rangle = \boldsymbol{q}^{\top} \boldsymbol{k} \) represents the inner product between vectors \( \boldsymbol{q} \) and \( \boldsymbol{k} \); $\boldsymbol{x}^e_{c,ij}$ represents the edge feature encoding, which provides additional context for node interactions; $\alpha_{c, ij}^{(\ell)}$ is the attention coefficient assigned to the edge $e_{ij}$. Here, node hidden states $\boldsymbol{h}_{i}^{(\ell)}$ and $\boldsymbol{h}_{j}^{(\ell)}$ are first transformed into query and key vectors using trainable projection matrices $\boldsymbol{W}_{c}^{(Q, \ell)}$ and $\boldsymbol{W}_{c}^{(K, \ell)}$, respectively. The edge feature $\boldsymbol{x}^e_{ij}$ is separately encoded using $\boldsymbol{W}_{c}^{(E)}$ and incorporated into the attention mechanism. The bias terms $\boldsymbol{b}_{c}^{(Q, \,\ell)}$, $\boldsymbol{b}_{c}^{(K, \,\ell)}$, and $\boldsymbol{b}_{c}^{(E)}$ are introduced in the linear transformations applied to the $\boldsymbol{q}$, $\boldsymbol{k}$, and $\boldsymbol{x}$. Having $\alpha_{c, ij}^{(\ell)}$, the model aggregates neighbor messages to update the node embeddings. The message aggregation for node $i$ is given by:
\begin{equation}
\begin{aligned}
    \boldsymbol{v}_{c,j}^{(\ell)} &= \boldsymbol{W}_{c}^{(V,\, \ell)}\, \boldsymbol{h}_j^{(\ell)} + \boldsymbol{b}_{c}^{(V,\, \ell)}, \\
    \hat{\boldsymbol{h}}_i^{(\ell+1)} &= \Big\Vert_{c=1}^{C} \left[ \sum_{j \in \mathcal{N}(v_{i})} \alpha_{c,ij}^{(\ell)}\left(\boldsymbol{v}_{c,j}^{(\ell)} + \boldsymbol{x}^e_{c,ij}\right) \right],
\end{aligned}
\end{equation}
\noindent where $\boldsymbol{v}_{c,j}^{(\ell)} \in \mathbb{R}^{\mathfrak{d}_c}$ is the value vector for node $v_j$ at layer $\ell$ for the $c$-th head; The operator $\big\Vert_{c=1}^{C}$ denotes the concatenation of vectors across all $C$ attention heads. A gated residual connection is then incorporated to facilitate gradient flow and stabilize training.  Specifically, for each node \(v_{i}\) at layer \(\ell\), a residual representation is obtained as $\boldsymbol{r}_i^{(\ell)} = \boldsymbol{W}_r^{(\ell)} \, \boldsymbol{h}_i^{(\ell)} + \boldsymbol{b}_r^{(\ell)}$, where \(\boldsymbol{W}_r^{(\ell)} \) is a learnable weight matrix and \(\boldsymbol{b}_r^{(\ell)} \) is the learnable bias vector for the residual connection at layer \(\ell\). A gating parameter \(\beta_i^{(\ell)}\) is derived to balance the newly aggregated representation and the residual signal:
\begin{equation}
\beta_i^{(\ell)}=\operatorname{Sigmoid}\left(\boldsymbol{W}_g^{(\ell)}\left[\hat{\boldsymbol{h}}_i^{(\ell+1)} ; \boldsymbol{r}_i^{(\ell)} ; \hat{\boldsymbol{h}}_i^{(\ell+1)}-\boldsymbol{r}_i^{(\ell)}\right]\right),
\end{equation}
\noindent where \(\boldsymbol{W}_g^{(\ell)}\) is the learnable weight matrix for the gating mechanism at layer \(\ell\). This gating mechanism modulates the contribution of the aggregated features and the residual connection. The final node representation is then obtained by combining the aggregated features and the residual, followed by layer normalization and ReLU activation:
\begin{equation}
\scalebox{0.85}{$
\boldsymbol{h}_i^{(\ell+1)} = \operatorname{ReLU}\Big(
\operatorname{LayerNorm}\bigg(
(1-\beta_i^{(\ell)})\, \hat{\boldsymbol{h}}_i^{(\ell+1)} + \beta_i^{(\ell)}\, \boldsymbol{r}_i^{(\ell)}
\bigg)
\Big)
$}
\end{equation}
\subsection{Hierarchical hybrid multi-fidelity GNN model}
The \textbf{MFL-HH} employs a hierarchical hybrid multi\nobreakdash-fidelity GNN that processes two complementary CDFGs: $G_\text{sw}$ and $G_\text{hw}$. Each input is encoded using a dedicated backbone GNN. Specifically, MFL-HH uses $G_\text{sw}$ to capture pragma-driven feature variations and $G_\text{hw}$ to reflect structural hardware-specific transformations.

\begin{figure}[!t]
\centering  
\includegraphics[width=3.4 in]{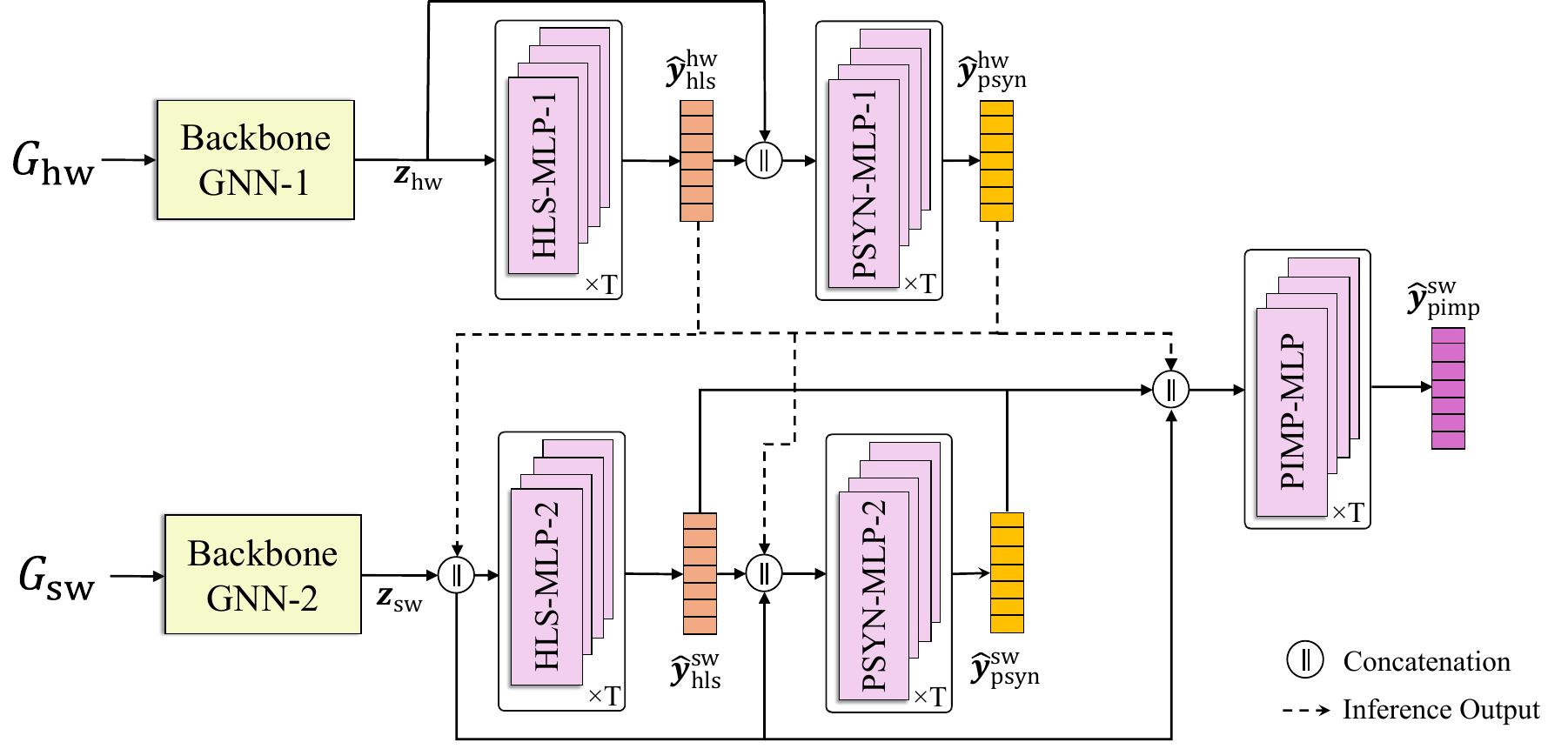}
\caption{Overall architecture of the MFL-HH HLS model.}
\label{fig_MFT_HH}
\end{figure}

The high-level architecture of MFL-HH is depicted in Figure~\ref{fig_MFT_HH}. In the upper branch, backbone-\mbox{GNN-1} processes $G_\text{hw}$ to generate graph embeddings, which are passed through HLS-\mbox{MLP-1} to produce the predictions $\hat{\boldsymbol{y}}_\text{hls}^\text{hw}$. These embeddings are then fed into PSYN-\mbox{MLP-1} to obtain  the predictions $\hat{\boldsymbol{y}}_\text{psyn}^\text{hw}$. In parallel, the lower software-oriented branch uses backbone-\mbox {GNN-2} to encode $G_\text{sw}$. These embeddings, combined with HW predictions (dashed lines in Figure~\ref{fig_MFT_HH}), are passed through \mbox{HLS-MLP-2} and \mbox{PSYN-MLP-2}, resulting in $\hat{\boldsymbol{y}}_\text{hls}^\text{sw}$ and $\hat{\boldsymbol{y}}_\text{psyn}^\text{sw}$.  

Finally, $\hat{\boldsymbol{y}}_\text{pimp}^\text{sw}$ is derived as a fusion of intermediate outputs from both branches ($\hat{\boldsymbol{y}}_\text{hls}^\text{hw}$, $\hat{\boldsymbol{y}}_\text{psyn}^\text{hw}$, $\hat{\boldsymbol{y}}_\text{hls}^\text{sw}$, $\hat{\boldsymbol{y}}_\text{psyn}^\text{sw}$) together with task-specific embeddings from backbone-\mbox{GNN-2}. This hierarchical design captures cross-fidelity correlations: $G_\text{hw}$ provides fine-grained structural cues, while $G_\text{sw}$ embeds pragma-driven variations. Accordingly, the learning functions follow hierarchical learning. For example, $\hat{\boldsymbol{y}}_\text{psyn}^\text{hw}=f(\boldsymbol{z}_\text{hw}, \hat{\boldsymbol{y}}_\text{hls}^\text{hw})$, while $\hat{\boldsymbol{y}}_\text{hls}^\text{sw}=f(\boldsymbol{z}_\text{sw}, \hat{\boldsymbol{y}}_\text{hls}^\text{hw}, \hat{\boldsymbol{y}}_\text{psyn}^\text{hw})$.

The MFL-HH model is trained in two stages. First, the upper branch is trained and optimized using the loss function $\mathcal{L}_{\text{total}}=\mathcal{L}_{\text{hls}}+\mathcal{L}_{\text{psyn}}$. In the second stage, the upper branch is frozen (operates in inference mode), and its predictions $\hat{\boldsymbol{y}}_\text{hls}^\text{hw}$ and $\hat{\boldsymbol{y}}_\text{psyn}^\text{hw}$ are embedded into the lower branch, which is then trained using the loss function defined in~\eqref{eq_loss_e2e}.
\section{Experimental Setup}
\label{Sec_Experimental_Setup}
\subsection{Tools and Hardware Specifications}
The MFL-HLS framework is implemented using Python (v3.8.4), PyTorch (v2.0), and PyTorch Geometric (v2.0). Dataset processing and model training are performed on a Lenovo ThinkStation P620 workstation equipped with an AMD Ryzen Threadripper PRO 3945WX CPU and 60~GB of RAM, running Ubuntu Linux (v22.04). A dedicated Python-based tool is developed to manage the parallel synthesis of multiple HLS configurations, dynamically allocating up to 80\% of available memory and CPU resources. Model training and optimization are accelerated using an NVIDIA RTX A5000 GPU with 48~GB of dedicated memory.
\subsection{Evaluation Procedure}
\label{Subsec_Evaluation}
The models are evaluated in a \emph{leave-one-design-out} fashion across two phases: pre-training and domain transfer. In the training phase, models were trained on 14~out of 15 HLS designs. To reduce pre-training time, 500 randomly selected samples per each 14 design were used. For each design, the dataset was randomly partitioned into training~(70\%), validation~(20\%), and testing~(10\%) subsets.  In the domain transfer phase, the pre-trained models were fine-tuned on the remaining \emph{unseen} design using 200~labeled, randomly selected data points from the target domain. These samples are excluded from the test set. 

\subsection{Model and Training Settings}
\label{sub_sectio_model_settings}
All models discussed in this paper are trained and optimized in an \emph{inductive setting}~\cite{hamilton2017inductive}. Adam optimization~\cite{kingma2014adam} is employed with an initial learning rate of $1 \times 10^{-2}$, reduced by a factor of 0.5 if no improvement is observed over 5 consecutive epochs. Training is performed for at most \SI{250}{ epochs}. Hyperparameter tuning includes variations in weight decay (0.001, 0.00001, and 0), pooling operations (sum and max), and the number of convolution layers (ranging from 2 to 5). For models with $G_\text{sw}$, a hidden dimension of~128 is used for all graph convolution layers, with a batch size of 128~CDFGs. Because $G_\text{hw}$ is typically larger than $G_\text{sw}$, a hidden dimension of ~64 and a batch size of 64~CDFGs are used.

All MLPs across the evaluated models follow a unified layer 
configuration of 
$d_{\mathrm{in}}\!-\!2d_{\mathrm{in}}\!-\!d_{\mathrm{in}}\!-\!1$, 
where $d_{\mathrm{in}}$ denotes the input feature dimension 
of the corresponding MLP. For GNN-only models, 
$d_{\mathrm{in}}=\dim(\mathbf{z})$, where $\mathbf{z}$ 
is the graph-level embedding vector.

Given the substantial differences in magnitude and skewed distributions of QoR metrics, MFL-HLS dataset use logarithmic scaling on targets for numerical stability, mitigate the influence of large target values, and facilitate optimization convergence~\cite{sen2023dealing}. Specifically, all QoR targets except CP are transformed using $10\log_{10}(y+1)$, where $y$ denotes the original QoR value. The additive bias of 1 accommodates zero-valued metrics. Models are trained by minimizing root mean squared error (RMSE), with the best checkpoint selected based on validation mean absolute percentage error (MAPE). For consistency, we evaluate prediction accuracy in the transformed domain and report MAPE across all models as well as EDA tools to ensure fair comparisons. For each unseen design, experiments are repeated five times with different random seeds, and the results are averaged across runs. While prediction accuracy is assessed in the log-transformed domain, DSE performance is evaluated using inverse-transformed QoR (real physical QoR).

During transfer learning, all model parameters are fine-tuned without freezing any layers. Importantly, hyperparameters are kept consistent across all target designs rather than being optimized separately for each design.
\section{Results and Discussion}
\label{Sec_Results}
\renewcommand{\arraystretch}{0.8}
\begin{table*}[!t]
\centering
\caption{QoR prediction accuracy of the \textbf{baseline model} (without MFL) across HLS, PSYN, and PIMP using different CDFGs from the MFL-HLS dataset, reported as MAPE (\%) on transformed targets, averaged over 5 runs.}
\label{Table_MAPE_Baselines}
\begin{tabularx}{\textwidth}{>{\centering\arraybackslash}p{1.75cm}|Y|YYYYYYY|YYY}
\toprule
\textbf{CDFG} & \textbf{Fidelity} & \textbf{LUT} & \textbf{FF} & \textbf{DSP} & \textbf{BRAM} & \textbf{CP} & \textbf{CC} & $\boldsymbol{\textbf{T}_{\textbf{exe}}}$ & $\boldsymbol{\overline{\textbf{Res}}}$ & $\boldsymbol{\overline{\textbf{Per}}}$ & $\boldsymbol{\overline{\textbf{All}}}$\\
\midrule
\multirow{3}{*}{$G_{\text{hw}}$}
&HLS  &3.20      &3.83      &9.59      &2.10      &2.32      &1.32      &1.22      &4.68      &1.62      &3.37      \\
&PSYN &3.19      &3.10      &9.92      &3.27      &6.31      &1.28      &1.41      &4.87      &3.00      &4.07      \\
&PIMP &3.02      &3.00      &9.73      &2.54      &9.29      &1.38      &1.39      &4.57      &4.02      &4.34      \\
\hline
\multirow{3}{*}{$G_{\text{sw}}$}
&HLS  &3.95      &5.03      &8.94      &1.77      &2.59      &4.17      &3.70      &4.92      &3.49      &4.31      \\
&PSYN &3.76      &4.19      &8.33      &2.56      &7.53      &4.10      &3.80      &4.71      &5.14      &4.90      \\
&PIMP &3.75      &4.14      &8.21      &1.28      &10.90     &4.17      &3.56      &4.35      &6.21      &5.14      \\
\bottomrule
\end{tabularx}
\end{table*}
\renewcommand{\arraystretch}{0.8}
\begin{table*}[!t]
\centering
\caption{QoR prediction accuracy of the \textbf{MFL-E2E} and \textbf{MFL-HH} models at the PIMP stage, evaluated on the MFL-HLS graph dataset with transformed targets using MAPE (\%)}
\label{Table_MAPE_Ours}
\begin{tabularx}{\textwidth}{>{\centering\arraybackslash}p{1.75cm}|Y|YYYYYYY|YYY}
\toprule
\textbf{Model} & \textbf{CDFG} & \textbf{LUT} & \textbf{FF} & \textbf{DSP} & \textbf{BRAM} & \textbf{CP} & \textbf{CC} & $\boldsymbol{\textbf{T}_{\textbf{exe}}}$ & $\boldsymbol{\overline{\textbf{Res}}}$ & $\boldsymbol{\overline{\textbf{Per}}}$ & $\boldsymbol{\overline{\textbf{All}}}$\\
\midrule
MFL-E2E & $G_\text{hw}$ 
&2.74      &2.71      &8.43      &1.91      &8.71      &0.96      &1.10      &3.95      &3.59      &3.79      \\
MFL-E2E & $G_{\text{sw}}$ 
&3.43      &3.79      &7.53      &1.22      &10.49     &3.82      &3.32      &3.99      &5.88      &4.80      \\
MFL-HH & $G_\text{hw}$\&$G_{\text{sw}}$ 
&\underline{1.65} &\underline{1.78} &\underline{5.08} &\underline{1.05} &\underline{7.67} &\underline{0.65} &\underline{0.86} &\underline{2.39} &\underline{3.06} &\underline{2.68} \\
\bottomrule
\end{tabularx}
\end{table*}

\subsection{QoR Prediction Accuracy}
\subsubsection{Baseline model (without MFL)}
This section evaluates GNN\nobreakdash-based QoR prediction without MFL. To this end, we employ a baseline model, consisting of the backbone GNN (Fig.~\ref{fig_MFT_E2E}) and task-specific prediction heads that receive only $\boldsymbol{Z}$ as input. The baseline model is independently trained and evaluated using $G_{\text{hw}}$ and $G_{\text{sw}}$ at each fidelity stage, allowing us to assess the impact of the CDFG representation and the learning complexity associated with different fidelity stages.

The prediction results are reported in Table~\ref{Table_MAPE_Baselines} for each of the seven prediction tasks individually, as well as the average (Avg) across four resource utilization metrics ($\overline{\text{Res}}$=avg$(\text{LUT, FF, DSP, BRAM})$), three performance metrics ($\overline{\text{Per}}$=avg$(\text{CP, CC, T$_\text{exe}$})$), and all seven tasks ($\overline{\text{All}}$). This assessment characterizes stage-specific QoR prediction accuracy while isolating the influence of input graph type. For each fidelity stage, the prediction errors are computed against the corresponding stage-specific ground-truth QoR values.

Overall, the baseline model with $G_{\text{hw}}$ achieves lower prediction error than the model using $G_{\text{sw}}$ across all metrics and fidelity stages, except for DSP and BRAM. Specifically, the baseline model with $G_{\text{hw}}$, consistently outperforms the $G_{\text{sw}}$-based model for $\overline{\text{Per}}$. For example, at the PIMP stage, $\overline{\text{Per}}$ is 4.02 for $G_{\text{hw}}$, whereas it is 6.21 for $G_{\text{sw}}$, demonstrating a clear advantage for the hardware-oriented CDFGs. The results also reveal an important trend:  $\overline{\text{All}}$ and $\overline{\text{Per}}$ error consistently tends to increase from the lower to higher fidelity stages for both datasets, mainly because of CP, which grows from 2.32 to 9.29 for $G_{\text{hw}}$ and from 2.59 to 10.90 for $G_{\text{sw}}$. This degradation is attributed to increased non-linearity in targets at the PIMP stage due to hardware-specific transformations such as logic synthesis, placement, and routing.

\subsubsection{MFL-E2E model (single CDFG)}
Evaluation results of the proposed MFL-E2E and MFL-HH are presented in Table~\ref{Table_MAPE_Ours} for PIMP QoR prediction. A comparison between MFL-E2E ($G_{\text{hw}}$) and the corresponding baseline model (Table~\ref{Table_MAPE_Baselines}, PIMP) demonstrates consistent improvements across all prediction tasks. Notably, MFL-E2E ($G_{\text{hw}}$) reduced error for CC(1.38$\rightarrow$0.96) and BRAM(2.54$\rightarrow$1.91), achieves relative improvements of 30.4\% and 24.8\%. Overall ($\overline{\text{All}}$), this model yields a relative improvement of 12.7\% (4.34$\rightarrow$3.79).

Similarly, for $G_{\text{sw}}$, MFL\text{-}E2E outperforms the corresponding baseline (Table~\ref{Table_MAPE_Baselines}, PIMP stage) across all metrics. These improvements are particularly pronounced for LUT (3.75$\rightarrow$3.43) and FF (4.14$\rightarrow$3.79) metrics, with relative improvements of 8.5\% and 8.4\%, respectively. Moreover, $\overline{\text{All}}$ improves from 5.14 to 4.80, reducing the relative error by 6.61\%.

\subsubsection{MFL-HH (hybrid CDFGs)}
The MFL-HH model, which employs a hierarchical multi\nobreakdash-fidelity and hybrid CDFG learning method, shows substantial performance gains across all prediction tasks compared with both baselines and MFL-E2E models. These improvements are achieved through bi-stage GNN learning, benefiting both CDFG types and hierarchical knowledge refinement and infusion from one stage to the next.

Compared with the best-performing baselines for each metric (Table~\ref{Table_MAPE_Baselines}, PIMP stage), MFL-HH achieves substantial relative error reductions of 52.9\% for CC (1.38$\rightarrow$0.65), 45.4\% for LUT (3.02$\rightarrow$1.65), and 40.7\% for FF (3.0$\rightarrow$1.78). Moreover, MFL-HH reduces $\overline{\text{Res}}$, $\overline{\text{Per}}$, and $\overline{\text{All}}$ by 45.1\%, 23.9\%, and 38.2\%, respectively, demonstrating the effectiveness of this method in improving PIMP QoR prediction accuracy.

Importantly, MFL-E2E and MFL-HH achieve these improvements without additional data-generation costs, the dominant contributor to the overall computational cost, albeit at the expense of increased model complexity, as discussed in subsequent subsections.

\subsection{Comparing QoR Prediction Accuracy}
This section provides a comprehensive evaluation of the proposed models against three categories of reference methods: (1) HLS and PSYN QoR estimates reported by electronic design automation (EDA) tools: VitisHLS and Vivado; (2) five alternative GNN models (without MFL); and (3) three SOTA HLS-specific QoR prediction frameworks. We evaluate all ML models under consistent experimental settings, described in Section~\ref{Sec_Experimental_Setup}. In addition to common hyperparameters (such as embedding size), architecture-specific hyperparameters are tuned for each model, and the best-performing result for each model is selected and presented based on $\overline{\text{All}}$.

\subsubsection{Comparison with EDA Tools}
Table~\ref{Table_MAPE_Tool_Estimates} reports the QoR estimation accuracy of VitisHLS and Vivado PSYN relative to PIMP ground truth, using MAPE (\%) on transformed targets. Overall, Vivado PSYN provides more accurate resource estimates than VitisHLS, particularly for LUT (3.19\% vs. 9.18\%), FF (1.64\% vs. 6.63\%), and BRAM (22.45\% vs. 83.63\%). However, DSP remains the least accurately estimated resource at both stages, with errors exceeding 125\%. In contrast, VitisHLS provides more accurate CP and $T_{\text{exe}}$ estimates than Vivado PSYN, indicating that higher-fidelity stages do not necessarily yield more accurate estimates for all QoR metrics. The CC ground truth is obtained from VitisHLS reports; therefore, its estimation error is shown as zero, and the corresponding PSYN entry is marked as not available (NA).

Compared with the QoR estimates provided by EDA tools (Table~\ref{Table_MAPE_Tool_Estimates}), MFL-E2E ($G_{\text{hw}}$) and MFL-HH (Table~\ref{Table_MAPE_Ours}) outperform both tools across all comparable metrics except FF, for which Vivado PSYN achieves slightly lower error than MFL-HH (1.64\% vs. 1.78\%). Meanwhile, MFL-E2E ($G_{\text{sw}}$) outperforms VitisHLS across all metrics except for $T_{\text{exe}}$.

\subsubsection{Comparison with Alternative GNN Models}
\label{SUB_SEC_ALTERNATIVE_GNNs}
This evaluation assesses whether alternative GNN algorithms alone (without MFL) can achieve prediction accuracy comparable to our proposed models. To this end, we consider four widely adopted GNN models across various graph learning applications: GCN~\cite{kipf2016semi}, GIN~\cite{xu2018powerful}, PDN-APPNP~\cite{klicpera2019predict}, and MixHop~\cite{abu2019mixhop}. Additionally, some recent GNN models, including GNN-SKAN~\cite{li2025gnn}, TransGNN~\cite{zhang2024transgnn}, GATv2~\cite{brody2021attentive}, and GraphGPS~\cite{rampasek2022recipe} are adapted. Except for GNN-SKAN~\cite{li2025gnn}, the computational overhead of the other SOTA models made training prohibitively long and evaluation impractical.
\begin{table}[!t]
\centering
\caption{QoR estimation accuracy of Vitis HLS and Vivado (PSYN) on the MFL-HLS graph dataset, reported as MAPE (\%) on transformed targets}
\label{Table_MAPE_Tool_Estimates}
\setlength{\tabcolsep}{5pt}
\begin{tabularx}{\columnwidth}{c|ccccccc}
\toprule
\textbf{Tool (Stage)}
& \textbf{LUT}
& \textbf{FF}
& \textbf{DSP}
& \textbf{BRAM}
& \textbf{CP}
& \textbf{CC}
& $\boldsymbol{\textbf{T}_{\textbf{exe}}}$ \\
\midrule
Vitis (HLS)
& 9.18 & 6.63 &135.11 &83.63 &\underline{13.85} & 0  &\underline{2.01}\\
Vivado (PSYN)
&\underline{3.19} &\underline{1.64} &\underline{126.31} &\underline{22.45} &18.55 & NA &3.27  \\
\bottomrule
\end{tabularx}
\end{table}

\begin{table}[!t]
\centering
\caption{QoR prediction accuracy of alternative GNN architectures on the MFL-HLS graph dataset, reported as MAPE (\%) on transformed targets, averaged over 5 runs}
\label{Table_MAPE_SOTA_GNN}
\setlength{\tabcolsep}{1.5pt}
\renewcommand{\arraystretch}{1.1}
\scriptsize
\begin{tabularx}{\columnwidth}{@{}l|c|*{7}{>{\centering\arraybackslash}X}@{}}
\toprule
\textbf{Model} & \textbf{CDFG}
& \textbf{LUT} & \textbf{FF} & \textbf{DSP}
& \textbf{BRAM} & \textbf{CP} & \textbf{CC}
& $\boldsymbol{T}_{\textbf{exe}}$ \\
\midrule

\multirow{2}{*}{GCN~\cite{kipf2016semi}}
& $G_{\text{hw}}$ &\underline{2.27} & \underline{2.33}   &8.07  & 1.99 &\underline{8.27}& 1.71 &1.51\\
& $G_{\text{sw}}$ & 4.41 & 4.48 & 8.40 & 1.17 & 11.68 & 5.17 & 3.98 \\
\hline

\multirow{2}{*}{GIN~\cite{xu2018powerful}}
& $G_{\text{hw}}$ & 2.42 & 2.57 &9.08 &2.08 &8.37 &1.51 & 1.53 \\
& $G_{\text{sw}}$ & 5.66 & 4.95 & 8.94 & 2.95 & 11.22 & 5.50 & 6.21 \\
\hline

\multirow{2}{*}{PDN-APPNP~\cite{klicpera2019predict}}
& $G_{\text{hw}}$ &2.90  &2.96   &9.22   &2.22  &8.54  &1.15      &1.45 \\
& $G_{\text{sw}}$ &3.72  &3.84  &8.31  &1.27  &9.99  &3.94  &3.38  \\
\hline

\multirow{2}{*}{MixHop~\cite{abu2019mixhop}}
& $G_{\text{hw}}$ &2.4  &2.42 &8.22 &1.69  &8.54  &0.98  &1.16 \\
& $G_{\text{sw}}$ &3.8   &4.2   &\underline{7.92}   &1.2    &11.19   &4.26  &3.66\\
\hline

\multirow{2}{*}{GNN-SKAN~\cite{li2025gnn}}
& $G_{\text{hw}}$ & 2.40 & 2.41 & 8.99 & 1.69 & 8.46 & \underline{0.84} &\underline{1.07}\\
& $G_{\text{sw}}$ & 3.73 & 4.05 & 11.75 &\underline{0.94} & 10.56 & 4.03 & 3.49 \\

\bottomrule
\end{tabularx}
\end{table}

\begin{table}[!t]
\centering
\caption{QoR prediction accuracy of SOTA HLS frameworks on the MFL-HLS graph dataset, reported as MAPE (\%) on transformed targets, averaged over 5 runs}
\label{Table_MAPE_SOTA_Frameworks}
\setlength{\tabcolsep}{2pt}
\renewcommand{\arraystretch}{1.1}
\scriptsize
\begin{tabularx}{\columnwidth}{@{}l|c|*{7}{>{\centering\arraybackslash}X}@{}}
\toprule
\textbf{Model} & \textbf{Input}
& \textbf{LUT} & \textbf{FF} & \textbf{DSP}
& \textbf{BRAM} & \textbf{CP} & \textbf{CC}
& $\boldsymbol{T}_{\textbf{exe}}$ \\
\midrule

PNA~\cite{wu2021program}
& $G_{\text{sw}}$
& 3.24 & 3.33 & 9.38 &2.11 &9.81 & 2.51 & 3.17 \\

PLFM~\cite{taghipour2024hybrid}
& $G_{\text{sw}}$\&$G_{\text{hw}}$
& \underline{2.18} & \underline{2.21} & \underline{5.61} & \underline{1.24} & \underline{8.41} & \underline{1.56} & \underline{1.40} \\

AutoDSE~\cite{sohrabizadeh2022autodse}
& $G_{\text{sw}}$
&3.81 &4.25 &10.84 &2.41 &11.5 &4.51 & 3.95 \\

Jamal et al.\cite{jamal2023graph}
& $G_{\text{sw}} \& GGF$
&3.70 & 4.15 &8.50 &1.27 &10.88 &4.08 &3.56 \\

\bottomrule
\end{tabularx}
\end{table}

Table~\ref{Table_MAPE_SOTA_GNN} reports the QoR prediction accuracy of alternative GNN models (without MFL) using both $G_{\text{hw}}$ and $G_{\text{sw}}$. Compared with these models, the proposed MFL-HH model (Table~\ref{Table_MAPE_Ours}) consistently achieves lower Avg. MAPE in terms of $\overline{\text{Res}}$, $\overline{\text{Per}}$, and $\overline{\text{All}}$. Notably, MFL-HH achieves an overall MAPE ($\overline{\text{All}}$) of 2.68, compared with 3.67 for the best-performing alternative model, GCN~\cite{kipf2016semi} ($G_{\text{hw}}$), representing a 26.98\% relative error reduction.

When comparing models using the same CDFG type, MFL-E2E ($G_{\text{sw}}$) outperforms all alternative GNN models in overall MAPE ($\overline{\text{All}}$) and across all individual metrics except CP, for which PDN-APPNP achieves a lower MAPE (9.99\% vs. 10.49\%). In contrast, for $G_{\text{hw}}$, GCN~\cite{kipf2016semi}, MixHop~\cite{abu2019mixhop}, and GNN-SKAN~\cite{li2025gnn} achieve slightly lower overall MAPE than MFL-E2E.

Nevertheless, some alternative GNN models achieve lower prediction errors on individual metrics; for example, GNN-SKAN~\cite{li2025gnn} ($G_{\text{sw}}$) achieved a MAPE of 0.94 for BRAM, compared to 1.05 for MFL-HH($G_{\text{hw}}$).

\subsubsection{Comparison with SOTA HLS Frameworks}
Fair comparison with HLS frameworks is difficult because benchmarks, pragmas, CDFGs, target scaling, dataset sizes, model, and experimental settings, differ. The applicability of the proposed MFL models to existing open-source frameworks is also limited, as their datasets generally lack the complete set of multi\nobreakdash-fidelity QoR targets, which is required for MFL. Despite these challenges, the following representative GNN\nobreakdash-based frameworks are included in the evaluation, as their publicly available implementations enable reliable reproduction on the MFL-HLS dataset.

The PNA model~\cite{corso2020pna} is also adopted, since it was reported in \cite{wu2021program} as the best prediction performance using $G_{\text{hw}}$. Here, PNA~\cite{corso2020pna} is evaluated exclusively on $G_{\text{sw}}$ due to its high computational complexity coupled with larger $G_{\text{hw}}$ sizes. The best-performing model presented in AutoDSE~\cite{sohrabizadeh2022autodse} is also included for comparison. This model incorporates a graph transformer backbone with jumping-knowledge~\cite{xu2018representation} and node-attention mechanisms. The dedicated pragma-node representation introduced in this framework is extended to accommodate the broader set of pragmas in the MFL-HLS dataset. Additionally, the PLFM~\cite{taghipour2024hybrid} model is considered, in which hybrid CDFG representations are exploited by simultaneously learning from $G_{\text{sw}}$ and $G_{\text{hw}}$ and fusing their respective PIMP predictions. Moreover, we implement and evaluate ~\cite{jamal2023graph} on our dataset, offering pragma information as graph global features (GGF).

Compared with the aforementioned SOTA frameworks (Table~\ref{Table_MAPE_SOTA_Frameworks}), the proposed MFL-E2E models achieve lower overall MAPE than PNA and AutoDSE, both of which rely on single-graph representations. However, PLFM~\cite{taghipour2024hybrid}, which exploits hybrid CDFG representations, outperforms both MFL-E2E models in terms of overall prediction accuracy, highlighting the benefits of integrating complementary information from $G_{\text{hw}}$ and $G_{\text{sw}}$. In contrast, MFL-HH, which combines hybrid CDFG representations with hierarchical MFL, outperforms all three SOTA frameworks across all seven QoR metrics. Specifically, compared with PLFM~\cite{taghipour2024hybrid}, the best-performing SOTA framework, MFL-HH achieves relative MAPE reductions of 14.95\%, 19.26\%, and 17.03\% across resource, performance, and all QoR metrics combined, respectively.

\subsection{Design Space Exploration}
HLS DSE is formulated as a discrete MOOP. For a given HLS 
design, let $\boldsymbol{d} = (d_1,\, d_2,\, \dots,\, d_n)$ 
be a design configuration vector drawn from a discrete design 
space $\mathcal{D}$, where $d_k$ is a design variable 
corresponding to a particular pragma, taking values from a 
finite discrete domain $\mathcal{D}_k$, and $n$ is the total 
number of design variables. The design space $\mathcal{D}$ 
is defined as 
$\mathcal{D} = \prod_{k=1}^{n}\mathcal{D}_k$. For each $\boldsymbol{d} \in \mathcal{D}$, the synthesis and implementation 
process yields an objective vector 
$\mathcal{F}(\boldsymbol{d}) = 
(\mathcal{F}_1(\boldsymbol{d}),\, 
\mathcal{F}_2(\boldsymbol{d}),\, \dots,\, 
\mathcal{F}_m(\boldsymbol{d}))$, where each function 
$\mathcal{F}_{\ell}$ represents a specific design objective 
to be optimized simultaneously with the others, and $m$ is 
the total number of objectives. The mapping from the design 
space $\mathcal{D}$ to the objective space $\mathcal{Y}$ is 
defined as $\mathcal{H}: \mathcal{D} \to \mathcal{Y}$, where 
$\mathcal{H}(\boldsymbol{d}) = \mathcal{F}(\boldsymbol{d})$ 
and $\mathcal{Y} = \{\mathcal{F}(\boldsymbol{d}) \mid 
\boldsymbol{d} \in \mathcal{D}\}$.

This evaluation focuses on bi-objective DSE, where 
$\mathcal{F}_{\mathfrak{c}}(\boldsymbol{d})$ represents 
the \emph{area} as the cost function and 
$\mathcal{F}_{\mathfrak{p}}(\boldsymbol{d})$ denotes 
the \emph{execution time} as the performance function, 
both of which are minimized. The area, denoted as $A$, 
serves as a unified measure of FPGA resource utilization. 
It is computed as the arithmetic mean of the normalized 
utilization ratios ($R_r$) of the primary FPGA resources, 
as defined in Eq.~\ref{Eq_Area}.
\begin{equation}
\label{Eq_Area}
A = \frac{1}{|\mathcal{M}|} \sum_{r \in \mathcal{M}} R_r,
\quad \mathcal{M} = \{\text{LUT}, \text{FF}, \text{DSP}, \text{BRAM}\}
\end{equation}
\noindent where, for a given resource type $r$, the normalized 
utilization ratio is defined as 
$R_r = R_r^{\text{used}}/R_r^{\text{available}}$, with 
$R_r^{\text{used}}$ and $R_r^{\text{available}}$ denoting the 
number of used and total available resources of type $r$ on 
the target FPGA device, respectively. The ground-truth area 
$A$ is computed from the PIMP QoR report, while the predicted 
area $\hat{A}$ is computed from the corresponding predicted 
resource utilization values.

The bi-objective optimization problem is expressed as 
$\min_{\boldsymbol{d}\in\mathcal{D}} \mathcal{F}(\boldsymbol{d})$, 
where $\mathcal{F}(\boldsymbol{d}) = 
(\mathcal{F}_{\mathfrak{c}}(\boldsymbol{d}), 
\mathcal{F}_{\mathfrak{p}}(\boldsymbol{d}))$. 
A design configuration $\boldsymbol{d}'$ dominates another 
configuration $\boldsymbol{d}$, denoted by 
$\boldsymbol{d}' \prec \boldsymbol{d}$, if 
$\mathcal{F}_{\ell}(\boldsymbol{d}') \leq 
\mathcal{F}_{\ell}(\boldsymbol{d})$ for all 
$\ell \in \{\mathfrak{c},\mathfrak{p}\}$, with strict 
inequality for at least one objective. The Pareto-optimal 
set, denoted by $\mathcal{P}^{*} \subseteq \mathcal{D}$, 
comprises all non-dominated design configurations, 
formally defined as
\begin{equation}
\label{eq_pareto_set}
\mathcal{P}^{*} = 
\{\boldsymbol{d} \in \mathcal{D} \mid 
\nexists\, \boldsymbol{d}' \in \mathcal{D}: 
\boldsymbol{d}' \prec \boldsymbol{d}\}.
\end{equation}

\subsubsection{Pareto Optimal Configuration Identification (POCI)}
This section evaluates DSE performance using POCI, which 
assesses the ability of prediction models or tools to 
correctly identify Pareto-optimal configurations. Given 
POCI's set-based nature, \emph{recall} and \emph{precision} 
are used as quantitative metrics. Recall measures the 
proportion of ground-truth Pareto-optimal configurations 
correctly identified by the prediction model, whereas 
precision measures the proportion of predicted Pareto-optimal 
configurations that are truly Pareto-optimal. These metrics 
are defined as
\begin{equation}
\label{eq_recall}
\text{Recall}~(\%) =
\frac{|\mathcal{P}^{*}_{\text{truth}} \cap 
        \mathcal{P}^{*}_{\text{pred}}|}
     {|\mathcal{P}^{*}_{\text{truth}}|} \times 100,
\end{equation}
\begin{equation}
\label{eq_precision}
\text{Precision}~(\%) =
\frac{|\mathcal{P}^{*}_{\text{truth}} \cap 
        \mathcal{P}^{*}_{\text{pred}}|}
     {|\mathcal{P}^{*}_{\text{pred}}|} \times 100.
\end{equation}
\noindent where $\mathcal{P}^{*}_{\text{truth}}$ and 
$\mathcal{P}^{*}_{\text{pred}}$ denote the ground-truth 
and predicted Pareto-optimal configuration sets for a 
given HLS design, respectively, and $|\cdot|$ denotes 
the cardinality of a set.

\begin{figure}[t!]
\centering
\includegraphics[width=2.5in]{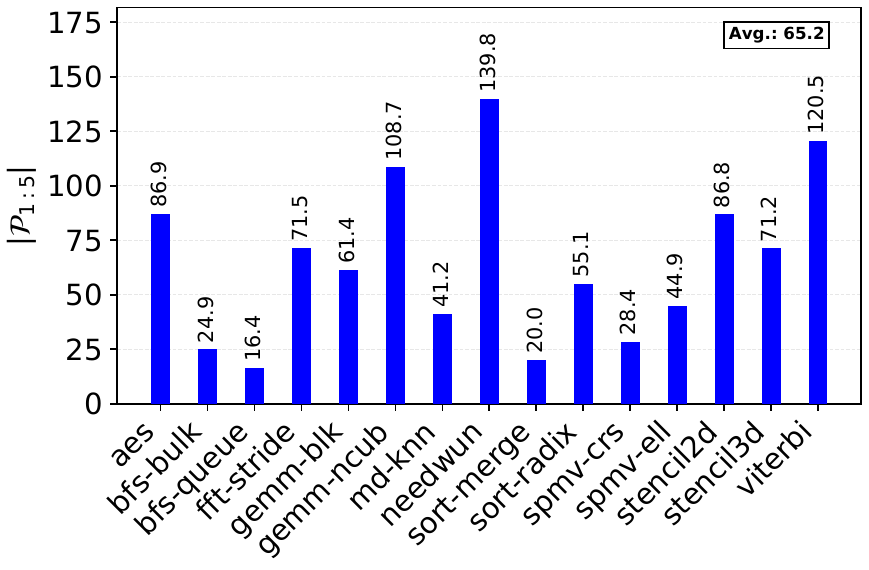}
\caption{Avg. size of the near Pareto-optimal set ($\mathcal{P}_{1:5}$).}
\label{fig_ParetoSet_Size}
\end{figure}

For most designs in our dataset, the objective space is 
densely populated, while the first-rank Pareto set contains 
relatively few configurations. Evaluating POCI exclusively 
on this set can make recall and precision highly sensitive 
to misclassification and minor QoR prediction errors. 
Moreover, in practical HLS DSE, configurations close to 
the Pareto front may differ negligibly in area and 
performance and can therefore represent competitive 
alternatives. To account for such configurations, we extend 
the evaluation to the first $K$ Pareto ranks and define 
a rank-based set of optimal and near-optimal configurations as
\begin{equation}
\label{eq_union_pareto_optimal}
\mathcal{P}_{1:K} = \bigcup_{q=1}^{K} \mathcal{P}^{(q)},
\end{equation}
\noindent where $\mathcal{P}^{(q)}$ denotes the set of 
configurations assigned to the $q$-th Pareto rank through 
successive non-dominated sorting. By definition, 
$\mathcal{P}_{1:1} = \mathcal{P}^{(1)} = \mathcal{P}^{*}$. 
In the following POCI evaluation, we set $K=5$ and replace 
$\mathcal{P}^{*}_{\text{truth}}$ and 
$\mathcal{P}^{*}_{\text{pred}}$ in 
Eqs.~\eqref{eq_recall} and \eqref{eq_precision} with 
$\mathcal{P}_{1:5,\text{truth}}$ and 
$\mathcal{P}_{1:5,\text{pred}}$, respectively.
Figure~\ref{fig_ParetoSet_Size} illustrates the average 
cardinality of $\mathcal{P}_{1:5,\text{truth}}$ for each 
HLS design across multiple runs.

In the POCI evaluation, QoR predictions for unseen HLS 
designs are obtained using the fine-tuned models, following 
the model evaluation procedure described in 
Section~\ref{Subsec_Evaluation}. The predicted QoR values 
are inverse-transformed to their original scales, and the 
resulting area and execution time are normalized across 
all configurations of each design.

For each of the 15~HLS designs, 25~independent trials 
are conducted to simulate practical DSE scenarios in which 
designers explore different subsets of pragma combinations. 
In each trial, a random subset comprising 40\% to 100\% 
of the design space is selected to evaluate POCI performance 
across varying design space sizes and improve the 
statistical robustness of the evaluation.

Since most existing SOTA GNN\nobreakdash-based frameworks primarily focus on QoR prediction, POCI performance is generally not reported in these works. Nevertheless, for comparison, the evaluation includes two EDA tools (VitisHLS and Vivado PSYN), GCN~\cite{kipf2016semi} as the best-performing alternative GNN model (Table~\ref{Table_MAPE_SOTA_GNN}), and PLFM~\cite{taghipour2024hybrid}, the best-performing SOTA GNN\nobreakdash-based framework.

\subsubsection{POCI Results and Analysis}
Tables~\ref{Table_POCI_Recall_Stats} and~\ref{Table_POCI_Precision_Stats} summarize the POCI evaluation results as the mean, median, and standard deviation (STD) of recall and precision.

Regarding recall, both MFL-E2E models improve upon their corresponding baselines in mean recall, although the improvement for $G_{\text{sw}}$ is negligible. For instance, MFL-E2E ($G_{\text{hw}}$) achieves a mean recall of 54.27\%, compared with 51.76\% for its baseline. Furthermore, MFL-HH and PLFM~\cite{taghipour2024hybrid} achieve the best and second-best results, respectively, in terms of both mean and median recall. Among the GNN\nobreakdash-based models using a single graph representation, MFL-E2E ($G_{\text{hw}}$) achieves the highest mean and median recall. Although the EDA tools, VitisHLS and Vivado PSYN, exhibit lower STDs than all learning-based models, MFL-HH achieves the lowest STD among the learning-based models. In terms of mean recall, MFL-HH achieves 63.27\%, representing relative improvements of 54.02\% and 11.89\% over VitisHLS and PLFM~\cite{taghipour2024hybrid}.

\begin{table}[!t]
\centering
\caption{Statistical results of POCI \emph{recall} across all designs (25 runs/design) and varying design space sizes}
\label{Table_POCI_Recall_Stats}
\setlength{\tabcolsep}{4pt}
\renewcommand{\arraystretch}{1.1}
\scriptsize
\begin{tabularx}{\columnwidth}{@{}l|*{3}{>{\centering\arraybackslash}X}@{}}
\toprule
\textbf{Model or Tool (Input)} & \textbf{Avg.} $\uparrow$ & \textbf{Median} $\uparrow$ & \textbf{STD} $\downarrow$ \\
\midrule
Baseline ($G_{\text{hw}}$) & 51.76 & 52.17 & 18.96 \\
Baseline ($G_{\text{sw}}$) & 49.47 & 53.57 & 21.55 \\
PLFM~\cite{taghipour2024hybrid} ($G_{\text{hw}}$\&$G_{\text{sw}}$) & \underline{56.55} & \underline{59.04} & 16.79 \\
GCN~\cite{kipf2016semi} ($G_{\text{hw}}$)      & 48.56 & 52.38 & 18.34 \\
\hline
VitisHLS                   & 40.43 & 41.55 & \textbf{\underline{11.36}} \\
Vivado PSYN                 & 46.56 & 45.86 & \underline{13.68} \\
\hline
MFL-E2E ($G_{\text{hw}}$)  & 54.27 & 58.05 & 18.67 \\
MFL-E2E ($G_{\text{sw}}$)  & 49.51 & 52.39 & 21.26 \\
MFL-HH ($G_{\text{hw}}$\&$G_{\text{sw}}$) & \textbf{\underline{63.27}} & \textbf{\underline{64.66}} & 16.44 \\
\bottomrule
\end{tabularx}
\par\vspace{3pt}
\noindent
\parbox{\columnwidth}{\raggedright\fontsize{5pt}{7pt}\selectfont
\textbf{Note-1}: $\uparrow$: Higher is better; $\downarrow$: Lower is better.
\textbf{Note-2}: Bold-underlined: Best Result; Underlined: Second-best results.
}
\end{table}
\begin{table}[!t]
\centering
\caption{Statistical results of POCI \emph{precision} across all designs (25 runs/design) and varying design space sizes}
\label{Table_POCI_Precision_Stats}
\setlength{\tabcolsep}{4pt}
\renewcommand{\arraystretch}{1.1}
\scriptsize
\begin{tabularx}{\columnwidth}{@{}l|*{3}{>{\centering\arraybackslash}X}@{}}
\toprule
\textbf{Model or Tool (Input)} & \textbf{Avg.} $\uparrow$ & \textbf{Median} $\uparrow$ & \textbf{STD} $\downarrow$ \\
\midrule
Baseline ($G_{\text{hw}}$) & 37.35 & 35.36 & 15.88 \\
Baseline ($G_{\text{sw}}$) & 40.22 & 42.06 & \underline{15.81} \\
PLFM~\cite{taghipour2024hybrid} ($G_{\text{hw}}$\&$G_{\text{sw}}$) & 50.74 & 53.34 & 18.91 \\
GCN~\cite{kipf2016semi} ($G_{\text{hw}}$)      & 45.78 & 48.15 & 21.01 \\
\hline
VitisHLS                   & 56.72 & 57.78 & 20.97 \\
Vivado PSYN                 & \underline{60.37} & \underline{61.90} & 17.33 \\
\hline
MFL-E2E ($G_{\text{hw}}$)  & 47.20 & 47.69 & 20.51 \\
MFL-E2E ($G_{\text{sw}}$)  & 46.48 & 43.83 & 22.94 \\
MFL-HH ($G_{\text{hw}}$\&$G_{\text{sw}}$) & \textbf{\underline{61.70}} & \textbf{\underline{63.15}} & \textbf{\underline{14.49}} \\
\bottomrule
\end{tabularx}
\par\vspace{3pt}
\noindent
\parbox{\columnwidth}{\raggedright\fontsize{5pt}{7pt}\selectfont
\textbf{Note-1}: $\uparrow$: Higher is better; $\downarrow$: Lower is better.
\textbf{Note-2}: Bold-underlined: Best Result; Underlined: Second-best results.
}
\end{table}

\begin{figure}[!t]
\centering
\includegraphics[width=2.5 in]{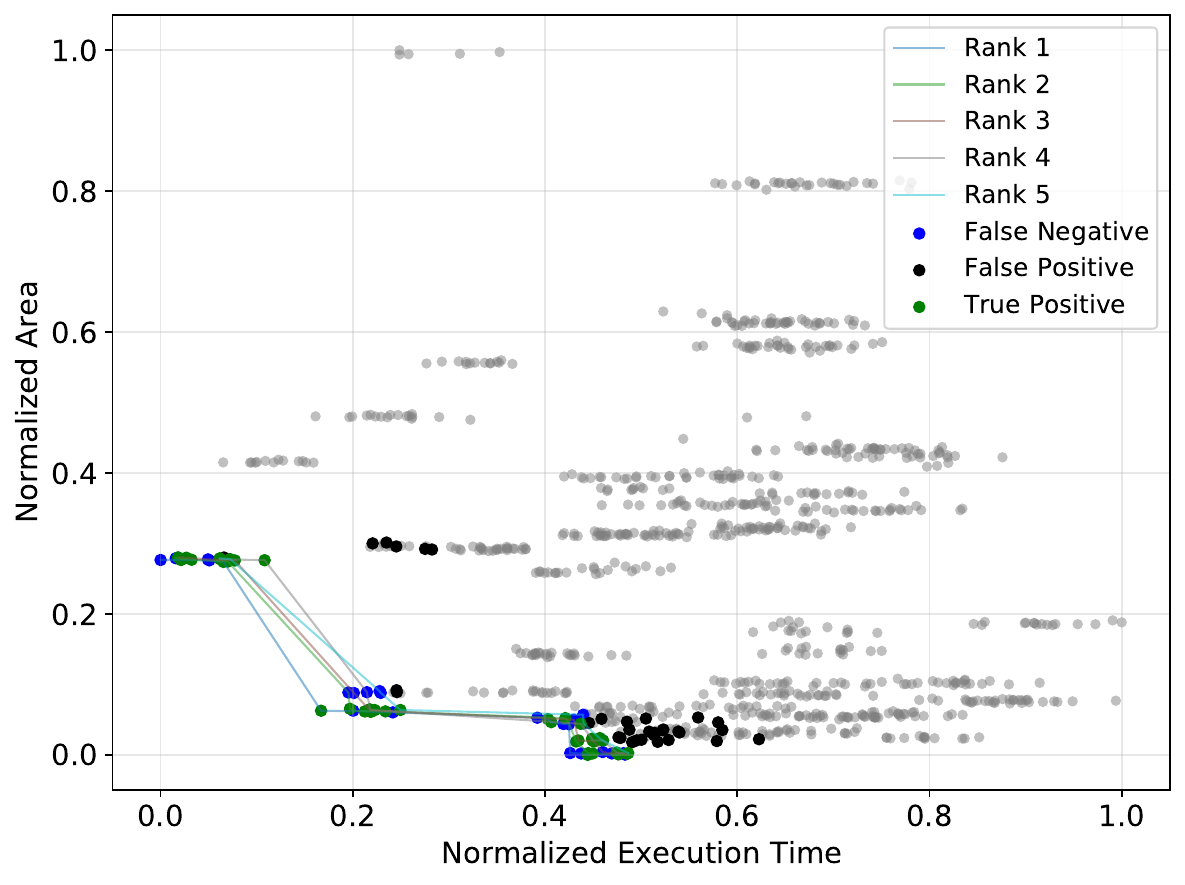}
\caption{Example of POCI evaluation results of MFL-HH model with 5~Pareto rank for \emph{STENCIL3D} design. For better visualization, 50\% of the design space is populated. }
\label{fig_precision_POCI_aes}
\end{figure}

In terms of precision, both MFL-E2E models outperform their corresponding baselines in mean and median precision, although they exhibit higher STDs. For instance, MFL-E2E ($G_{\text{hw}}$) improves the mean precision from 37.35\% to 47.20\%. Consistent with the QoR prediction (Table~\ref{Table_MAPE_Ours}) and recall results, MFL-E2E benefits more from multi\nobreakdash-fidelity learning when using $G_{\text{hw}}$. Unlike the recall results, both EDA tools outperform MFL-E2E and the competing learning-based models in terms of mean and median precision. Nevertheless, MFL-HH achieves the best results across all three statistical metrics, with a mean of 61.70\%, a median of 63.15\%, and an STD of 14.49\%. In terms of mean precision, MFL-HH improves by 8.78\% and 21.60\% over VitisHLS and PLFM~\cite{taghipour2024hybrid}, respectively, with the latter achieving the highest mean precision among the competing learning-based models.

Figure~\ref{fig_precision_POCI_aes} presents an example of the POCI evaluation results obtained using the MFL-HH model with five Pareto ranks for the \emph{STENCIL3D} design. In this example, the ground-truth set contains 65 near-Pareto-optimal configurations, while MFL-HH identifies 69 configurations, including 35 true positives (TPs) and 34 false positives (FPs), with 30 false negatives (FNs), yielding a recall of 53.85\% and a precision of 50.72\%.

\subsubsection{Inverted Generational Distance (IGD)}
Complementing POCI recall and precision, IGD~\cite{fonseca2009evolutionary} measures the
average minimum Euclidean distance from the ground-truth Pareto front (PF)
to the predicted PF in the objective space, irrespective of
configuration identity. Using the previously defined
Pareto-optimal configuration sets, IGD is expressed as
\begin{equation}
\label{eq:igd}
\mathrm{IGD} =
\frac{1}{|\mathcal{P}^{*}_{\text{truth}}|}
\sum_{\boldsymbol{d}\in\mathcal{P}^{*}_{\text{truth}}}
\min_{\hat{\boldsymbol{d}}\in\mathcal{P}^{*}_{\text{pred}}}
\delta(\boldsymbol{d},\hat{\boldsymbol{d}}),
\end{equation}
\noindent where
\begin{equation}
\label{eq:igd_delta}
\delta(\boldsymbol{d},\hat{\boldsymbol{d}}) =
\sqrt{
\sum_{\ell\in\{\mathfrak{c},\mathfrak{p}\}}
\left(
\widetilde{\mathcal{F}}_{\ell}(\boldsymbol{d}) -
\widetilde{\mathcal{F}}_{\ell}(\hat{\boldsymbol{d}})
\right)^2
}.
\end{equation}
Here, $\widetilde{\mathcal{F}}_{\ell}$ denotes the real-scale
objective values min--max normalized using the ground-truth
PF bounds to account for differences in objective scales.
Lower IGD values indicate better PF approximation accuracy.
\begin{table}[!t]
\centering
\caption{Statistical results of Avg. IGD across all designs with varying design space sizes (1st-rank PF, 25 runs/design)}
\label{Table_IGD_Stats}
\setlength{\tabcolsep}{4pt}
\renewcommand{\arraystretch}{1.1}
\scriptsize
\begin{tabularx}{\columnwidth}{@{}l|*{3}{>{\centering\arraybackslash}X}@{}}
\toprule
\textbf{Model or Tool (Input)}
& \textbf{Avg.} $\downarrow$
& \textbf{Median} $\downarrow$
& \textbf{STD} $\downarrow$ \\
\midrule
Baseline ($G_{\text{hw}}$)
& 8.06578 & 0.24068 & 31.79610 \\
Baseline ($G_{\text{sw}}$)
& 2.04158 & 0.34589 & 6.18925 \\
PLFM~\cite{taghipour2024hybrid} ($G_{\text{hw}}$\&$G_{\text{sw}}$)
& 15.76039 & \textbf{\underline{0.14400}} & 83.04545 \\
GCN~\cite{kipf2016semi} ($G_{\text{hw}}$)
& 1.56798 & 0.24077 & \underline{5.10023} \\
\hline
VitisHLS
& 48.68051 & 0.54374 & 237.16713 \\
Vivado PSYN
& 4.94483 & 0.29416 & 11.29556 \\
\hline
MFL-E2E ($G_{\text{hw}}$)
& \underline{1.24921} & 0.16782 & 7.76305 \\
MFL-E2E ($G_{\text{sw}}$)
& 2.28798 & 0.28313 & 7.23658 \\
MFL-HH ($G_{\text{hw}}$\&$G_{\text{sw}}$)
& \textbf{\underline{0.66478}}
& \underline{0.15447}
& \textbf{\underline{2.08508}} \\
\bottomrule
\end{tabularx}
\par\vspace{3pt}
\noindent
\parbox{\columnwidth}{\raggedright\fontsize{5pt}{7pt}\selectfont
\textbf{Note-1}: $\downarrow$: Lower is better.
\textbf{Note-2}: Bold-underlined: Best result;
Underlined: Second-best result.
}
\end{table}
Table~\ref{Table_IGD_Stats} presents the IGD statistics across the evaluated models and EDA tools. MFL-HH achieves the lowest average IGD and STD, reducing the average IGD by 98.63\% and 57.60\% compared with VitisHLS and the best competing learning-based model (GCN), respectively. Although PLFM achieves the lowest median, both PLFM and VitisHLS exhibit substantially higher average IGD and STD values, suggesting the presence of extreme outliers that inflate their averages.

\subsection{DSE Runtime}
\subsubsection{Implementation using EDA tool}
\begin{figure}[!t]
\centering
\includegraphics[width=2.8 in]{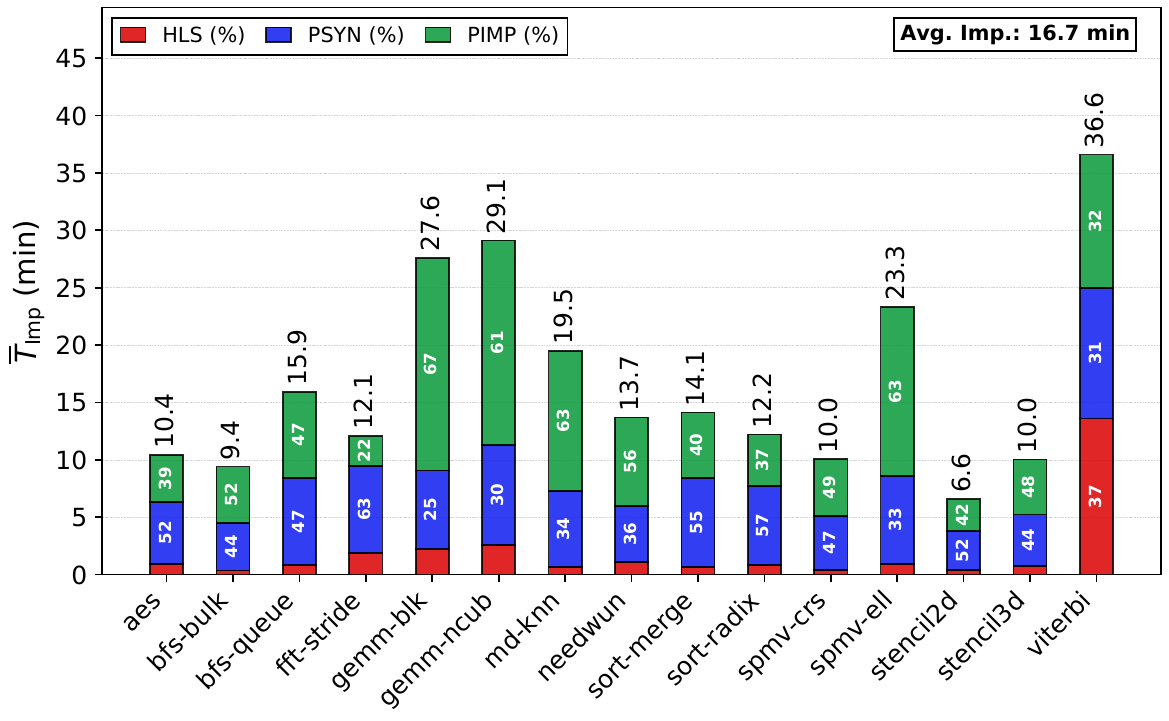}
\caption{Avg. synthesis and implementation runtime.}
\label{fig_dataset_impl_time}
\end{figure}

For a target design with design space size $|\mathcal{D}|$ (Fig.~\ref{Dataset_Configuration}), the exhaustive implementation time ($T_{\text{Exh}}$) is the total time required to obtain the actual resource and performance metrics of all configurations from PIMP reports using EDA tool, formulated as $T_{\text{Exh}} = \sum_{i=1}^{|\mathcal{D}|} T_{\text{Imp}}^{(i)}$, where $T_{\text{Imp}}^{(i)}$ denotes the total synthesis and implementation time of the $i$-th configuration in $\mathcal{D}$. However, to simplify the evaluation, we use the per-configuration Avg. synthesis and implementation time ($\overline{T}_{\text{Imp}}$), so that $T_{\text{Exh}} = |\mathcal{D}| \times \overline{T}_{\text{Imp}}$. Figure~\ref{fig_dataset_impl_time} presents $\overline{T}_{\text{Imp}}$ as stacked bars, showing each fidelity stage's contribution independently. The dominant stage varies across designs. For example, PSYN accounts for the largest portion for aes (52\%) and fftstride (63\%), while PIMP dominates for gemm-blk (67\%) and gemm-ncub (61\%). The complete synthesis and implementation flow takes an Avg. of \SI{16.7}{minutes} per configuration.

\begin{table}[!t]
\centering
\caption{Avg. CDFG generation runtime}
\label{tab_cdfg_time}
\setlength{\tabcolsep}{5pt}
\renewcommand{\arraystretch}{1.1}
\footnotesize
\begin{tabular}{lcc}
\toprule
\textbf{CDFG} &
\textbf{Per Config. (second)} &
\textbf{Per Design (minute)} \\
\midrule
$G_{\text{sw}}$ & 0.5 & 16.01 \\
$G_{\text{hw}}$ & 5.9 & 188.88 \\
$G_{\text{sw}} \& G_{\text{hw}}$ & 6.4 & 204.89 \\
\bottomrule
\end{tabular}
\end{table}
\subsubsection{GNN\nobreakdash-based Models with Transfer Learning}
\begin{figure}[!t]
\centering
\includegraphics[width=2.7 in]{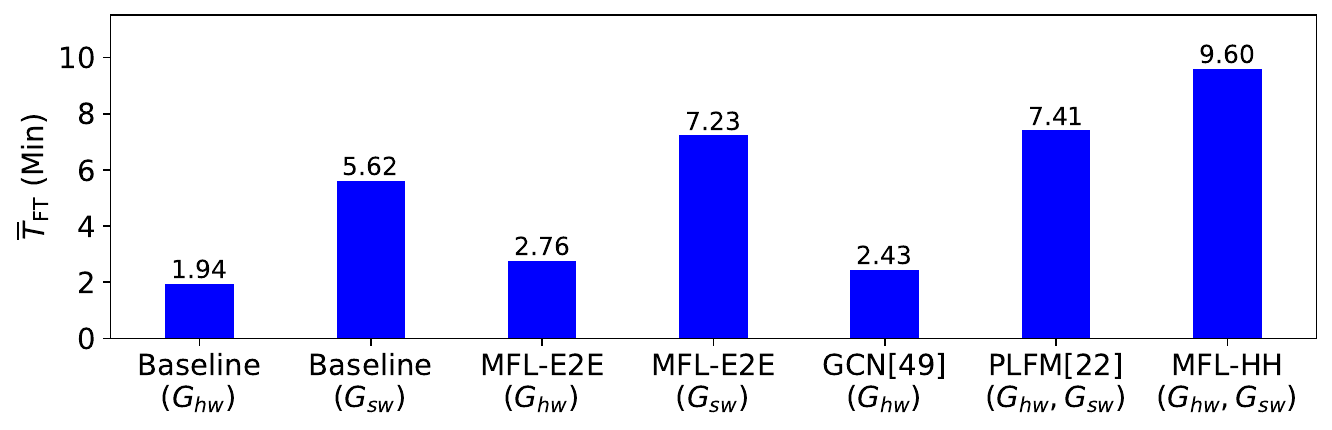}
\caption{Per-design per-model Avg. fine-tuning and inference runtime (on GPU).}
\label{fig_model_ft_time}
\end{figure}

The total DSE runtime for GNN\nobreakdash-based HLS models comprises three components: 1) the CDFG generation time for all configurations of a design ($|\mathcal{D}| \times \overline{T}_{\text{CDFG}}$), where $\overline{T}_{\text{CDFG}}$ denotes the per-configuration Avg. CDFG generation time. As given in table~\ref{tab_cdfg_time}, $\overline{T}_{\text{CDFG}}$ is approximately 5.9 seconds for $G_{\text{hw}}$ and a sub-second for $G_{\text{sw}}$; 2) the data generation time for the unseen target design ($N_{\text{tar}} \times \overline{T}_{\text{Imp}}$), where $N_{\text{tar}}$ denotes the number of target samples (200 in this work); and 3) the combined per-design Avg. fine-tuning and inference time ($\overline{T}_{\text{FT}}$). Among these three components, only $\overline{T}_{\text{FT}}$ is model-dependent, as increasing model complexity can increase fine-tuning time. The total DSE time using a GNN model is formulated as:
\begin{equation}
    T_{\text{GNN}} = (|\mathcal{D}| \times \overline{T}_{\text{CDFG}}) + (N_{\text{tar}} \times \overline{T}_{\text{Imp}}) + \overline{T}_{\text{FT}}.
\end{equation}
Figure~\ref{fig_model_ft_time} presents the Avg. GPU fine-tuning time per design for different models. Models using $G_{\text{sw}}$ exhibit longer fine-tuning times than those using $G_{\text{hw}}$, partly due to differences in model settings. Since $G_{\text{hw}}$ graphs are generally larger than $G_{\text{sw}}$ graphs, different embedding dimensions and batch sizes were adopted to accommodate GPU memory constraints (Section~\ref{Sec_Experimental_Setup}). The increased computational complexity of the hybrid MFL-HH architecture results in the longest fine-tuning time (\SI{9.60}{min}), followed by PLFM and MFL-E2E ($G_{\text{sw}}$). In contrast, the Baseline ($G_{\text{hw}}$) has the shortest runtime (\SI{1.94}{min}), followed by GCN ($G_{\text{hw}}$).
\subsection{DSE Speedup}
\begin{figure}[!t]
\centering
\includegraphics[width=2.7in]{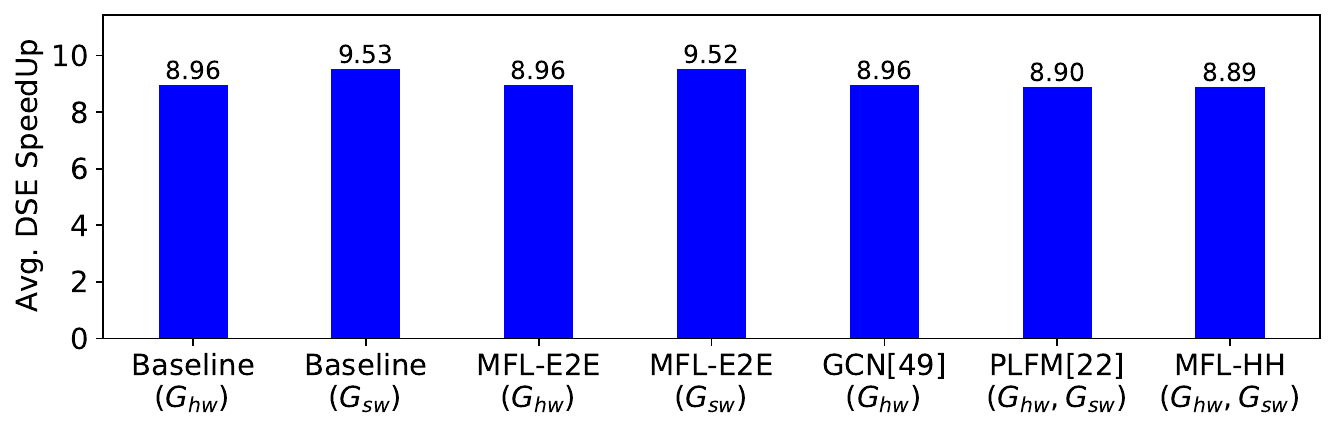}
\caption{Avg. DSE speedup of GNN\nobreakdash-based models ($|\mathcal{D}|=100\%$, $N_{\text{tar}}=200$).}
\label{fig_speedup}
\end{figure}

To quantify the DSE runtime\footnote{DSE runtime and speedup calculations assume a sequential implementation of HLS design configurations and CDFG compilation on a single-core CPU, without parallel execution, to ensure a consistent comparison independent of available computational resources.} benefit, the total DSE runtime of the GNN\nobreakdash-based models is compared with the exhaustive implementation runtime using Vivado (PIMP). The DSE speedup for each design is calculated as $\text{Speedup} = T_{\text{Exh}}/T_{\text{GNN}}$, where $T_{\text{Exh}}$ and $T_{\text{GNN}}$ denote the exhaustive and GNN\nobreakdash-based DSE runtimes.
%
Figure~\ref{fig_speedup} compares the Avg. DSE speedup across 15~designs for each model, with $N_{\text{tar}}=200$. Overall, the baseline models achieve marginally higher speedups than their corresponding MFL-E2E counterparts, indicating that the additional computational overhead introduced by MFL-E2E has a negligible impact on the overall DSE time.

When comparing based on CDFG type, models using $G_{\text{sw}}$ achieve higher speedups than those using $G_{\text{hw}}$, despite longer fine-tuning times, because their CDFG generation overhead is substantially lower (Table~\ref{tab_cdfg_time}). Consequently, hybrid models such as PLFM and MFL-HH show slightly lower speedups because they use both CDFG types. Nevertheless, fine-tuning and CDFG generation account for only a small fraction of the overall DSE time, which is largely dominated by labeled-sample generation in the target domain. Table~\ref{tab_dse_time_breakdown} reports the DSE runtime breakdown for MFL-HH. Although it requires approximately five times longer fine-tuning time than the Baseline ($G_{\text{hw}}$), fine-tuning and CDFG generation account for only \SI{0.27}{\percent} and \SI{5.76}{\percent} of its Avg. total DSE runtime, respectively. In contrast, generating labeled samples through synthesis and implementation dominates the DSE runtime, accounting for approximately \SI{92.68}{\percent} of the total runtime. 

\begin{table}[!t]
\centering
\caption{DSE time breakdown and speedup for MFL-HH across all 15 designs ( $|\mathcal{D}|=100\%$, $N_{\text{tar}}=200$)}
\label{tab_dse_time_breakdown}
\setlength{\tabcolsep}{3pt}
\renewcommand{\arraystretch}{1.15}
\footnotesize
\begin{tabular}{lrrr}
\toprule
\textbf{DSE component} &
\textbf{Avg. (min)} &
\textbf{Total (min)} &
\textbf{Cont. (\%)} \\
\midrule
CDFG generation  & 204.89   & 3,073.28   & 5.76  \\
Data generation  & 3,340.00 & 50,100.00  & 93.97 \\
Fine-tuning      & 9.60     & 144.00     & 0.27  \\
\midrule
\textbf{Total ($T_{\text{GNN}}$)}
& \textbf{3,554.49} & \textbf{53,317.28} & \textbf{100} \\
\midrule
Exhaustive ($T_{\text{Exh}}$)
& 32,008.11 & 480,121.60 & -- \\
\midrule
Avg. speedup ($\times$)
& \multicolumn{3}{c}{\textbf{8.89}} \\
\bottomrule
\end{tabular}
\end{table}

\subsection{Discussion}
The experimental findings highlight the limitations of existing graph learning approaches, the benefits of multi\nobreakdash-fidelity modeling, and the remaining challenges:

\noindent\textbf{(1)}~The QoR prediction performance of established GNN models (Table~\ref{Table_MAPE_SOTA_GNN}) highlighted the need for more expressive learning frameworks that incorporate HLS-specific characteristics and complementary information. The MFL for GNN-based models proposed in this work is an effective strategy for addressing this need. Despite improved overall QoR prediction accuracy, accurate CP prediction remains a significant challenge, highlighting the need for further investigation.

\noindent\textbf{(2)}~The accuracy improvements for both single-input and hybrid graph learning come at the cost of slightly lower DSE speedup, particularly for MFL-HH.
However, incorporating lower-fidelity labels incurs no additional data-generation cost.

\noindent\textbf{(3)}~While the proposed models remain computationally practical for processing large CDFGs, generating 200 labeled target-domain samples for model adaptation adds overhead. This requirement stems from the limited generalization capability of GNNs and domain shifts across unseen designs. Though far below exhaustive DSE cost, this overhead motivates more sample-efficient adaptation.

\noindent\textbf{(4)}~Despite improvements in QoR prediction performance, accurately identifying Pareto-optimal configurations remains challenging and warrants further investigation, particularly for complex designs with densely distributed objective values. Even small prediction errors can alter dominance relationships, leading to the misclassification of Pareto-optimal and non-Pareto-optimal configurations.

\subsection{Future Works}
The MFL-HLS framework uses equal numbers of HLS, PSYN, and PIMP target-domain samples during transfer learning, despite the lower cost of lower-fidelity samples. Future work will focus on reducing adaptation costs and improving DSE efficiency through GNN\nobreakdash-based progressive design space refinement, leveraging more inexpensive HLS samples and progressively fewer PSYN and PIMP samples. Additionally, an MFL-compatible sampling strategy will be explored to prioritize Pareto-optimal or near-Pareto-optimal configurations over random sampling. Future work will also extend the MFL-HLS dataset by incorporating more recent, complex, and diverse HLS benchmarks and FPGA devices.

\section{Conclusion} \label{SEC_CONC}
In this work, we presented MFL-HLS, a multi\nobreakdash-fidelity 
and multi-task graph learning framework for QoR prediction and 
automated DSE for agile HLS-based DSA development. By exploiting 
nonlinear cross-stage and cross-metric relationships across HLS, 
PSYN, and PIMP, the proposed models demonstrate the benefits of 
incorporating complementary multi\nobreakdash-fidelity information 
beyond conventional graph representation learning. Experimental 
evaluation reveals that our best-performing model achieves relative 
MAPE reductions of 38.25\%, 26.98\%, and 17.03\% on transformed 
QoR targets over the baseline without MFL, the best-performing 
established GNN architecture, and the SOTA GNN\nobreakdash-based 
HLS framework, respectively, averaged across four resource and 
three performance metrics. In terms of DSE quality, our 
best-performing model outperforms the HLS tool and the 
best-performing competing GNN\nobreakdash-based methods, with 
relative gains of 54.0\% and 11.89\% in Pareto-optimal configuration 
recall and 8.78\% and 21.60\% in precision, respectively. It further 
reduces the first-rank Pareto front approximation error by 
98.63\% and 57.60\% relative to these competitors, respectively. 
These findings demonstrate the effectiveness of 
multi\nobreakdash-fidelity learning in enhancing both QoR 
prediction accuracy and DSE quality. In addition, we show that 
the increased transfer-learning time associated with the greater 
complexity of our best-performing model has a negligible impact 
on the overall DSE speedup. Moreover, to support future research, 
we introduced an open-source HLS graph dataset comprising 
approximately 29,000 configurations across 15 HLS designs, 
featuring two distinct CDFG representations and comprehensive 
QoR annotations across all three fidelity stages.

\section*{Acknowledgment}
We thank CMC Microsystems, Canada, for providing design tools and the  Natural Sciences and Engineering Research Council of Canada (NSERC) for funding this work. Generative AI was used solely for language refinement, and all technical content was developed and verified by the authors.

\bibliographystyle{IEEEtran}
\bibliography{Biblo/Biblo_MFL}
\vspace*{-2cm}
\begin{IEEEbiography}
[{\includegraphics[width=1in,height=1.25in, clip,keepaspectratio]{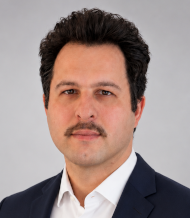}}]{Pouya Taghipour (Student Member, IEEE)} received the B.Sc. and M.Sc. degrees in electronic engineering
from Islamic Azad University, Iran, in 2014 and 2019,
respectively. Since 2021, he has been pursuing the Ph.D.
degree at École de technologie supérieure (ÉTS), Montréal,
Canada, with the LaCIME Laboratory. His research focuses
on AI/ML-based EDA tools for automated HLS optimization
targeting FPGAs.
\end{IEEEbiography}
\vspace*{-2cm}
\begin{IEEEbiography}
[{\includegraphics[width=1in,height=1.2in,clip,keepaspectratio]{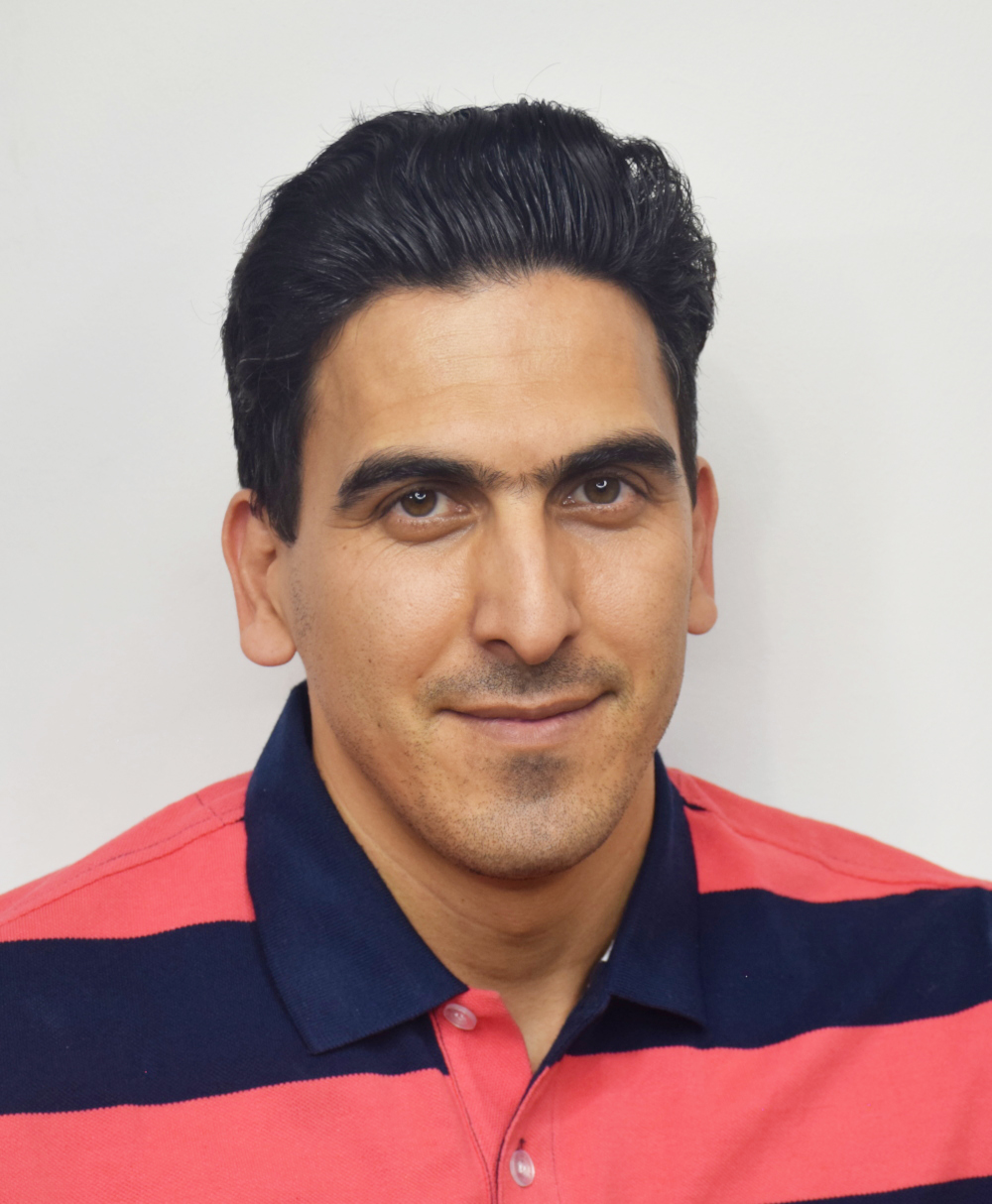}}] 
{Mahdi Alehdaghi} received the M.S. degree in artificial intelligence from
Ferdowsi University of Mashhad, Iran, in 2015, and the
Ph.D. degree in computer science from ÉTS, Montréal,
Canada. His research interests include computer vision,
multimodal representations, and gradual and multistep
domain generalization.
\end{IEEEbiography}
\vspace*{-2cm}
\begin{IEEEbiography}[{\includegraphics[width=1in, height=1.25in,clip,keepaspectratio]{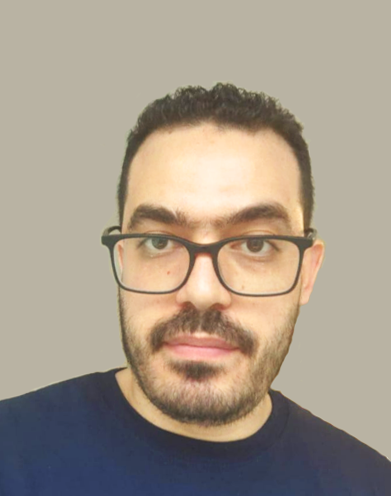}}]
{Nairouz Mrabah} received a B.Sc. degree in 2016 from the National School of Computer Sciences (ENSI), Manouba, Tunisia, and an M.Sc. degree in 2018 from the National Engineering School of Tunis (ENIT), Tunis, Tunisia. In 2024, he received a Ph.D. degree from the University of Quebec at Montreal (UQAM), Montreal, QC, Canada. His research interests include clustering, graph representation learning, and vision-language models.
\end{IEEEbiography}
\vspace*{-2cm}
\begin{IEEEbiography}
[{\includegraphics[width=1in,height=1.25in,clip,keepaspectratio]{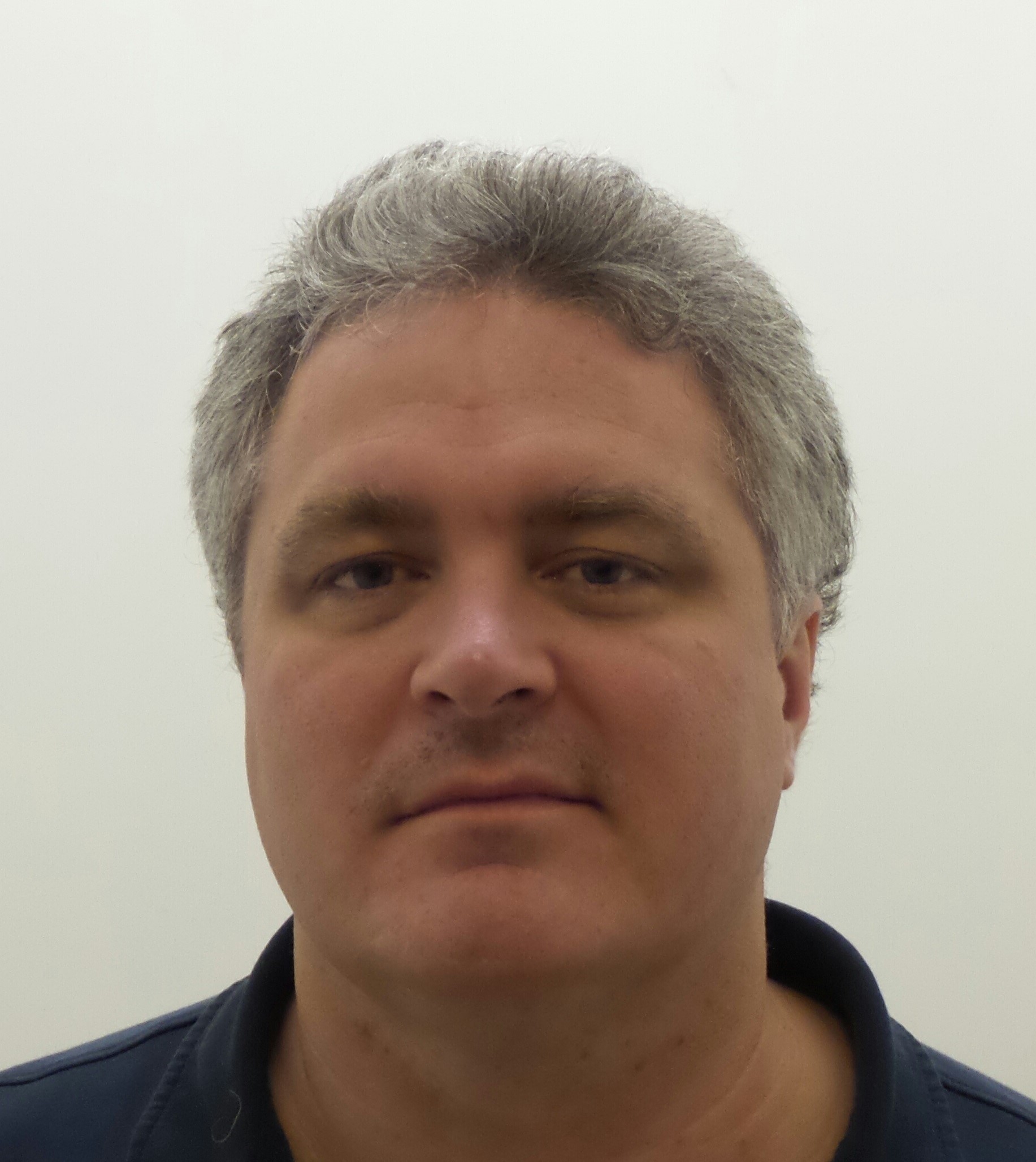}}]{Eric Granger (Member, IEEE)}
received a Ph.D. degree in Electrical Engineering from École Polytechnique de Montréal in 2001. He was a Defense Scientist with DRDC Ottawa from 1999 to 2001, and in R\&D with Mitel Networks from 2001 to 2004. He joined the Dept. of Systems Engineering at École de technologie supérieure (ÉTS) in Montréal, Canada, in 2004, where he is currently a Full Professor and the Director of LIVIA, a research laboratory focused on computer vision and artificial intelligence. He is the ETS Industrial Research Co-Chair in Embedded Neural Networks for Intelligent Connected Buildings (Distech Controls Inc.), and was the FRQS Co-Chair in AI and Health (2021-24). His research interests include pattern recognition, machine learning, information fusion, and computer vision, with applications in affective computing, biometrics, medical image analysis, and video analytics.
\end{IEEEbiography}

\vspace*{-2cm}
\begin{IEEEbiography}
[{\includegraphics[width=1in,height=1.25in,clip,keepaspectratio]{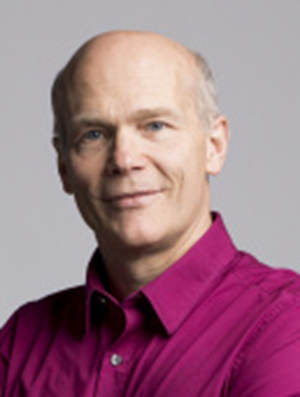}}]{Yves Blaquière (Member, IEEE)}
received the B.Eng., M.Sc., and Ph.D. degrees in electrical engineering from the École Polytechnique de Montréal, Montreal, QC, Canada, in 1984, 1986, and 1992, respectively. From 1987 to 2016, he was a professor of microelectronic engineering at the University of Quebec in Montreal (UQAM), Canada. He has been a professor at the École de Technologie Supérieure (ETS) in Montréal, Canada, since 2016. He has done research and development projects in collaboration with several microelectronic companies. He is a member of the Regroupement Stratégique en Microélectronique du Québec and the Ordre des Ingénieurs du Québec (OIQ). At UQAM, he served as Director of the Laboratoire de Recherche en Conception en Microélectronique from 1992 to 1999 and from 2004 to 2008, Director of the Microelectronic Engineering Program from 2004 to 2010, and Director of Engineering from 2011 to 2015. He currently works in the fields of ASIC/FPGA design, VLSI/WSI microsystems, high-speed digital circuits, timing tools, architectures, defect tolerance, signal processing applications, and embedded systems.
and embedded systems.
\end{IEEEbiography}

\setcounter{section}{0}
\setcounter{subsection}{0}
\setcounter{subsubsection}{0}
\setcounter{figure}{0}
\setcounter{table}{0}
\setcounter{equation}{0}

\renewcommand{\thesection}{S\arabic{section}}
\renewcommand{\thesubsection}{\thesection.\Alph{subsection}}
\renewcommand{\thesubsubsection}{\thesubsection.\arabic{subsubsection}}
\renewcommand{\thefigure}{S\arabic{figure}}
\renewcommand{\thetable}{S\arabic{table}}
\renewcommand{\theequation}{S\arabic{equation}}

\renewcommand{\theHsection}{supp.\arabic{section}}
\renewcommand{\theHfigure}{supp.\arabic{figure}}
\renewcommand{\theHtable}{supp.\arabic{table}}
\renewcommand{\theHequation}{supp.\arabic{equation}}

\clearpage

\twocolumn[
\begin{center}
    \LARGE\bfseries Supplementary Material
\end{center}
\vspace{1em}
\rule{\linewidth}{1.25pt}
\vspace{1em}
]

\section{Dataset Generation Process, and CDFG Features and Statistical Analysis}
This section describes the MFL-HLS dataset, focusing on graph feature descriptions and the CDFG construction process for both $G_{\mathrm{sw}}$ and $G_{\mathrm{hw}}$, as well as graph size analysis.

\subsection{Software-Based CDFGs}
\begin{figure*}[!t]
\centering
\includegraphics[width=7in]{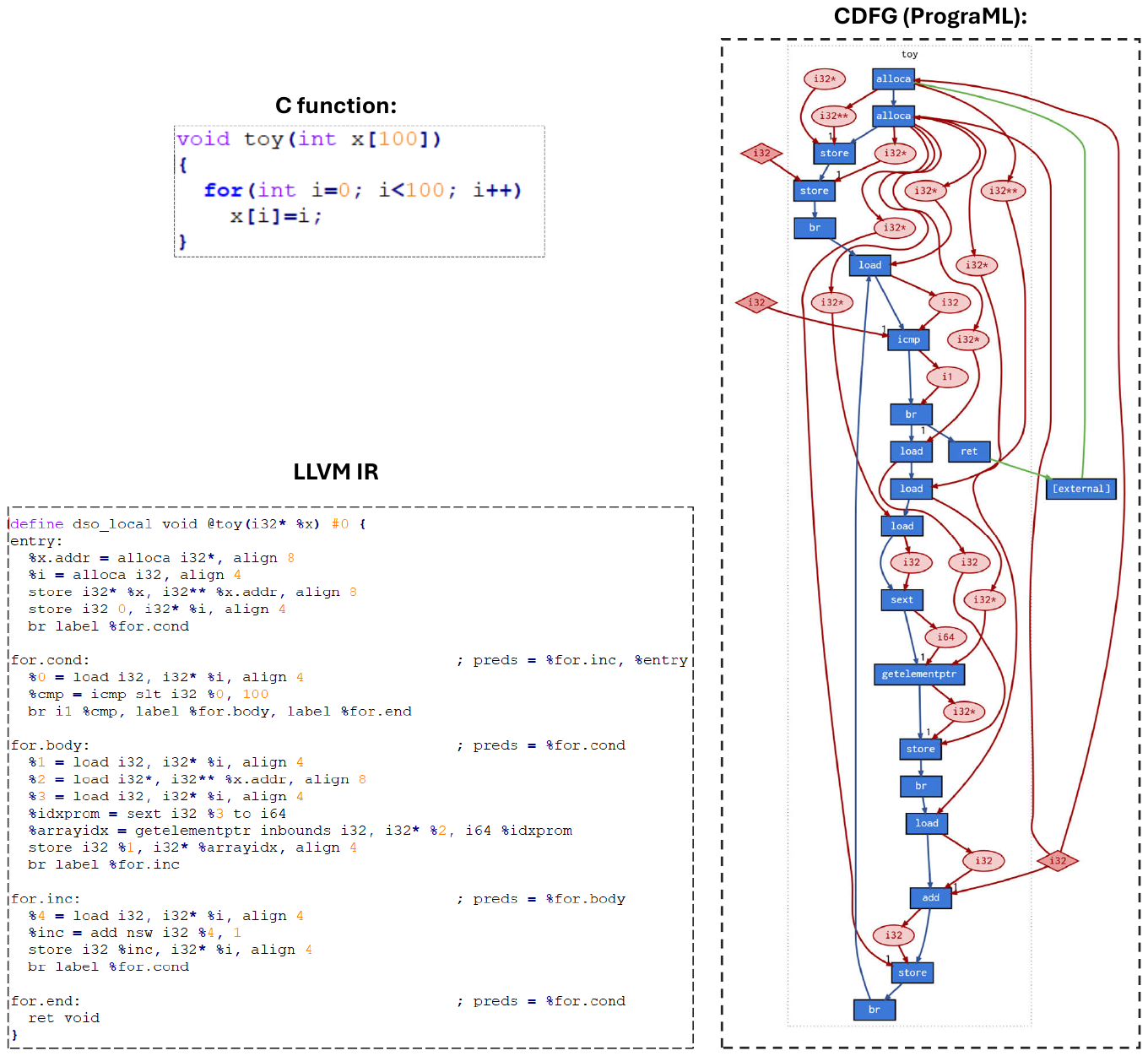}
\caption{A toy C example and its associated IR and CDFG.}
\label{Fig_ToyExample}
\end{figure*}

To construct software-based CDFGs, we begin by compiling the associated synthesizable source code (.c) using the Clang compiler (version 9) front end, which works with the LLVM back-end. Specifically, the Clang compiler is invoked with the following command: \texttt{"clang-9 -emit-llvm -fno-discard-value-names -S -c filename.c -o filename.ll".} This command instructs Clang to produce a human-readable LLVM Intermediate Representation (IR) rather than a binary executable. The \texttt{-emit-llvm} option generates LLVM IR, which is a crucial intermediate format for further analysis and transformation. The \texttt{-S} flag ensures the IR is emitted in a readable .ll format, while the \texttt{-c} flag compiles the source without linking. Importantly, the \texttt{-fno-discard-value-names} option retains variable and function names in the IR, which are often discarded to reduce size, but are essential for preserving semantic clarity during graph extraction and integrating pragma information on nodes. The resulting LLVM IR fiel (.ll) is then used as the foundation for extracting CDFG using PrograML. This process enables consistent and language-agnostic graph generation across different HLS design sources. Fig.~\ref{Fig_ToyExample} shows a toy C code, its IR, and the resulting software-based CDFG.

Our MFL-HLS framework takes the software-based CDFG for each HLS design, along with a directive file (.script) listing the applied pragmas, and integrates the pragma information into the node feature vector associated with different parts and components of the code.

\begin{figure*}[!t]
\centering
\includegraphics[width=6.5in]{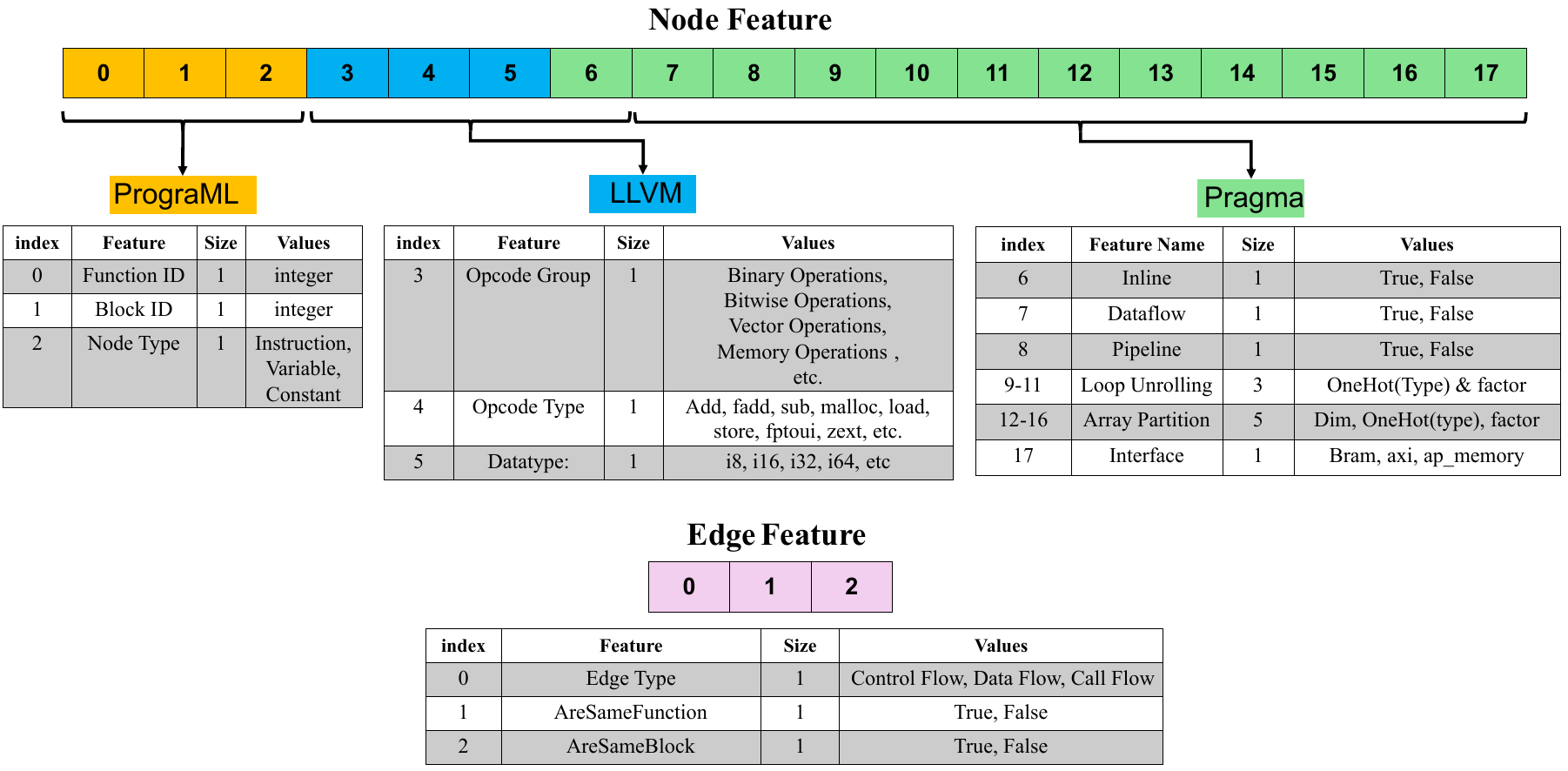}
\caption{$G_{\mathrm{sw}}$ node and edge features.}
\label{Fig_NodeFeatures}
\end{figure*}

Each node in the graph is characterized by a composite feature vector of size 18, comprising three main categories: (1) ProgramML features, (2) low-level LLVM features (Program Features) that capture operational semantics, and (3) Pragma features. This enriched representation enables the model to learn nuanced relationships between compiler-level characteristics and applied HLS design. Regarding edges, a vector of size 3 is considered. Fig.~\ref {Fig_NodeFeatures} illustrates the complete set of node and edge features for $G_{\mathrm{sw}}$.

\subsection{Hardware-Based CDFG Generation}
To generate the hardware-based CDFG representation, each design configuration is compiled using \textit{Vitis HLS}, and the corresponding graphs are extracted from the \texttt{.adb} files. In this approach, pragma information is not explicitly incorporated into the node feature vectors. Instead, the effects of pragmas are implicitly reflected in the generated hardware graph structure.

Specifically, in $G_{\mathrm{hw}}$, the size and topology of the CDFG vary depending on the applied pragma directives. In a typical HLS design flow, the abstract representation of high-level functionality undergoes several hardware-oriented optimizations and loop transformations. For example, partitioning a BRAM array by a factor of $N$ results in the creation of $N$ independent memory ports, each with $1/N$ of the original array length. Consequently, the corresponding read/write operations are replicated for each generated memory instance in the resulting CDFG.

Table~\ref{Table_G_HW_Features} shows the complete node and edge features for hardware-based CDFGs.

\begin{table}[H]
\centering
\caption{$G_{\mathrm{hw}}$ node and edge features.}
\label{Table_G_HW_Features}
\begin{tabular}{p{1.5cm}|p{2cm}|p{3.5cm}}
\toprule
Features & Feature Name &Values \\
\midrule
\midrule
\multirow{7}{*}{Node Features}
    & Node type & Instruction, Variable, Constant \\
    & Block ID & Integer \\
    & Function ID & Integer \\
    & Data Width (bits) & 8,16,32, etc. \\
    & Opcode Group & Conversion, Memory, etc. \\
    & Port & True, False \\
    & Pragma &Loop Unrolling, Dataflow, etc\\
\midrule
\multirow{2}{*}{Edge Features}
    & Edge type & Control, Data, Call flow \\
    & Edge back & True, False \\
\midrule
\end{tabular}
\end{table}

\subsection{Dataset Noises}
It is important to highlight the presence of some unavoidable sources of noise in the construction of our MFL-HLS dataset. Specifically, a subset of applied pragmas may not have a real impact on the resulting hardware implementation due to their interactions and tool-specific handling. We did not remove such data from the dataset to preserve a realistic and practical representation of typical HLS tool behavior. Below, we describe some representative examples:

\noindent \textbf{Ineffective Pragma Settings:} Certain pragma configurations may be non-functional when applied to specific designs. For instance, applying the \texttt{set\_directive\_array\_partition} with a partitioning factor of 1 is effectively a no-operation, as it does not alter the memory structure. While the directive is syntactically valid, the HLS tool does not apply any actual transformation to the generated hardware. Another example relates to the array partition pragma: in some cases, changing the partition type (e.g., from \texttt{block} to \texttt{cyclic}) has no practical effect.

\noindent \textbf{Pragmas Ignored Inside Dataflow Regions:} In some cases, pragmas such as \texttt{pipeline} directives within loops enclosed by a \texttt{dataflow} region may be ignored or only partially honored. Due to the strict scheduling enforced by dataflow optimization, the tool may override user-specified pipeline pragmas to maintain correctness or avoid deadlocks.

\noindent \textbf{Limitations in Loop Optimizations:} Loops containing complex control or data dependencies, dynamic loop bounds, or variable-latency operations may not be eligible for pipelining, despite the explicit application of a \texttt{pipeline} directive. Vitis HLS internally analyzes the feasibility of loop pipelining, and if it detects hazards or unsupported patterns, it may silently refuse to apply the requested optimization.

Due to these situations, different CDFGs derived from varying pragma settings (including different combinations of features and directives) may sometimes lead to identical or near-identical resource utilization and performance metrics after synthesis. Although these cases represent a small fraction of the dataset.

Nevertheless, we chose to retain these samples for two primary reasons: (1) they reflect the realistic and imperfect nature of practical HLS DSE processes, where not all design decisions have a material effect; and (2) they allow ML models trained on this dataset to learn to identify and tolerate ineffective or redundant configurations, thereby improving robustness and generalization.

\subsection{Complementary Notes on dataset}
Several additional points warrant clarification:

First, the latency of loops is influenced by both the number of loop iterations and the operations performed within the loop body. Consequently, we must determine the minimum and maximum number of iterations for loops with variable trip counts before starting synthesis. For such loops in our dataset, we execute the algorithm and estimate a constant iteration count to prevent \texttt{UNDEFINED} clock cycle and execution time values from appearing in the HLS output reports.

Second, the HLS tool (Vitis HLS) reports three types of loop latencies (in clock cycles) in the output: \texttt{Best-caseLatency}, \texttt{Average-caseLatency}, and \texttt{Worst-caseLatency}. In our dataset construction, we use \texttt{Average-caseLatency} as the ground truth for cycle-count measurements.

Third, when arrays are used as BRAM ports in the function arguments, the HLS tool treats them as external memory accesses rather than internal local memory. To ensure a sufficient number of designs with non-zero BRAM utilization in our dataset, we modified some HLS designs by introducing an additional transfer function. This function reads the data from external memory ports (off-chip memory) and stores it into local memories, allowing the processing to occur within the kernel.

Table~\ref{tab_pragma_coverage} summarizes the HLS pragma categories applied across the 15 designs in the MFL-HLS dataset, along with the number of unique pragma directives explored for each design.

\begin{table*}[!t]
    \centering
    \caption{Coverage of HLS pragma categories across the 15 designs
    in the MFL-HLS dataset. A checkmark indicates that the corresponding
    pragma category is present in at least one configuration.
    The last column reports the total number of unique directives
    across the considered pragma categories.}
    \label{tab_pragma_coverage}

    \renewcommand{\arraystretch}{1.15}
    \setlength{\tabcolsep}{6pt}

    \begin{tabular*}{\textwidth}{@{\extracolsep{\fill}}lccccccc@{}}
        \toprule
        \textbf{Design}
        & \shortstack[c]{\textbf{Loop}\\\textbf{Unrolling}}
        & \shortstack[c]{\textbf{Loop}\\\textbf{Pipelining}}
        & \shortstack[c]{\textbf{Function}\\\textbf{Inlining}}
        & \shortstack[c]{\textbf{Array}\\\textbf{Partitioning}}
        & \shortstack[c]{\textbf{Dataflow}\\\textbf{ }}
        & \shortstack[c]{\textbf{Interface}\\\textbf{ }}
        & \shortstack[c]{\textbf{No. of Unique}\\\textbf{Pragmas}} \\
        \midrule
        aes        & \cmark & \cmark & \cmark & \cmark & \cmark & \cmark & 41 \\
        bfs-bulk   & \cmark & --     & --     & \cmark & --     & \cmark & 56 \\
        bfs-queue  & \cmark & \cmark & --     & \cmark & --     & \cmark & 63 \\
        fft-stride & \cmark & \cmark & --     & \cmark & --     & \cmark & 79 \\
        gemm-blk   & \cmark & \cmark & --     & \cmark & --     & \cmark & 58 \\
        gemm-ncub  & \cmark & \cmark & --     & \cmark & --     & \cmark & 83 \\
        md-knn     & \cmark & \cmark & --     & \cmark & --     & \cmark & 66 \\
        needwun    & \cmark & \cmark & --     & --     & --     & \cmark & 47 \\
        sort-merge & \cmark & \cmark & \cmark & \cmark & --     & \cmark & 30 \\
        sort-radix & \cmark & --     & \cmark & \cmark & \cmark & \cmark & 60 \\
        spmv-crs   & \cmark & \cmark & --     & \cmark & --     & \cmark & 44 \\
        spmv-ell   & \cmark & --     & --     & \cmark & --     & \cmark & 72 \\
        stencil2d  & \cmark & \cmark & --     & \cmark & --     & \cmark & 35 \\
        stencil3d  & \cmark & \cmark & --     & \cmark & --     & \cmark & 44 \\
        viterbi    & \cmark & \cmark & --     & \cmark & --     & \cmark & 91 \\
        \midrule
        \textbf{Total}
        & \textbf{15}
        & \textbf{12}
        & \textbf{3}
        & \textbf{14}
        & \textbf{2}
        & \textbf{15}
        & \textbf{869} \\
        \bottomrule
    \end{tabular*}
\end{table*}

\subsection{Dataset Statistics Overview}
\begin{figure*}
\flushleft
\centering
\includegraphics[width=7.1in]{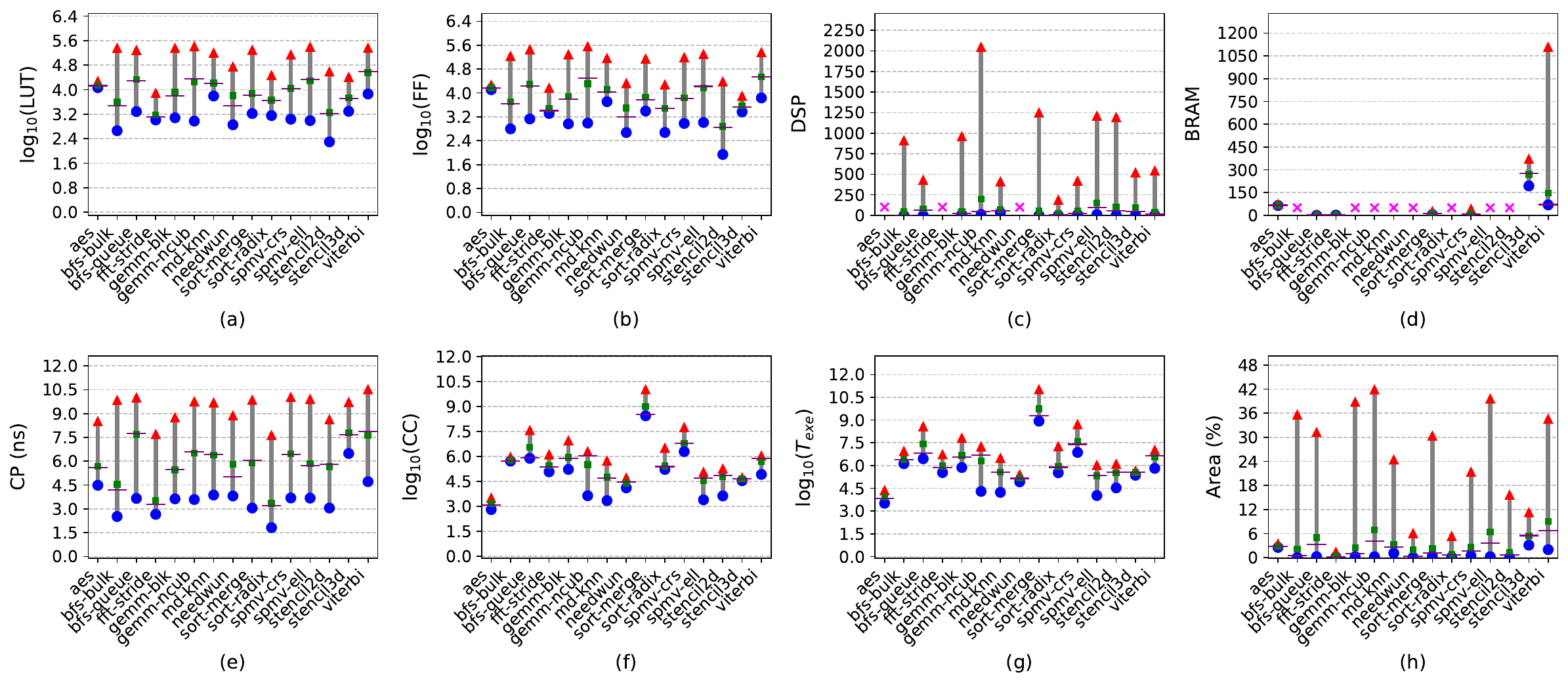}
\caption{Statistical overview of PIMP resource utilization (a–d), performance metrics (e–g) and area (h) for the 15~designs in the MFL-HLS dataset. Each plot indicates the value range (gray line), minimum ({\small\textcolor{blue}{\ding{108}}}), average ({\small\textcolor{DarkGreen}{\ding{110}}}), median ({\small\textcolor{PURPLE}{\textbf{\textemdash}}}), and maximum ({\small\textcolor{red}{\ding{115}}}). Zero points are marked with \textcolor{Magenta}{$\mathbf{\times}$}.}
\label{Fig_Dataset_Static}
\end{figure*}

A comprehensive statistical overview of the MFL-HLS graph dataset is shown in Fig.~\ref{Fig_Dataset_Static}. Plots (a)-(d) depict the resource utilization ranges, including the number of look-up tables (LUTs), flip-flops (FFs), digital signal processing (DSPs) units,  block memory (BRAMs). Plots (e)–(g) show the range of performance metrics, such as clock period (CP), latency in clock cycles (CCs), and execution time $\text{T}_{\text{exe}}$, calculated as $\text{CP}\times\text{CC}$ and plot (h) shows the area in percentage based on the target device (AMD XCZU9EG).

\subsection{Graph Size Analysis}
\begin{figure*}[!t]
\centering
\includegraphics[width=7in]{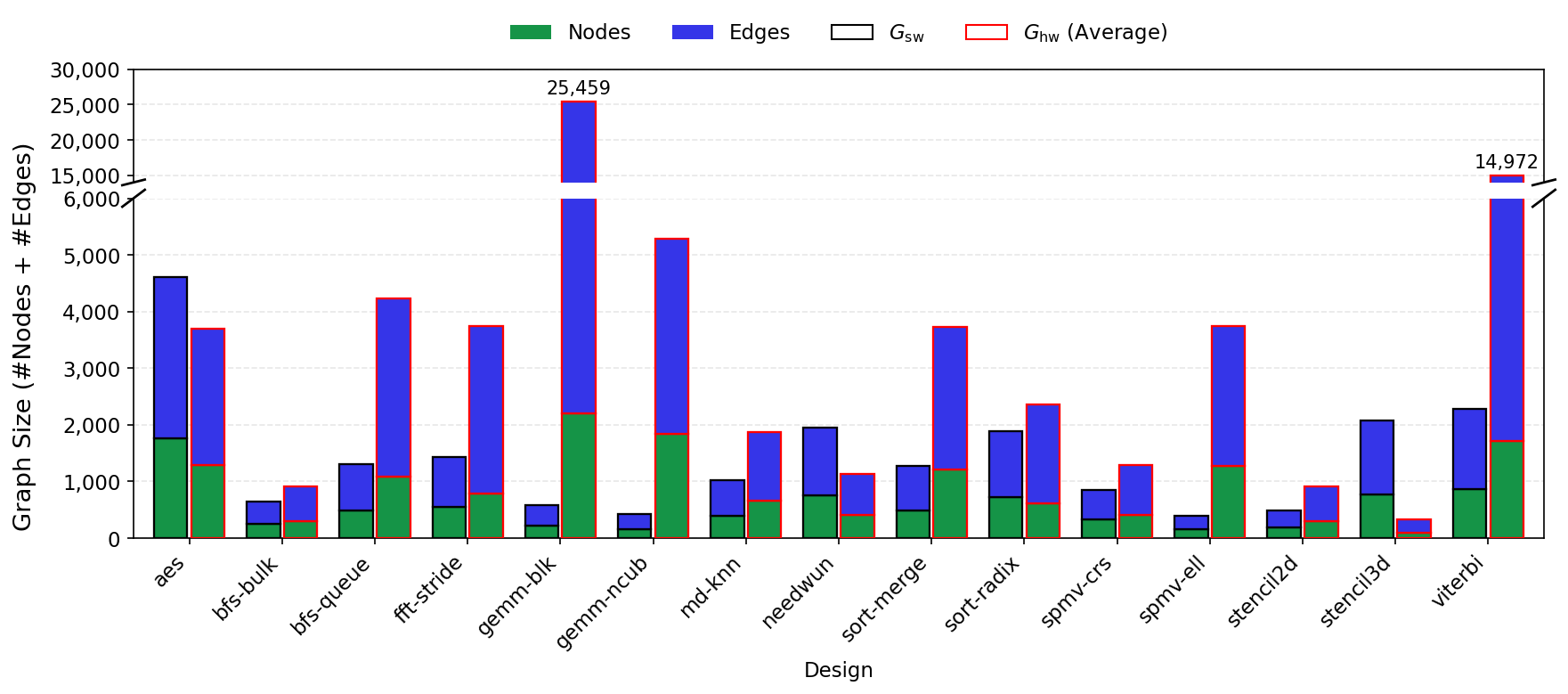}
\caption{Comparison of software-level ($G_{\text{sw}}$) and 
hardware-level ($G_{\text{hw}}$) CDFG sizes in terms of node 
and edge counts across all designs. The sizes of $G_{\text{hw}}$ 
are averaged across configurations of each design. A broken 
y-axis is used to improve readability.}
\label{fig_graph_size_sw_hw}
\end{figure*}

Fig.~\ref{fig_graph_size_sw_hw} compares the sizes of 
$G_{\text{sw}}$ and $G_{\text{hw}}$ across all 15 designs 
in the MFL-HLS dataset, where graph size is defined as the 
total number of nodes and edges. While the size of 
$G_{\text{sw}}$ remains constant across configurations of 
each design, that of $G_{\text{hw}}$ varies depending on 
the applied HLS pragmas. Therefore, the average node and 
edge counts are reported for $G_{\text{hw}}$.

As observed, $G_{\text{hw}}$ exhibits larger graph sizes 
than $G_{\text{sw}}$ in 12 out of 15 designs, with 
size ratios ranging from 0.16$\times$ to 44.05$\times$ 
across all designs. In particular, gemm-blk and viterbi 
exhibit substantially larger hardware-level CDFGs, with 
average graph sizes of approximately 25.5K and 15K, 
respectively. Moreover, while the relative edge contribution 
in $G_{\text{sw}}$ remains nearly consistent across designs 
(61--63\%), $G_{\text{hw}}$ exhibits greater structural 
variability, with edge contributions ranging from 
approximately 64\% to 91\%.

These observations highlight the substantial differences 
between software- and hardware-level CDFG representations 
in terms of graph size and connectivity. The larger and 
more edge-intensive structures of $G_{\text{hw}}$ can 
increase the computational and memory requirements of 
GNN-based message passing, posing additional challenges 
for model scalability.

\begin{figure*}[!t]
\centering
\includegraphics[width=6.8in]{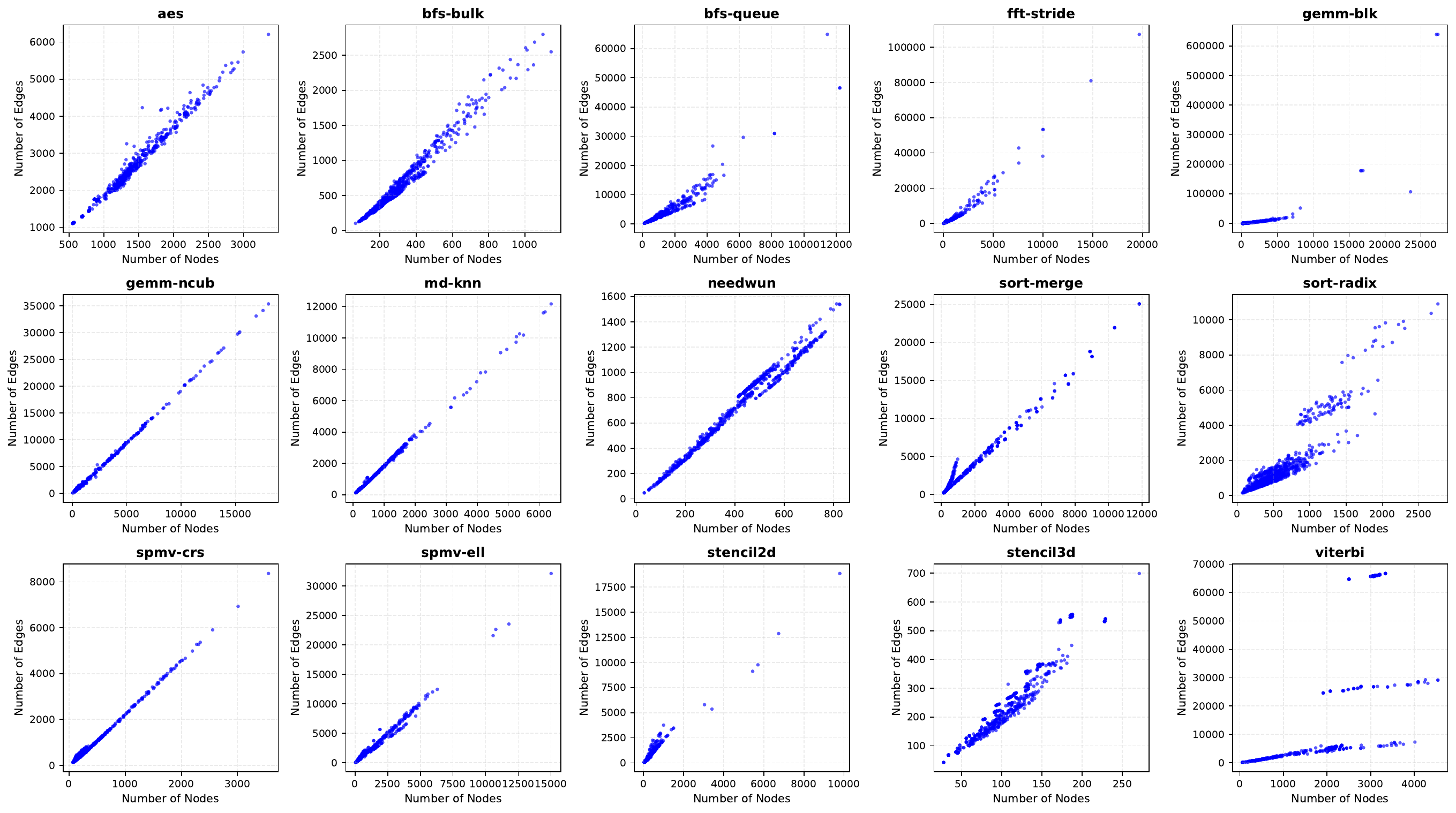}
\caption{Distribution of $G_{\mathrm{hw}}$ in terms of graph size for 15 HLS design. For better visualization, only 700 random samples per design is used.}
\label{G_HW_nodes_vs_edges_15_designs}
\end{figure*}

\begin{figure*}[!t]
\centering
\includegraphics[width=6.8in]{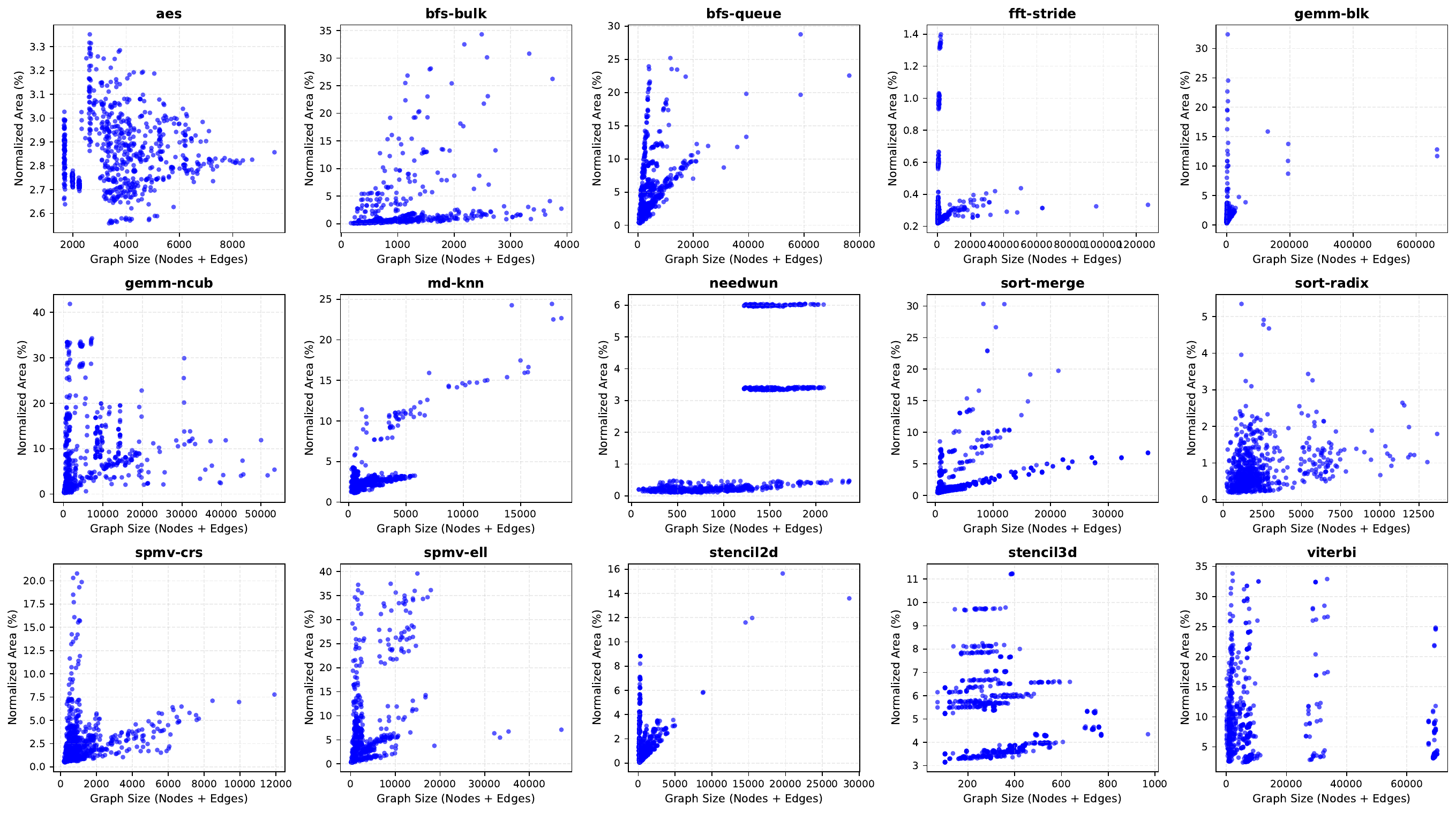}
\caption{$G_{\mathrm{hw}}$ graph size vs area for 15 HLS design. For better visualization, only 700 random samples per design is used.}
\label{G_HW_graph_size_vs_area_15_designs}
\end{figure*}

\begin{figure*}[!t]
\centering
\includegraphics[width=6.8in]{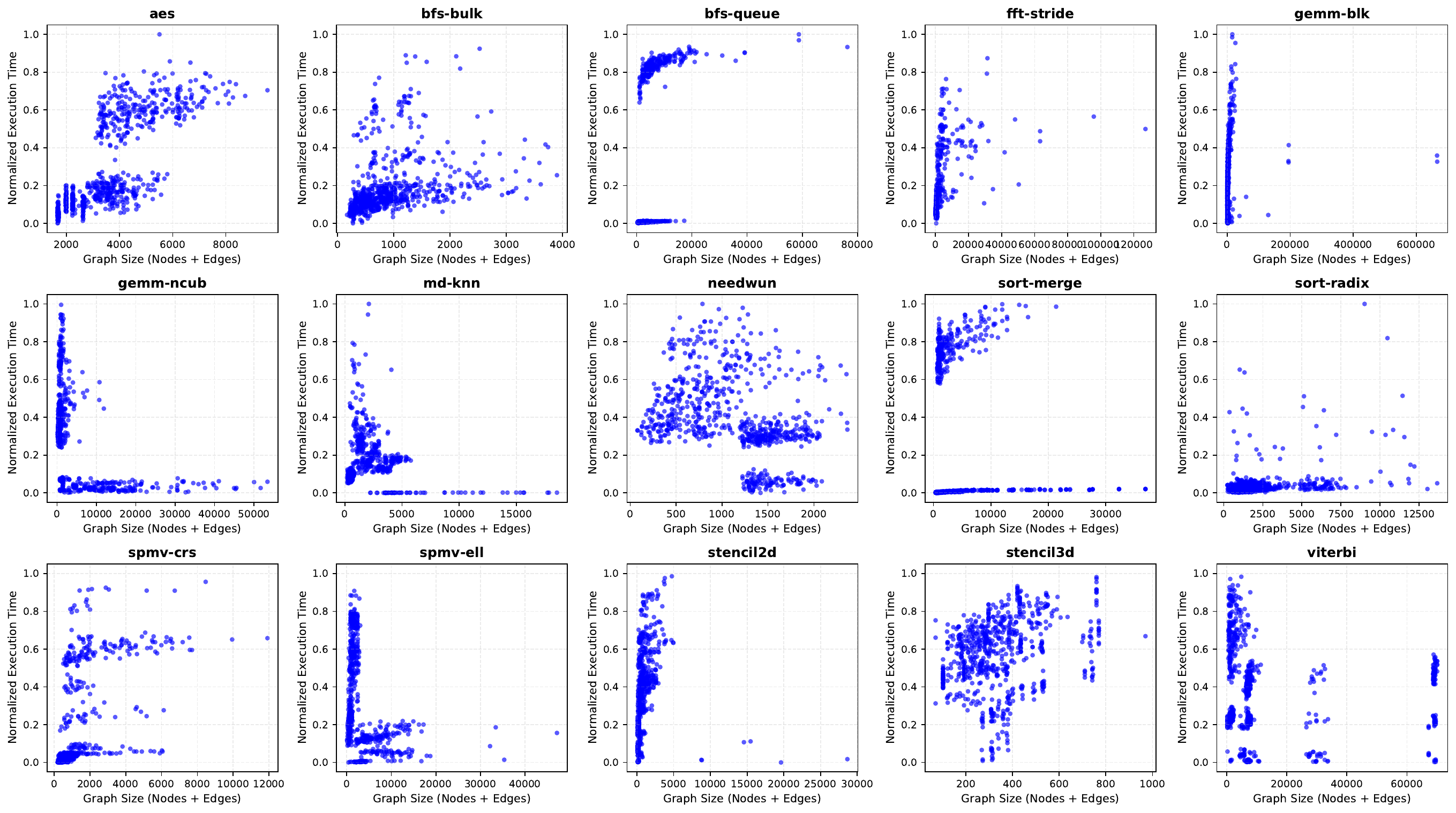}
\caption{$G_{\mathrm{hw}}$ graph size.}
\label{G_HW_graph_size_vs_execution_time_15_designs}
\end{figure*}

\begin{figure*}[!t]
\flushleft
\centering
\includegraphics[width=6.8in]{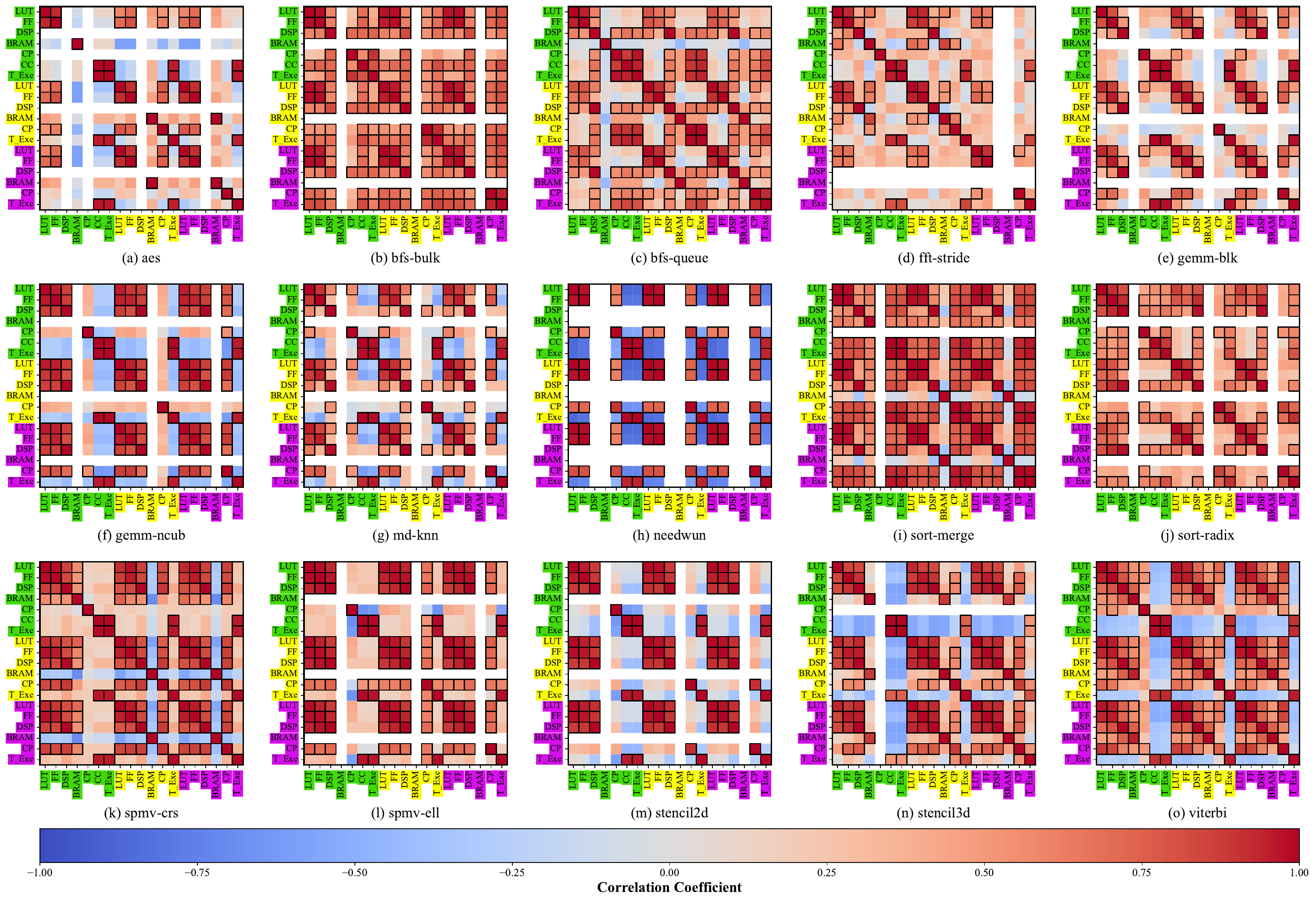}
\caption{Spearman correlation matrices showing the relationships among HLS, PSYN, and PIMP resource and performance metrics, distinguished by distinguished by green, yellow, and violet text backgrounds on both axes, respectively. In each heatmap, cells exhibiting a correlation above 0.5 are outlined in black. Cells with ``undefined" correlations are shown in white.}
\label{Fig_Dataset_Correleation_Completed}
\end{figure*}

Figure~\ref{G_HW_graph_size_vs_area_15_designs} further investigates the relationship between hardware-based CDFG size, measured as the sum of nodes and edges, and normalized FPGA area utilization. Overall, the results reveal no consistent relationship between graph size and area utilization across the evaluated designs. While some designs, such as \textit{md-knn} and \textit{bfs-queue}, exhibit a generally increasing trend, others, including \textit{aes}, \textit{gemm-ncub}, and \textit{viterbi}, show substantial variations in area utilization for similar graph sizes. Moreover, configurations with considerably larger graphs do not necessarily use more resources, as observed in \textit{gemm-blk} and \textit{fft-stride}. These observations suggest that graph size alone is insufficient to characterize hardware resource requirements, highlighting the importance of capturing configuration-dependent structural characteristics and node features for accurate QoR prediction.

Figure~\ref{G_HW_graph_size_vs_execution_time_15_designs} further examines the relationship between hardware-based CDFG size and execution time, normalized independently for each design. Overall, the results reveal a weak and design-dependent relationship between graph size and execution time. While some designs, such as \textit{bfs-queue} and \textit{sort-merge}, exhibit an increasing trend for certain configuration groups, others, including \textit{gemm-ncub}, \textit{md-knn}, and \textit{viterbi}, show substantially different execution times for similar graph sizes. Moreover, larger graphs do not necessarily correspond to longer execution times, as observed in \textit{gemm-blk} and \textit{spmv-ell}. These observations suggest that graph size alone is insufficient to characterize execution performance, highlighting the importance of capturing configuration-dependent computational and structural characteristics, including parallelism and scheduling dependencies, for accurate QoR prediction.

Fig.~\ref{Fig_Dataset_Correleation_Completed} complements 
Fig.~3 of the main manuscript by presenting the complete 
Spearman correlation matrices for all 15 designs in the 
MFL-HLS graph dataset.

\section{Methodological and Experimental Details}
\subsection{QoR: Results per Design and Model}
This subsection presents detailed QoR prediction results after fine-tuning, reported as MAPE (\%) on scaled targets for each HLS design, corresponding to Tables II and III in the main manuscript. Specifically, Tables~\ref{table_baseline_hw} and~\ref{table_baseline_sw} report the results for the baseline models, while Tables~\ref{table_mfl_e2e_hw} and~\ref{table_mfl_e2e_sw} present the results for MFL-E2E using the corresponding CDFG representations. Table~\ref{table_mfl_hh} presents the results for MFL-HH, which incorporates both CDFG types. Furthermore, Table~\ref{table_qor_model_comparison} provides a comparative overview of all five models, using distinct symbols to identify the best-performing model for each design and QoR metric. 

\subsection{Truth-Ground Pareto}
\begin{figure*}[!t]
    \centering

    \newlength{\subfigwidth}
    \newlength{\subfigheight}
    \newlength{\rowvspace}

    \setlength{\subfigwidth}{0.28\textwidth}
    \setlength{\subfigheight}{0.18\textheight}
    \setlength{\rowvspace}{1.1mm}

    \begin{subfigure}[t]{\subfigwidth}
        \centering
        \includegraphics[
            width=\linewidth,
            height=\subfigheight,
            keepaspectratio
        ]{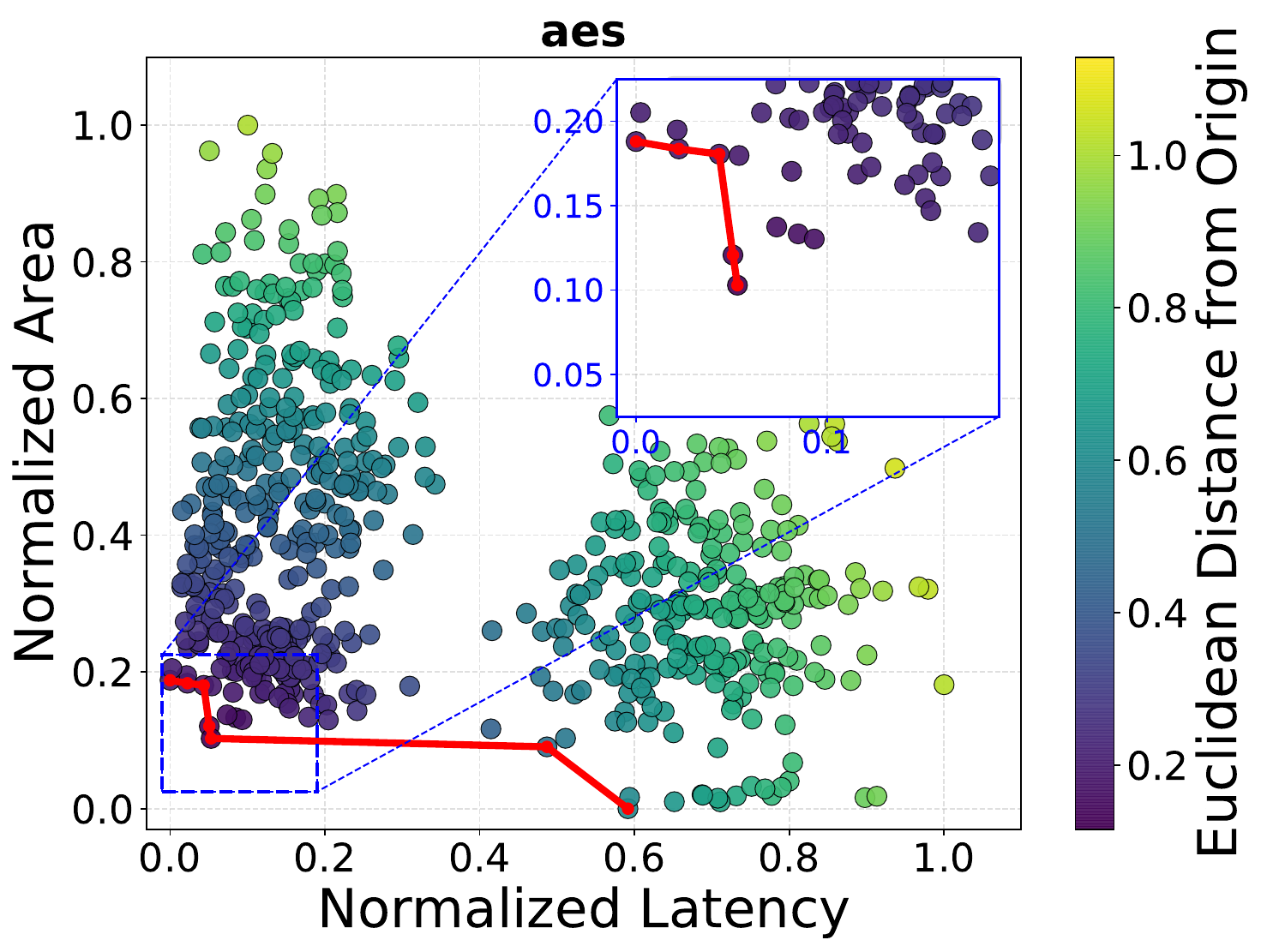}
        \label{fig:pf_roi_1}
    \end{subfigure}
    \hfill
    \begin{subfigure}[t]{\subfigwidth}
        \centering
        \includegraphics[
            width=\linewidth,
            height=\subfigheight,
            keepaspectratio
        ]{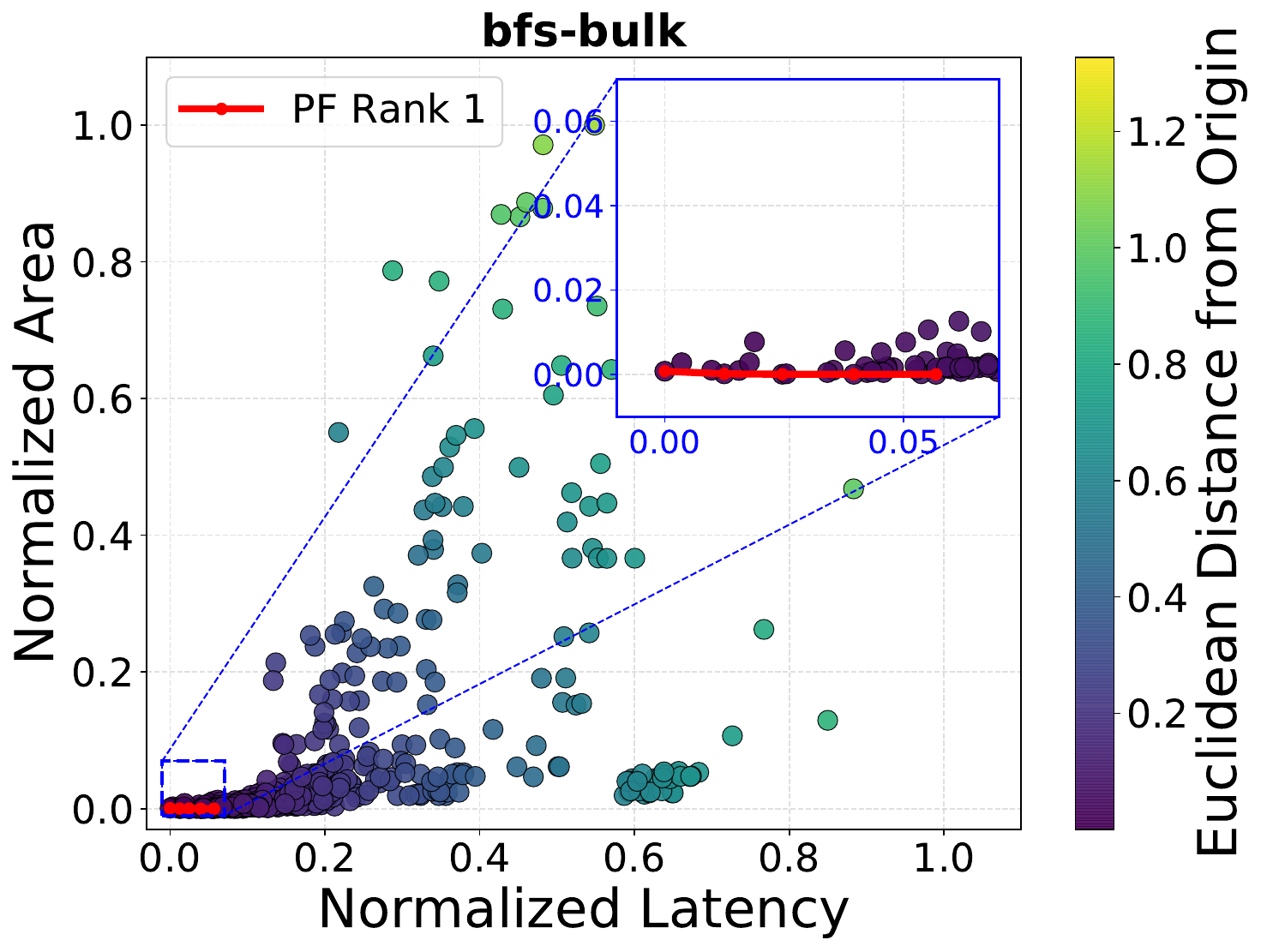}
        \label{fig:pf_roi_2}
    \end{subfigure}
    \hfill
    \begin{subfigure}[t]{\subfigwidth}
        \centering
        \includegraphics[
            width=\linewidth,
            height=\subfigheight,
            keepaspectratio
        ]{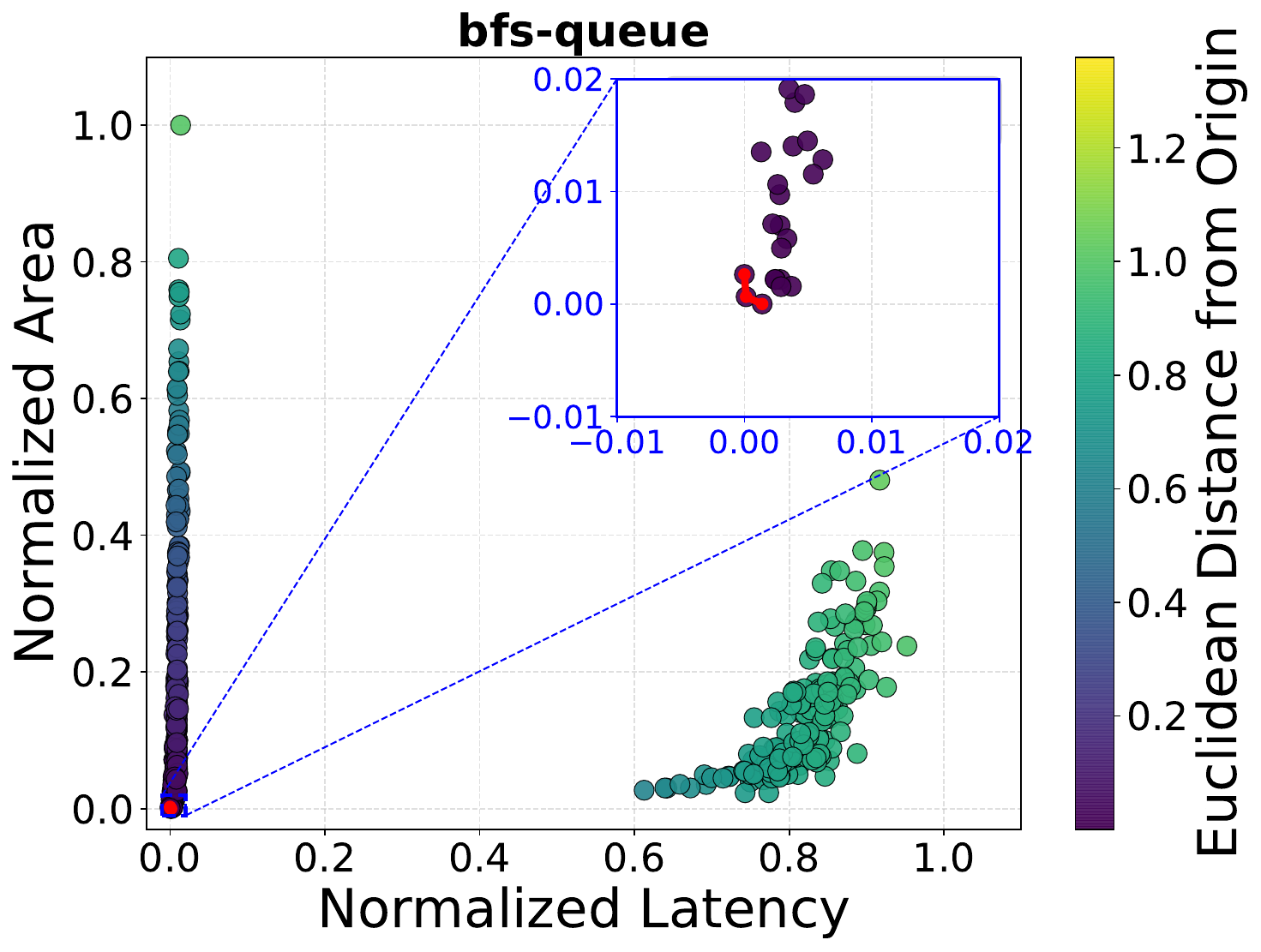}
        \label{fig:pf_roi_3}
    \end{subfigure}

     \vspace{\rowvspace}

    \begin{subfigure}[t]{\subfigwidth}
        \centering
        \includegraphics[
            width=\linewidth,
            height=\subfigheight,
            keepaspectratio
        ]{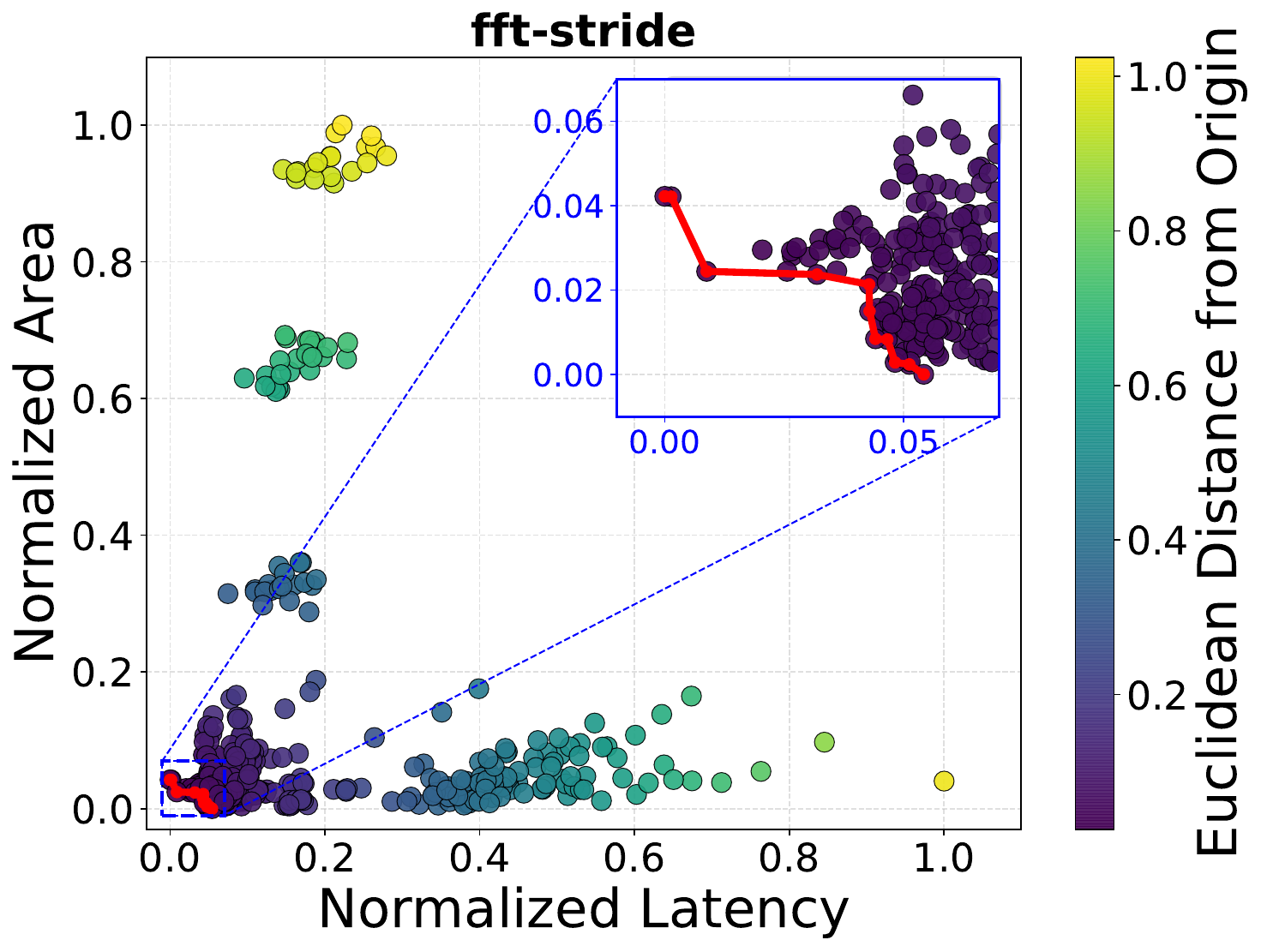}
        \label{fig:pf_roi_4}
    \end{subfigure}
    \hfill
    \begin{subfigure}[t]{\subfigwidth}
        \centering
        \includegraphics[
            width=\linewidth,
            height=\subfigheight,
            keepaspectratio
        ]{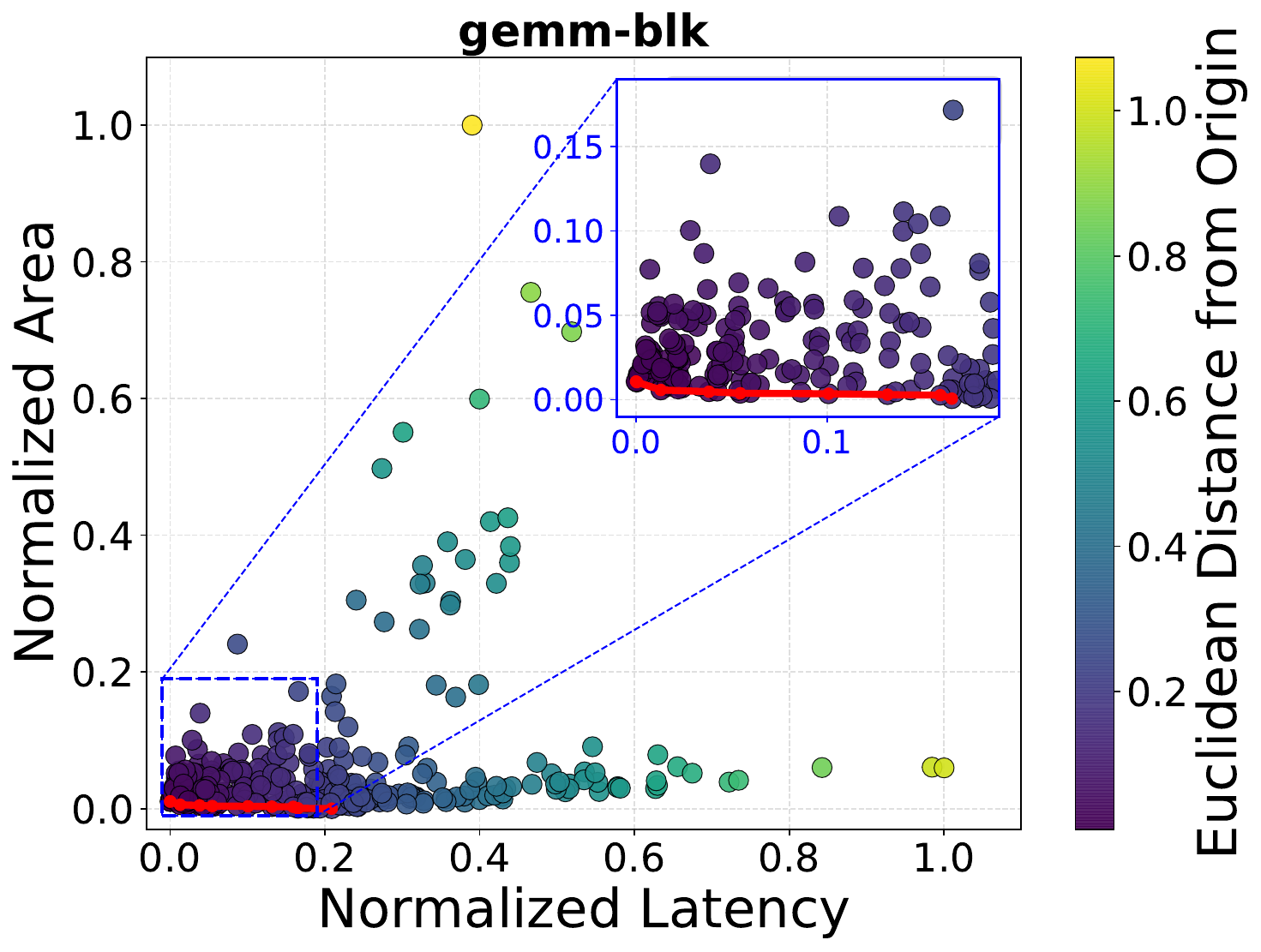}
        \label{fig:pf_roi_5}
    \end{subfigure}
    \hfill
    \begin{subfigure}[t]{\subfigwidth}
        \centering
        \includegraphics[
            width=\linewidth,
            height=\subfigheight,
            keepaspectratio
        ]{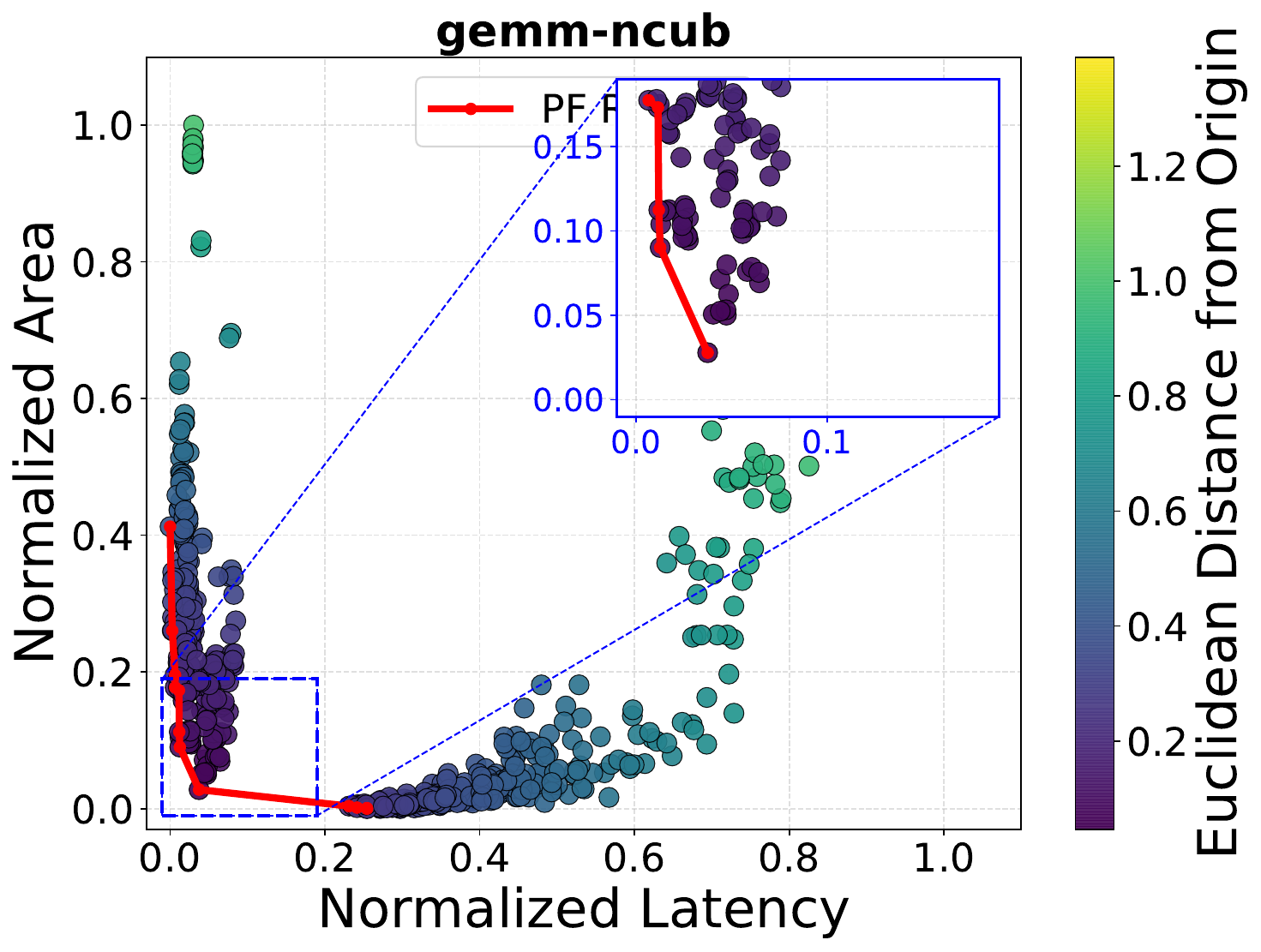}
        \label{fig:pf_roi_6}
    \end{subfigure}

     \vspace{\rowvspace}

    \begin{subfigure}[t]{\subfigwidth}
        \centering
        \includegraphics[
            width=\linewidth,
            height=\subfigheight,
            keepaspectratio
        ]{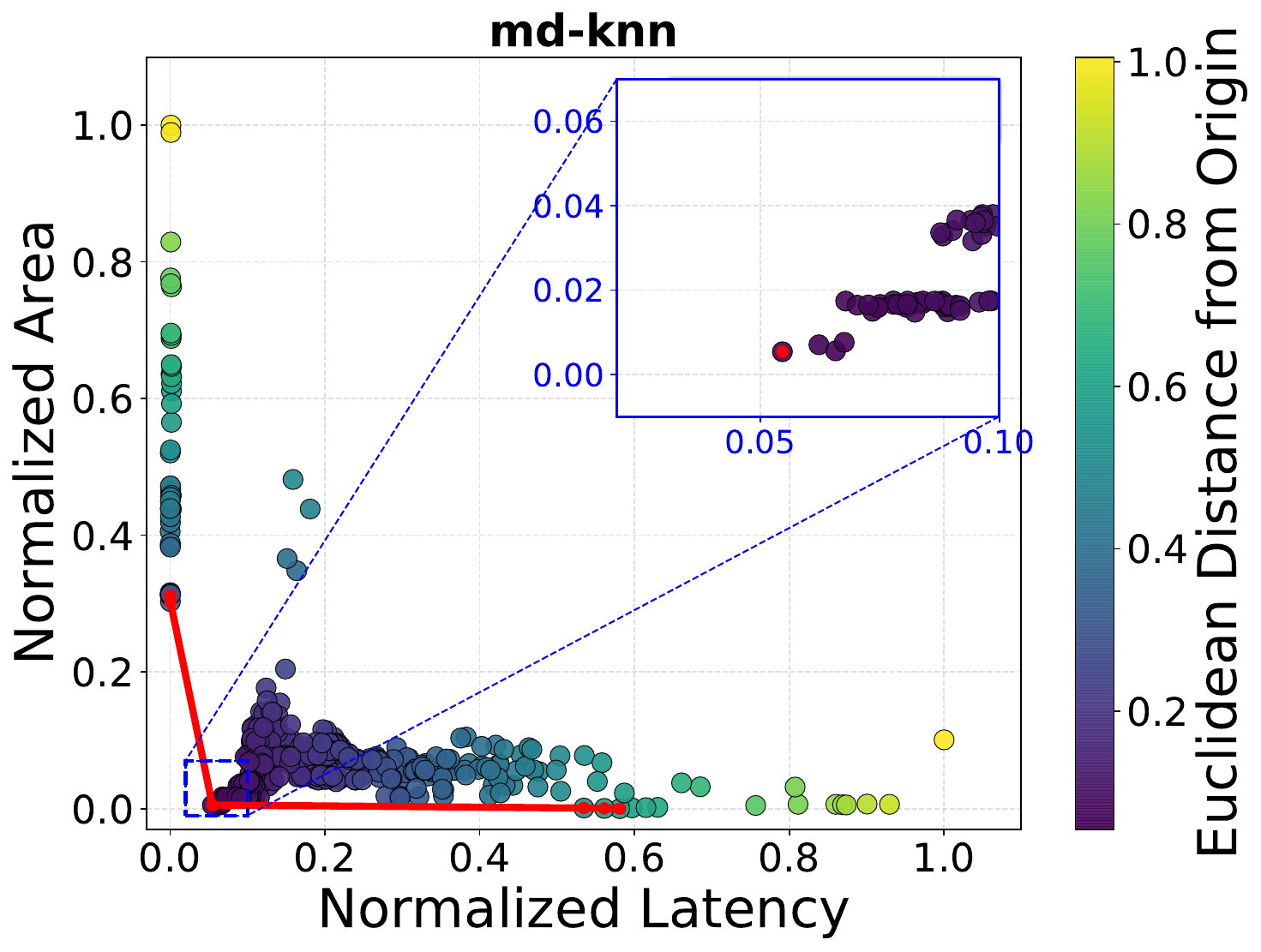}
        \label{fig:pf_roi_7}
    \end{subfigure}
    \hfill
    \begin{subfigure}[t]{\subfigwidth}
        \centering
        \includegraphics[
            width=\linewidth,
            height=\subfigheight,
            keepaspectratio
        ]{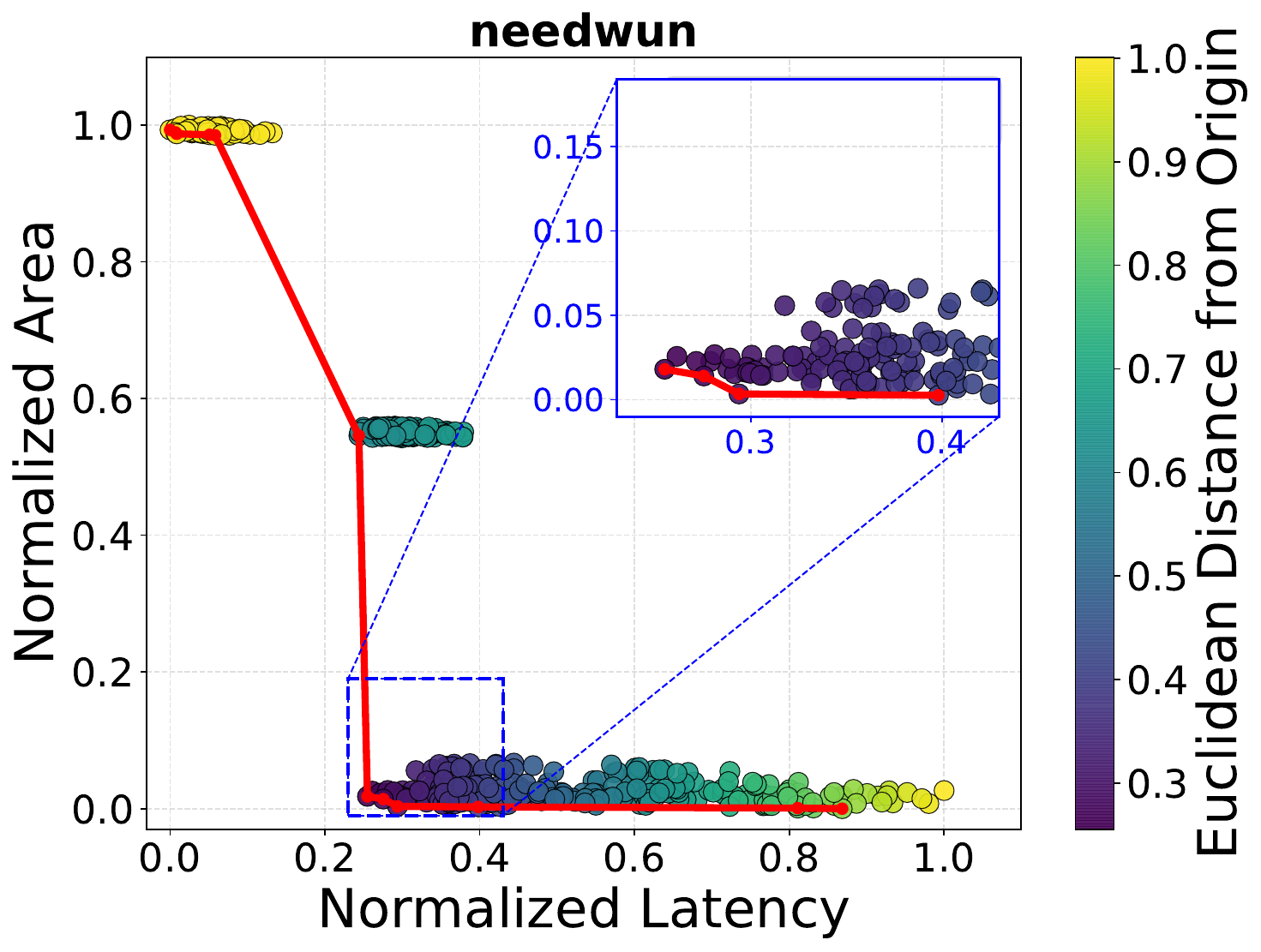}
        \label{fig:pf_roi_8}
    \end{subfigure}
    \hfill
    \begin{subfigure}[t]{\subfigwidth}
        \centering
        \includegraphics[
            width=\linewidth,
            height=\subfigheight,
            keepaspectratio
        ]{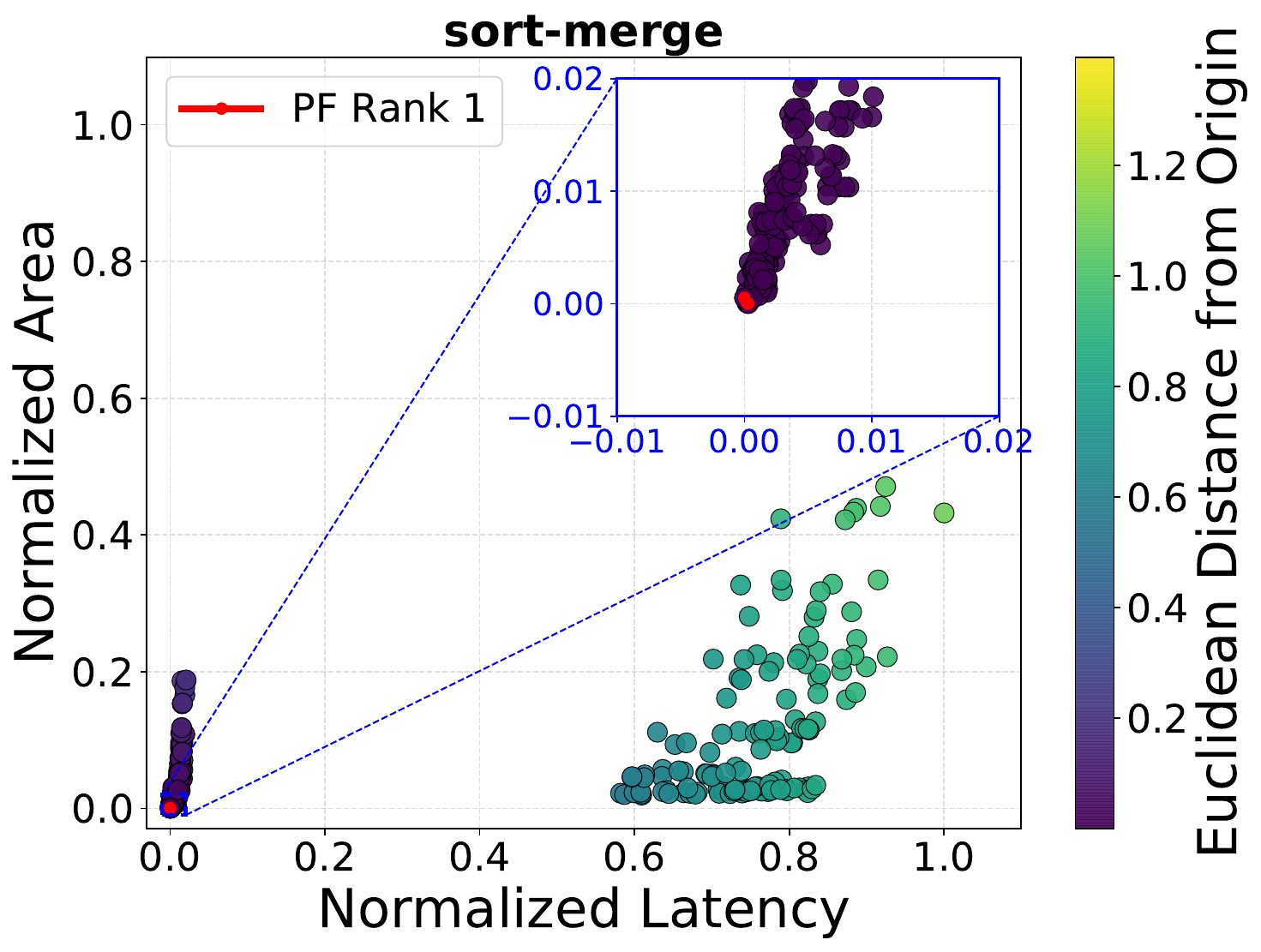}
        \label{fig:pf_roi_9}
    \end{subfigure}

     \vspace{\rowvspace}

    \begin{subfigure}[t]{\subfigwidth}
        \centering
        \includegraphics[
            width=\linewidth,
            height=\subfigheight,
            keepaspectratio
        ]{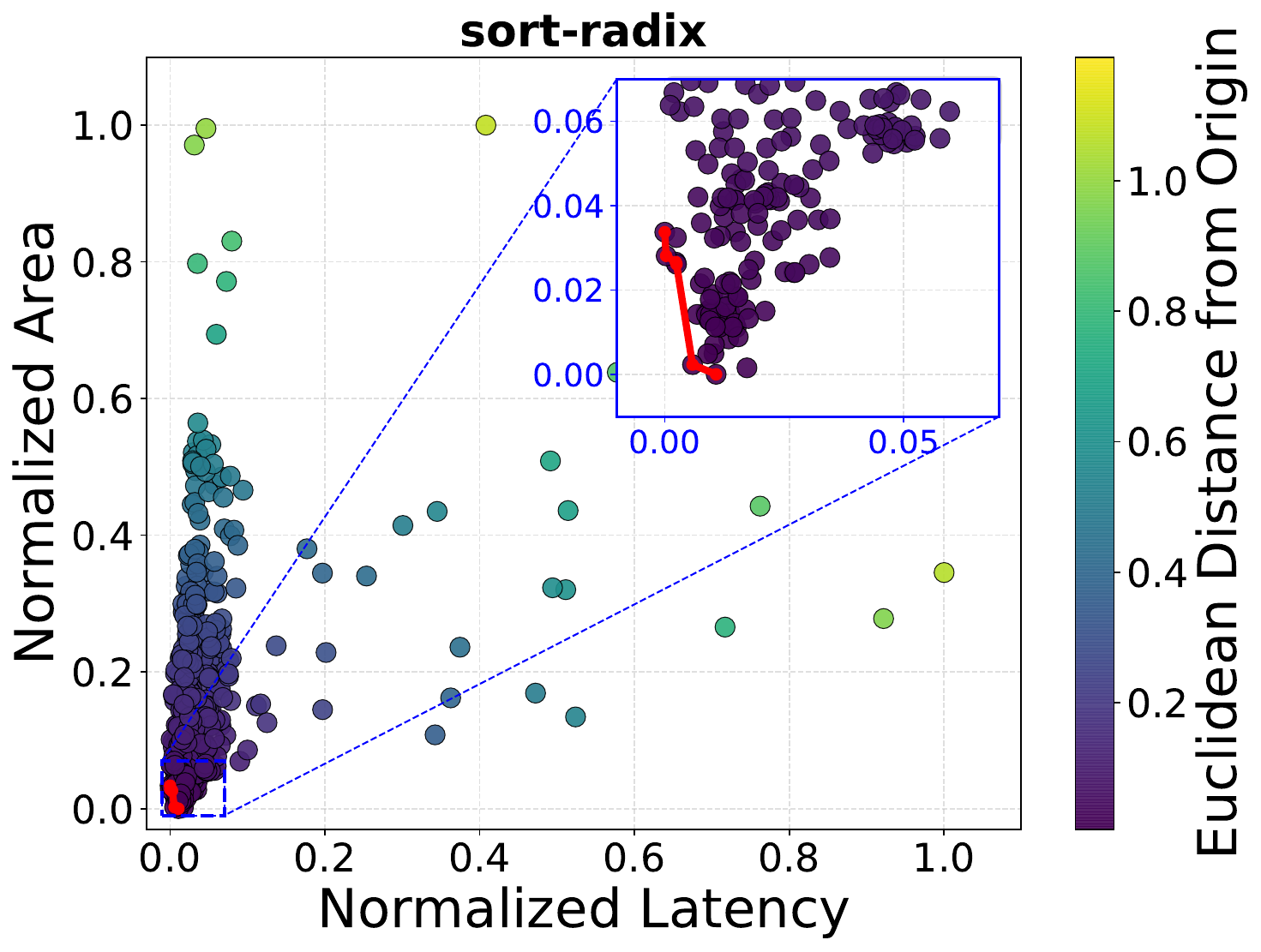}
        \label{fig:pf_roi_10}
    \end{subfigure}
    \hfill
    \begin{subfigure}[t]{\subfigwidth}
        \centering
        \includegraphics[
            width=\linewidth,
            height=\subfigheight,
            keepaspectratio
        ]{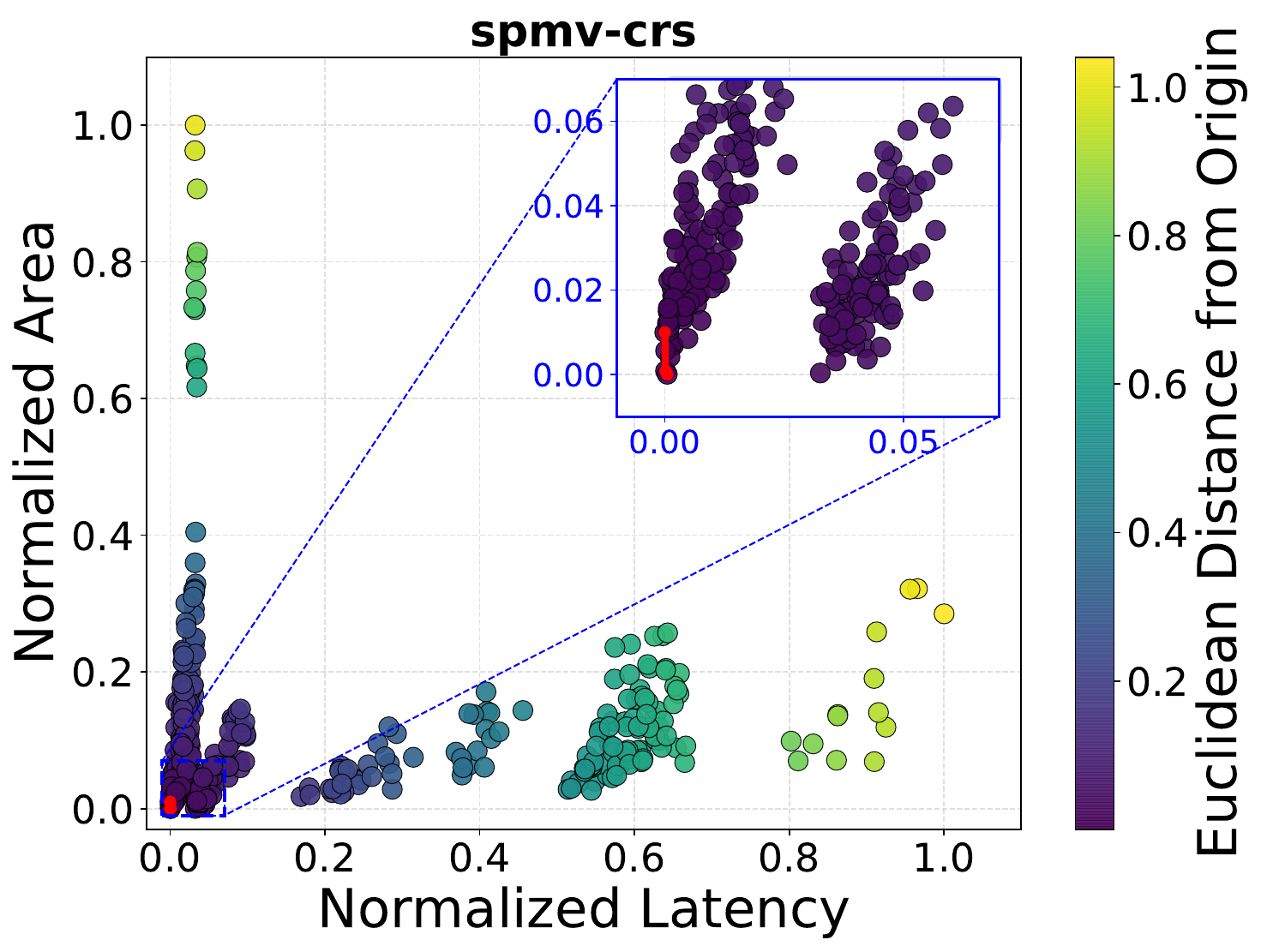}
        \label{fig:pf_roi_11}
    \end{subfigure}
    \hfill
    \begin{subfigure}[t]{\subfigwidth}
        \centering
        \includegraphics[
            width=\linewidth,
            height=\subfigheight,
            keepaspectratio
        ]{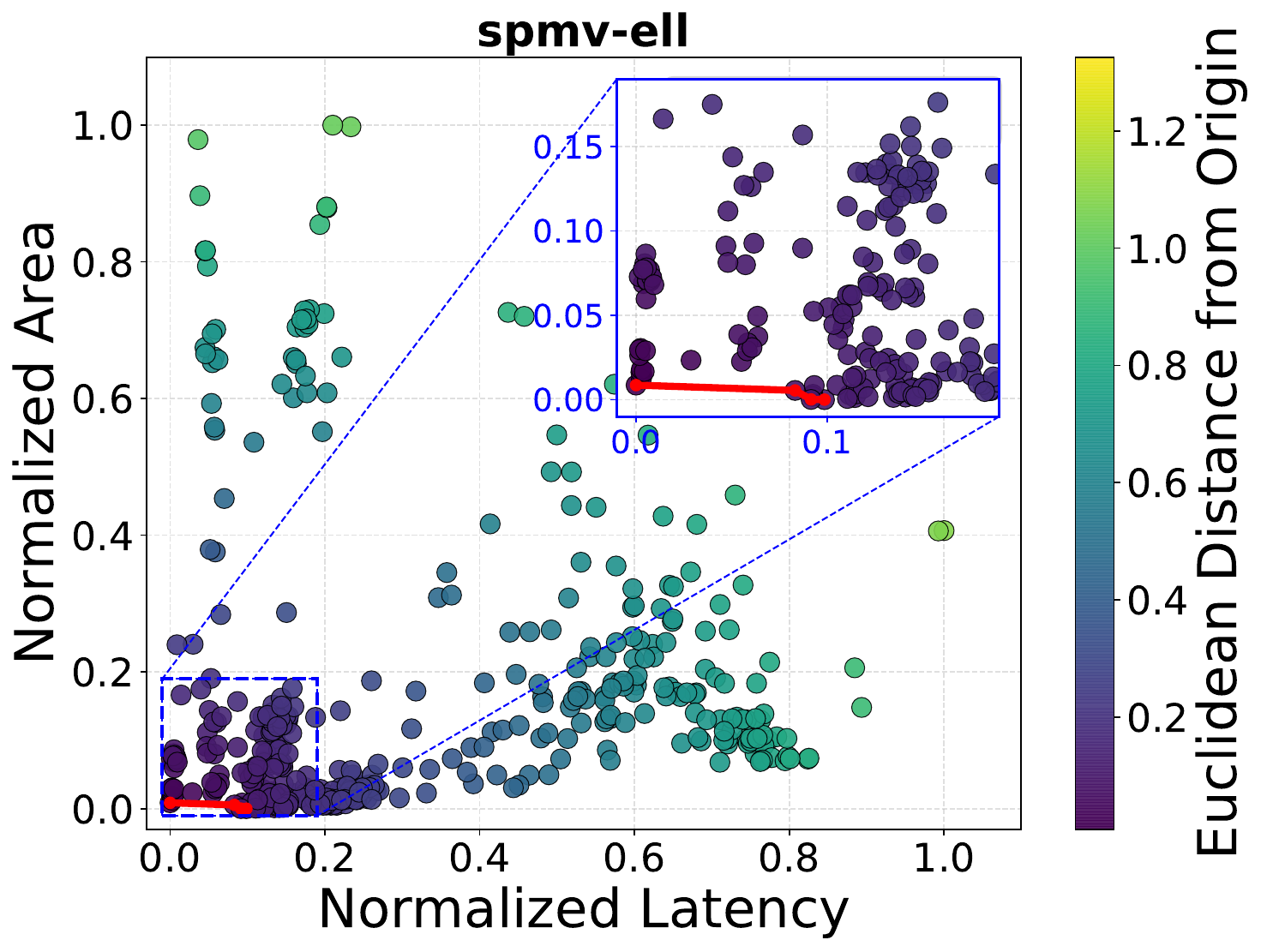}
        \label{fig:pf_roi_12}
    \end{subfigure}

     \vspace{\rowvspace}

    \begin{subfigure}[t]{\subfigwidth}
        \centering
        \includegraphics[
            width=\linewidth,
            height=\subfigheight,
            keepaspectratio
        ]{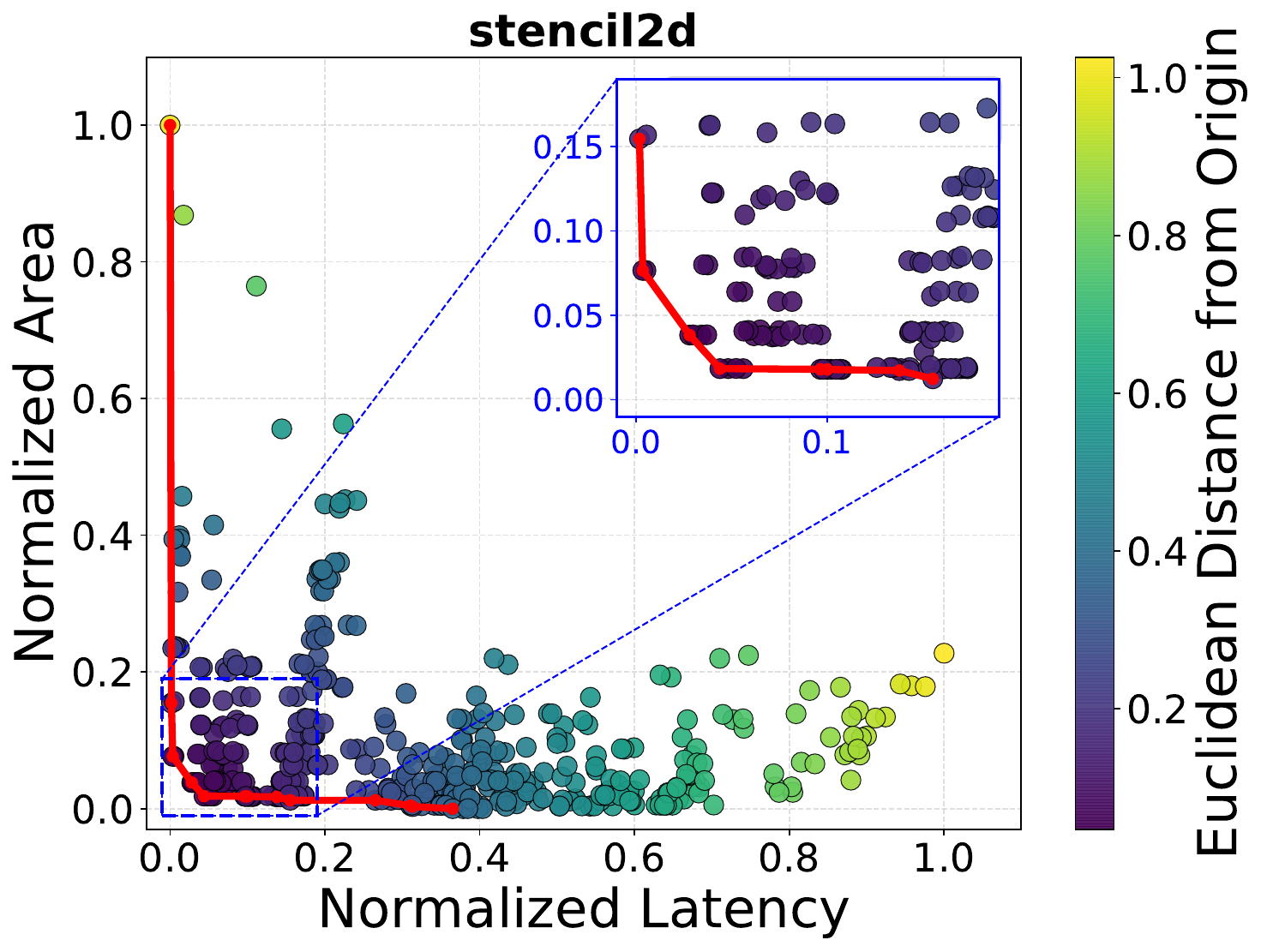}
        \label{fig:pf_roi_13}
    \end{subfigure}
    \hfill
    \begin{subfigure}[t]{\subfigwidth}
        \centering
        \includegraphics[
            width=\linewidth,
            height=\subfigheight,
            keepaspectratio
        ]{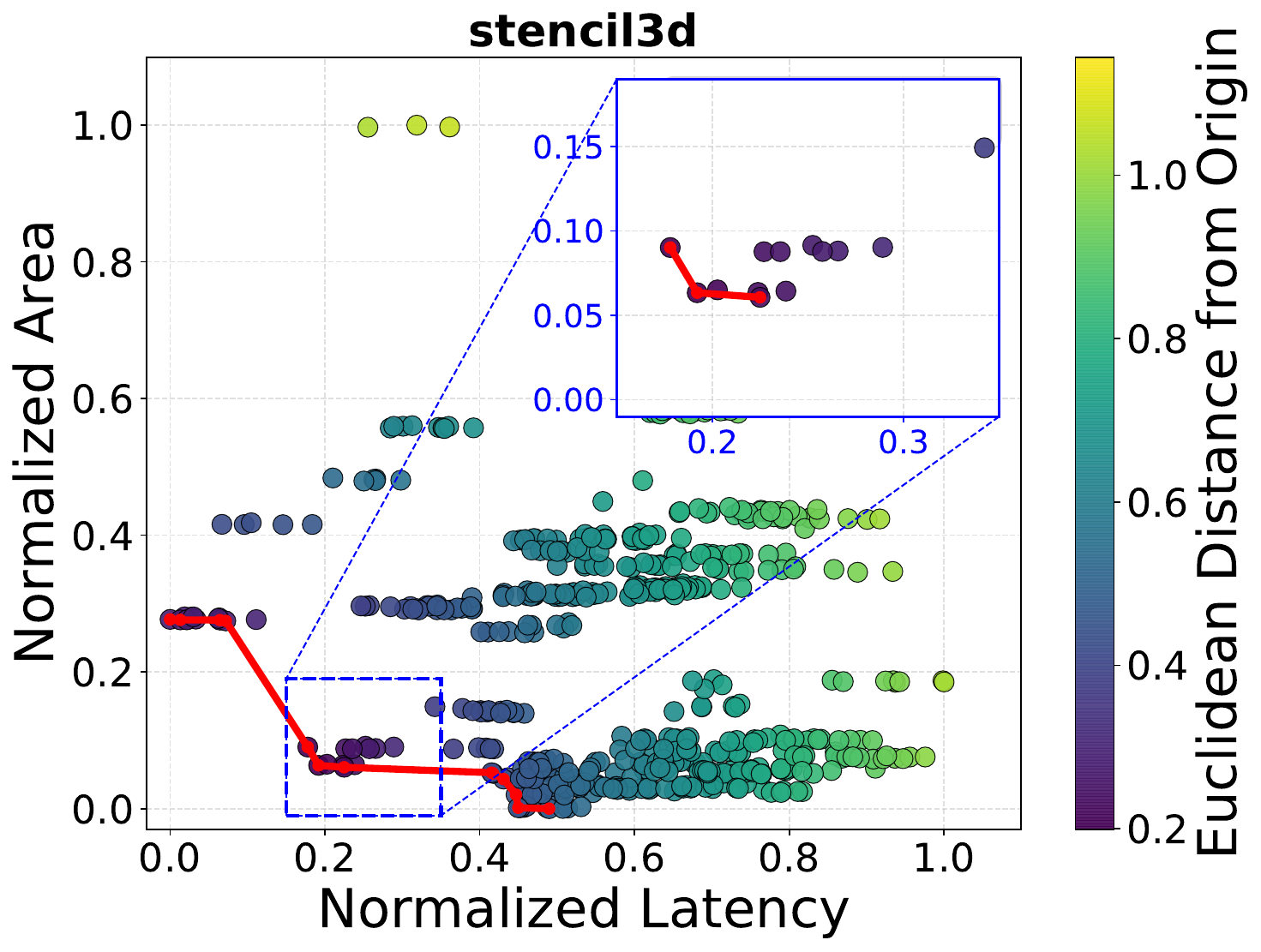}
        \label{fig:pf_roi_14}
    \end{subfigure}
    \hfill
    \begin{subfigure}[t]{\subfigwidth}
        \centering
        \includegraphics[
            width=\linewidth,
            height=\subfigheight,
            keepaspectratio
        ]{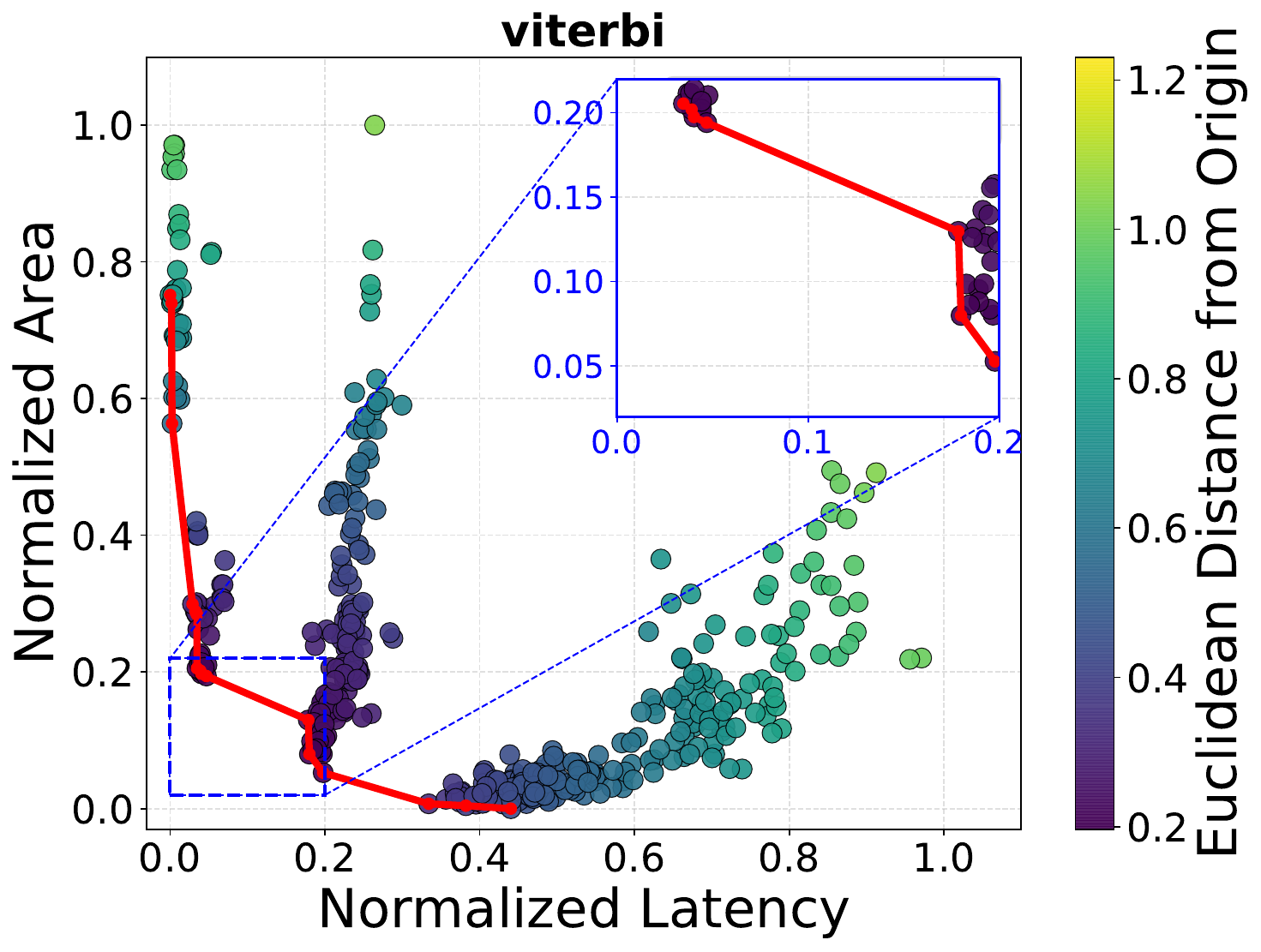}
        \label{fig:pf_roi_15}
    \end{subfigure}

     \vspace{\rowvspace}

    \caption{First-Rank PF (Red line) in ground-truth solution space for the 15 designs within the MFL-HLS dataset. For better visualization, only 30\% of the design space of each design is considered. }
    \label{fig_PF_design}
\end{figure*}

Figure~\ref{fig_PF_design} illustrates the ground-truth first-rank Pareto front for all 15 benchmark designs in the MFL-HLS dataset. To improve visual clarity and reduce excessive point density, only 30\% of the configurations from each design space are displayed. In each subplot, a configuration's color encodes its Euclidean distance from the origin in the objective space, indicating its relative position within the design space. The ground-truth first-rank Pareto front is highlighted by the red curve, clearly distinguishing the Pareto-optimal configurations from the remaining design points.

As shown, in several benchmarks, particularly near the Pareto front, multiple Pareto-optimal and near-Pareto configurations cluster densely, with some configurations exhibiting very similar or nearly overlapping objective values. In each subplot, we additionally magnify a representative portion of the Pareto region and show it as an inset in the upper-right corner. These zoomed views provide a more detailed visualization of the local geometry near the Pareto front.

\subsection{POCI: Recall and Precision per Design}
Tables~\ref{table_poci_recall_per_design} and~\ref{table_poci_precision_per_design} present the per-design POCI recall and precision results, respectively, across all evaluated models and EDA tools, corresponding to Tables VI and VII in the main manuscript. The reported values are averaged over 25 runs with design space sizes ranging from 50\% to 100\% of $|\mathcal{D}|$. 



\begin{table*}[!t]
  \centering
  \caption{MAPE (\%) on scaled targets per HLS Design --- Model: \texttt{Baseline ($G_{\textbf{hw}}$)}}
  \label{table_baseline_hw}
  \renewcommand{\arraystretch}{1.15}
  \begin{tabular*}{\textwidth}{@{\extracolsep{\fill}}l*{10}{r}@{}}
    \toprule
    \textbf{Design} &
    \textbf{LUT} & \textbf{FF} & \textbf{DSP} & \textbf{BRAM} &
    \textbf{CP} & \textbf{CC} & \textbf{Texe} &
    \textbf{Avg\_Res} & \textbf{Avg\_Per} & \textbf{Avg\_All} \\
    \midrule
    aes          & 0.74 & 0.66 &  0.00 &  0.97 &  7.51 & 1.24 & 1.27 &  0.59 & 3.34 & 1.77 \\
    bfs-bulk     & 5.81 & 5.09 & 31.12 &  0.00 & 11.41 & 0.76 & 1.20 & 10.50 & 4.46 & 7.91 \\
    bfs-queue    & 3.25 & 2.98 &  8.27 &  0.63 &  5.50 & 0.88 & 0.65 &  3.79 & 2.34 & 3.17 \\
    fft-stride   & 1.01 & 0.91 &  0.00 &  1.03 &  6.93 & 1.00 & 1.05 &  0.74 & 3.00 & 1.71 \\
    gemm-bulk    & 2.52 & 2.79 &  3.80 &  0.00 &  8.17 & 1.76 & 1.89 &  2.28 & 3.94 & 2.99 \\
    gemm-ncubed  & 4.29 & 4.74 &  9.60 &  0.00 & 10.91 & 2.44 & 2.15 &  4.66 & 5.17 & 4.87 \\
    md-knn       & 2.00 & 1.90 &  3.76 &  0.00 & 12.05 & 1.48 & 1.47 &  1.92 & 5.00 & 3.24 \\
    needwun      & 2.64 & 2.18 &  0.00 &  0.00 &  5.91 & 1.50 & 1.23 &  1.21 & 2.88 & 1.92 \\
    sort-merge   & 2.34 & 2.38 &  3.89 &  2.48 &  4.59 & 0.72 & 0.71 &  2.77 & 2.01 & 2.44 \\
    sort-radix   & 4.03 & 4.36 & 26.47 &  0.00 & 17.47 & 1.65 & 2.04 &  8.71 & 7.05 & 8.00 \\
    spmv-crs     & 5.28 & 5.77 & 13.40 & 25.23 & 17.28 & 1.16 & 1.31 & 12.42 & 6.58 & 9.92 \\
    spmv-ellpack & 2.35 & 3.08 &  4.62 &  0.00 &  9.06 & 1.64 & 1.60 &  2.51 & 4.10 & 3.19 \\
    stencil2d    & 3.29 & 3.57 &  8.75 &  0.00 &  9.33 & 1.91 & 1.69 &  3.90 & 4.31 & 4.08 \\
    stencil3d    & 3.47 & 2.33 & 20.20 &  1.98 &  5.98 & 0.67 & 0.93 &  6.99 & 2.53 & 5.08 \\
    viterbi      & 2.27 & 2.21 & 12.14 &  5.84 &  7.19 & 1.85 & 1.70 &  5.61 & 3.58 & 4.74 \\
    \midrule
    \textbf{Average} &
    \textbf{3.02} & \textbf{3.00} & \textbf{9.73} & \textbf{2.54} &
    \textbf{9.29} & \textbf{1.38} & \textbf{1.39} &
    \textbf{4.57} & \textbf{4.02} & \textbf{4.34} \\
    \bottomrule
  \end{tabular*}
\end{table*}


\begin{table*}[!t]
  \centering
  \caption{MAPE (\%) on scaled targets per HLS Design --- Model: \texttt{Baseline ($G_{\textbf{sw}}$)}}
  \label{table_baseline_sw}
  \renewcommand{\arraystretch}{1.15}
  \begin{tabular*}{\textwidth}{@{\extracolsep{\fill}}l*{10}{r}@{}}
    \toprule
    \textbf{Design} &
    \textbf{LUT} & \textbf{FF} & \textbf{DSP} & \textbf{BRAM} &
    \textbf{CP} & \textbf{CC} & \textbf{Texe} &
    \textbf{Avg\_Res} & \textbf{Avg\_Per} & \textbf{Avg\_All} \\
    \midrule
    aes          &  0.71 &  0.65 &  0.00 & 0.79 &  8.50 &  5.75 &  4.63 & 0.54 &  6.29 & 3.00 \\
    bfs-bulk     &  1.64 &  1.30 & 10.95 & 0.00 & 11.88 &  0.45 &  0.94 & 3.47 &  4.42 & 3.88 \\
    bfs-queue    &  4.27 &  5.23 & 10.76 & 0.51 & 10.01 & 11.38 & 10.40 & 5.20 & 10.60 & 7.51 \\
    fft-stride   &  1.24 &  1.30 &  0.00 & 0.62 &  7.75 &  3.25 &  3.15 & 0.79 &  4.72 & 2.47 \\
    gemm-bulk    &  3.80 &  3.81 & 12.00 & 0.00 & 10.95 &  7.37 &  6.37 & 4.90 &  8.23 & 6.33 \\
    gemm-ncubed  &  4.09 &  4.33 & 11.46 & 0.00 & 12.43 &  3.69 &  3.08 & 4.97 &  6.40 & 5.58 \\
    md-knn       &  2.76 &  3.91 &  8.64 & 0.00 & 13.43 &  8.19 &  6.46 & 3.83 &  9.36 & 6.20 \\
    needwun      & 18.18 & 18.49 &  0.00 & 0.00 & 24.88 &  4.21 &  1.70 & 9.17 & 10.26 & 9.64 \\
    sort-merge   &  3.47 &  2.85 &  6.63 & 3.85 &  4.08 &  0.37 &  0.43 & 4.20 &  1.63 & 3.10 \\
    sort-radix   &  2.44 &  3.46 & 23.74 & 0.00 & 15.63 &  2.09 &  2.09 & 7.41 &  6.60 & 7.06 \\
    spmv-crs     &  4.30 &  6.00 & 10.83 & 7.52 & 14.50 &  7.22 &  6.39 & 7.16 &  9.37 & 8.11 \\
    spmv-ellpack &  2.89 &  3.62 &  6.50 & 0.00 &  9.66 &  3.74 &  3.20 & 3.25 &  5.53 & 4.23 \\
    stencil2d    &  1.64 &  2.38 &  2.19 & 0.00 &  6.40 &  1.34 &  1.36 & 1.55 &  3.03 & 2.19 \\
    stencil3d    &  1.12 &  1.32 &  1.72 & 1.79 &  3.46 &  0.83 &  0.89 & 1.49 &  1.73 & 1.59 \\
    viterbi      &  3.70 &  3.39 & 17.74 & 4.06 &  9.89 &  2.69 &  2.27 & 7.22 &  4.95 & 6.25 \\
    \midrule
    \textbf{Average} &
    \textbf{3.75} & \textbf{4.14} & \textbf{8.21} & \textbf{1.28} &
    \textbf{10.90} & \textbf{4.17} & \textbf{3.56} &
    \textbf{4.34} & \textbf{6.21} & \textbf{5.14} \\
    \bottomrule
  \end{tabular*}
\end{table*}


\begin{table*}[!t]
  \centering
  \caption{MAPE (\%) on scaled targets per HLS Design --- Model: \texttt{MFL-E2E ($G_{\textbf{hw}}$)}}
  \label{table_mfl_e2e_hw}
  \renewcommand{\arraystretch}{1.15}
  \begin{tabular*}{\textwidth}{@{\extracolsep{\fill}}l*{10}{r}@{}}
    \toprule
    \textbf{Design} &
    \textbf{LUT} & \textbf{FF} & \textbf{DSP} & \textbf{BRAM} &
    \textbf{CP} & \textbf{CC} & \textbf{Texe} &
    \textbf{Avg\_Res} & \textbf{Avg\_Per} & \textbf{Avg\_All} \\
    \midrule
    aes          & 0.49 & 0.40 &  0.00 &  0.64 &  7.70 & 1.04 & 1.20 & 0.38 & 3.31 & 1.64 \\
    bfs-bulk     & 5.70 & 5.00 & 25.82 &  0.00 & 11.24 & 0.54 & 1.00 & 9.13 & 4.26 & 7.04 \\
    bfs-queue    & 3.06 & 2.90 &  8.25 &  1.00 &  5.02 & 0.33 & 0.51 & 3.80 & 1.95 & 3.01 \\
    fft-stride   & 0.91 & 0.89 &  0.00 &  0.84 &  7.14 & 0.57 & 0.79 & 0.66 & 2.83 & 1.59 \\
    gemm-bulk    & 2.30 & 2.80 &  3.74 &  0.00 &  8.02 & 1.23 & 1.24 & 2.21 & 3.50 & 2.76 \\
    gemm-ncubed  & 4.03 & 4.26 &  8.58 &  0.00 & 10.16 & 1.95 & 1.92 & 4.22 & 4.68 & 4.41 \\
    md-knn       & 1.78 & 1.70 &  3.56 &  0.00 & 11.06 & 1.17 & 1.22 & 1.76 & 4.48 & 2.93 \\
    needwun      & 2.26 & 1.82 &  0.00 &  0.00 &  5.54 & 1.00 & 1.03 & 1.02 & 2.53 & 1.67 \\
    sort-merge   & 2.30 & 1.73 &  2.25 &  1.80 &  4.36 & 0.27 & 0.38 & 2.02 & 1.67 & 1.87 \\
    sort-radix   & 3.77 & 4.20 & 24.73 &  0.00 & 17.17 & 1.25 & 1.80 & 8.18 & 6.74 & 7.56 \\
    spmv-crs     & 3.83 & 4.63 & 10.85 & 18.04 & 13.38 & 0.40 & 0.87 & 9.34 & 4.88 & 7.43 \\
    spmv-ellpack & 2.45 & 3.01 &  4.37 &  0.00 &  9.25 & 1.37 & 1.46 & 2.46 & 4.03 & 3.13 \\
    stencil2d    & 3.31 & 3.45 &  8.44 &  0.00 &  9.17 & 1.60 & 1.40 & 3.80 & 4.06 & 3.91 \\
    stencil3d    & 2.89 & 1.89 & 15.07 &  1.70 &  4.74 & 0.48 & 0.46 & 5.39 & 1.89 & 3.89 \\
    viterbi      & 2.06 & 2.01 & 10.83 &  4.59 &  6.72 & 1.20 & 1.19 & 4.87 & 3.04 & 4.09 \\
    \midrule
    \textbf{Average} &
    \textbf{2.74} & \textbf{2.71} & \textbf{8.43} & \textbf{1.91} &
    \textbf{8.71} & \textbf{0.96} & \textbf{1.10} &
    \textbf{3.95} & \textbf{3.59} & \textbf{3.80} \\
    \bottomrule
  \end{tabular*}
\end{table*}


\begin{table*}[!t]
  \centering
  \caption{MAPE (\%) on scaled targets per HLS Design --- Model: \texttt{MFL-E2E ($G_{\textbf{sw}}$)}}
  \label{table_mfl_e2e_sw}
  \renewcommand{\arraystretch}{1.15}
  \begin{tabular*}{\textwidth}{@{\extracolsep{\fill}}l*{10}{r}@{}}
    \toprule
    \textbf{Design} &
    \textbf{LUT} & \textbf{FF} & \textbf{DSP} & \textbf{BRAM} &
    \textbf{CP} & \textbf{CC} & \textbf{Texe} &
    \textbf{Avg\_Res} & \textbf{Avg\_Per} & \textbf{Avg\_All} \\
    \midrule
    aes          &  0.65 &  0.57 &  0.00 & 0.49 &  7.80 &  5.49 & 4.44 & 0.43 &  5.91 & 2.78 \\
    bfs-bulk     &  1.72 &  1.41 & 11.92 & 0.00 & 10.86 &  0.30 & 0.81 & 3.76 &  3.99 & 3.86 \\
    bfs-queue    &  4.00 &  4.72 &  9.92 & 1.25 &  9.84 & 10.20 & 9.52 & 4.97 &  9.85 & 7.06 \\
    fft-stride   &  1.24 &  1.30 &  0.00 & 0.55 &  8.51 &  2.96 & 3.00 & 0.77 &  4.82 & 2.51 \\
    gemm-bulk    &  3.63 &  3.94 & 11.23 & 0.00 & 10.93 &  7.38 & 6.48 & 4.70 &  8.26 & 6.23 \\
    gemm-ncubed  &  3.73 &  4.36 & 12.14 & 0.00 & 10.47 &  3.20 & 2.79 & 5.06 &  5.48 & 5.24 \\
    md-knn       &  2.54 &  3.58 &  8.31 & 0.00 & 13.37 &  8.13 & 6.19 & 3.61 &  9.23 & 6.02 \\
    needwun      & 16.48 & 16.59 &  0.00 & 0.00 & 24.74 &  3.78 & 1.58 & 8.27 & 10.03 & 9.02 \\
    sort-merge   &  3.37 &  2.84 &  6.14 & 4.16 &  4.03 &  0.33 & 0.38 & 4.13 &  1.58 & 3.04 \\
    sort-radix   &  2.23 &  3.29 & 18.32 & 0.00 & 15.13 &  1.68 & 1.78 & 5.96 &  6.20 & 6.06 \\
    spmv-crs     &  3.99 &  5.58 & 10.24 & 7.05 & 14.00 &  6.97 & 6.28 & 6.72 &  9.08 & 7.73 \\
    spmv-ellpack &  2.76 &  3.49 &  6.70 & 0.00 & 10.14 &  3.47 & 3.13 & 3.24 &  5.58 & 4.24 \\
    stencil2d    &  1.12 &  1.58 &  1.57 & 0.00 &  5.48 &  0.67 & 0.81 & 1.07 &  2.32 & 1.61 \\
    stencil3d    &  0.90 &  0.69 &  1.52 & 1.09 &  2.71 &  0.34 & 0.48 & 1.05 &  1.18 & 1.10 \\
    viterbi      &  3.07 &  2.97 & 14.89 & 3.74 &  9.32 &  2.40 & 2.07 & 6.17 &  4.60 & 5.49 \\
    \midrule
    \textbf{Average} &
    \textbf{3.43} & \textbf{3.79} & \textbf{7.53} & \textbf{1.22} &
    \textbf{10.49} & \textbf{3.82} & \textbf{3.32} &
    \textbf{3.99} & \textbf{5.87} & \textbf{4.80} \\
    \bottomrule
  \end{tabular*}
\end{table*}


\begin{table*}[!t]
  \centering
  \caption{MAPE (\%) on scaled targets per HLS Design --- Model: \texttt{MFL-HH ($G_{\textbf{hw}}, G_{\textbf{sw}}$)}}
  \label{table_mfl_hh}
  \renewcommand{\arraystretch}{1.15}
  \begin{tabular*}{\textwidth}{@{\extracolsep{\fill}}l*{10}{r}@{}}
    \toprule
    \textbf{Design} &
    \textbf{LUT} & \textbf{FF} & \textbf{DSP} & \textbf{BRAM} &
    \textbf{CP} & \textbf{CC} & \textbf{Texe} &
    \textbf{Avg\_Res} & \textbf{Avg\_Per} & \textbf{Avg\_All} \\
    \midrule
    aes          & 0.37 & 0.31 &  0.00 & 0.42 &  8.35 & 0.85 & 1.11 & 0.28 & 3.44 & 1.63 \\
    bfs-bulk     & 3.83 & 3.35 & 19.22 & 0.00 & 10.85 & 0.50 & 0.94 & 6.60 & 4.10 & 5.53 \\
    bfs-queue    & 1.86 & 1.78 &  3.71 & 0.64 &  5.53 & 0.29 & 0.43 & 2.00 & 2.08 & 2.03 \\
    fft-stride   & 1.01 & 0.90 &  0.00 & 0.59 &  7.93 & 0.41 & 0.71 & 0.63 & 3.02 & 1.65 \\
    gemm-bulk    & 1.39 & 1.67 &  2.10 & 0.00 &  6.93 & 0.70 & 0.87 & 1.29 & 2.83 & 1.95 \\
    gemm-ncubed  & 2.59 & 2.86 &  6.82 & 0.00 &  8.34 & 1.49 & 1.50 & 3.07 & 3.78 & 3.37 \\
    md-knn       & 0.78 & 0.86 &  1.90 & 0.00 &  8.66 & 0.41 & 0.76 & 0.89 & 3.28 & 1.91 \\
    needwun      & 0.70 & 0.74 &  0.00 & 0.00 &  4.24 & 0.42 & 0.51 & 0.36 & 1.72 & 0.94 \\
    sort-merge   & 1.59 & 1.40 &  2.03 & 1.36 &  3.94 & 0.21 & 0.29 & 1.60 & 1.48 & 1.55 \\
    sort-radix   & 2.34 & 3.19 & 16.18 & 0.00 & 16.02 & 1.25 & 1.63 & 5.43 & 6.30 & 5.80 \\
    spmv-crs     & 2.44 & 2.96 &  6.22 & 9.66 &  8.90 & 0.40 & 0.72 & 5.32 & 3.34 & 4.47 \\
    spmv-ellpack & 1.88 & 2.54 &  3.83 & 0.00 &  8.83 & 1.03 & 1.21 & 2.06 & 3.69 & 2.76 \\
    stencil2d    & 1.32 & 1.74 &  2.04 & 0.00 &  6.53 & 0.88 & 0.99 & 1.28 & 2.80 & 1.93 \\
    stencil3d    & 1.10 & 0.78 &  4.42 & 0.92 &  3.30 & 0.30 & 0.36 & 1.80 & 1.32 & 1.60 \\
    viterbi      & 1.53 & 1.59 &  7.72 & 2.10 &  6.69 & 0.68 & 0.81 & 3.23 & 2.73 & 3.02 \\
    \midrule
    \textbf{Average} &
    \textbf{1.65} & \textbf{1.78} & \textbf{5.08} & \textbf{1.05} &
    \textbf{7.67} & \textbf{0.65} & \textbf{0.86} &
    \textbf{2.39} & \textbf{3.06} & \textbf{2.68} \\
    \bottomrule
  \end{tabular*}
\end{table*}


\begin{table*}[!t]
  \centering
  \caption{Per-design and per-metric comparison of QoR prediction 
  accuracy across five models. Symbols identify the models achieving 
  the lowest MAPE on scaled targets. Multiple symbols indicate ties, 
  while an em dash indicates zero MAPE across all models.}
  \label{table_qor_model_comparison}
  \renewcommand{\arraystretch}{1.15}

  \begin{tabularx}{\textwidth}{@{}l*{10}{>{\centering\arraybackslash}X}@{}}
    \toprule
    \textbf{Design} &
    \textbf{LUT} & \textbf{FF} & \textbf{DSP} & \textbf{BRAM} &
    \textbf{CP} & \textbf{CC} & \textbf{Texe} &
    \textbf{Avg\_Res} & \textbf{Avg\_Per} & \textbf{Avg\_All} \\
    \midrule

    aes
    & \MFLHH & \MFLHH & \ZeroMAPE & \MFLHH
    & \BaseHW & \MFLHH & \MFLHH
    & \MFLHH & \MFLHW & \MFLHH \\

    bfs-bulk
    & \BaseSW & \BaseSW & \BaseSW & \ZeroMAPE
    & \MFLHH & \MFLSW & \MFLSW
    & \BaseSW & \MFLSW & \MFLSW \\

    bfs-queue
    & \MFLHH & \MFLHH & \MFLHH & \BaseSW
    & \MFLHW & \MFLHH & \MFLHH
    & \MFLHH & \MFLHW & \MFLHH \\

    fft-stride
    & \MFLHW & \MFLHW & \ZeroMAPE & \MFLSW
    & \BaseHW & \MFLHH & \MFLHH
    & \MFLHH & \MFLHW & \MFLHW \\

    gemm-bulk
    & \MFLHH & \MFLHH & \MFLHH & \ZeroMAPE
    & \MFLHH & \MFLHH & \MFLHH
    & \MFLHH & \MFLHH & \MFLHH \\

    gemm-ncubed
    & \MFLHH & \MFLHH & \MFLHH & \ZeroMAPE
    & \MFLHH & \MFLHH & \MFLHH
    & \MFLHH & \MFLHH & \MFLHH \\

    md-knn
    & \MFLHH & \MFLHH & \MFLHH & \ZeroMAPE
    & \MFLHH & \MFLHH & \MFLHH
    & \MFLHH & \MFLHH & \MFLHH \\

    needwun
    & \MFLHH & \MFLHH & \ZeroMAPE & \ZeroMAPE
    & \MFLHH & \MFLHH & \MFLHH
    & \MFLHH & \MFLHH & \MFLHH \\

    sort-merge
    & \MFLHH & \MFLHH & \MFLHH & \MFLHH
    & \MFLHH & \MFLHH & \MFLHH
    & \MFLHH & \MFLHH & \MFLHH \\

    sort-radix
    & \MFLSW & \MFLHH & \MFLHH & \ZeroMAPE
    & \MFLSW & \MFLHW\,\MFLHH & \MFLHH
    & \MFLHH & \MFLSW & \MFLHH \\

    spmv-crs
    & \MFLHH & \MFLHH & \MFLHH & \MFLSW
    & \MFLHH & \MFLHW\,\MFLHH & \MFLHH
    & \MFLHH & \MFLHH & \MFLHH \\

    spmv-ellpack
    & \MFLHH & \MFLHH & \MFLHH & \ZeroMAPE
    & \MFLHH & \MFLHH & \MFLHH
    & \MFLHH & \MFLHH & \MFLHH \\

    stencil2d
    & \MFLSW & \MFLSW & \MFLSW & \ZeroMAPE
    & \MFLSW & \MFLSW & \MFLSW
    & \MFLSW & \MFLSW & \MFLSW \\

    stencil3d
    & \MFLSW & \MFLSW & \MFLSW & \MFLHH
    & \MFLSW & \MFLHH & \MFLHH
    & \MFLSW & \MFLSW & \MFLSW \\

    viterbi
    & \MFLHH & \MFLHH & \MFLHH & \MFLHH
    & \MFLHH & \MFLHH & \MFLHH
    & \MFLHH & \MFLHH & \MFLHH \\

    \midrule
    \textbf{Winner}
    & \MFLHH & \MFLHH & \MFLHH & \MFLHH
    & \MFLHH & \MFLHH & \MFLHH
    & \MFLHH & \MFLHH & \MFLHH \\
    \bottomrule
  \end{tabularx}

  \vspace{2mm}

  {\footnotesize
    \BaseHW~Baseline ($G_{\text{hw}}$)
    \quad
    \BaseSW~Baseline ($G_{\text{sw}}$)
    \quad
    \MFLHW~MFL-E2E ($G_{\text{hw}}$)
    \quad
    \MFLSW~MFL-E2E ($G_{\text{sw}}$)
    \quad
    \MFLHH~MFL-HH
  }
\end{table*}

\label{Sec_SUB_POCI_RECALL}

\clearpage

\begin{strip}
\centering


\begingroup

\captionof{table}{Per-design POCI recall (\%) across evaluated models
and EDA tools, averaged over 25 runs with design space sizes
ranging from 50\% to 100\%. Bold values indicate the highest
recall for each design.}
\label{table_poci_recall_per_design}

\renewcommand{\arraystretch}{1.15}
\setlength{\tabcolsep}{3pt}

\begin{tabular*}{\textwidth}{@{\extracolsep{\fill}}l*{8}{c}@{}}
    \toprule
    \textbf{Design}
    & \textbf{Baseline}
    & \textbf{MFL-E2E}
    & \textbf{Baseline}
    & \textbf{MFL-E2E}
    & \textbf{VitisHLS}
    & \textbf{VivadoPSYN}
    & \textbf{PLFM}
    & \textbf{MFL-HH} \\

    & $G_{\text{hw}}$
    & $G_{\text{hw}}$
    & $G_{\text{sw}}$
    & $G_{\text{sw}}$
    &
    &
    & $G_{\text{hw}},G_{\text{sw}}$
    & $G_{\text{hw}},G_{\text{sw}}$ \\
    \midrule

    aes
    & 65.22 & \textbf{66.86} & 21.35 & 28.41
    & 21.65 & 52.10 & 35.75 & 65.26 \\

    bfs-bulk
    & \textbf{73.20} & 48.71 & 60.91 & 43.46
    & 33.60 & 57.63 & 70.58 & 69.57 \\

    bfs-queue
    & 61.11 & \textbf{73.15} & 71.56 & 71.53
    & 41.14 & 37.81 & 66.00 & 73.08 \\

    fft-stride
    & 21.00 & 17.53 & 14.96 & 6.21
    & 22.27 & 20.75 & 18.74 & \textbf{29.72} \\

    gemm-bulk
    & 77.93 & 65.18 & 73.61 & 68.93
    & 50.49 & 56.95 & 74.06 & \textbf{82.36} \\

    gemm-ncubed
    & 47.24 & 59.10 & 53.69 & 51.88
    & 40.73 & 46.63 & 46.26 & \textbf{62.58} \\

    md-knn
    & 46.80 & 75.86 & 49.32 & 34.15
    & 36.81 & 38.37 & 60.58 & \textbf{85.84} \\

    needwun
    & 38.65 & 38.66 & 11.99 & 30.55
    & 45.14 & 44.73 & \textbf{56.57} & 41.01 \\

    sort-merge
    & 68.64 & \textbf{69.34} & 66.85 & 50.66
    & 42.50 & 52.81 & 64.30 & 64.15 \\

    sort-radix
    & 28.70 & 41.85 & 46.48 & \textbf{58.53}
    & 42.23 & 41.67 & 37.79 & 38.97 \\

    spmv-crs
    & 21.46 & 58.12 & 55.89 & 47.76
    & 44.46 & 42.97 & \textbf{65.66} & 58.85 \\

    spmv-ellpack
    & 59.48 & 54.63 & 65.03 & 66.18
    & 47.18 & 47.58 & 56.62 & \textbf{70.97} \\

    stencil2d
    & 71.94 & 66.25 & 75.07 & \textbf{85.74}
    & 48.28 & 58.94 & 78.54 & 77.24 \\

    stencil3d
    & 48.35 & 20.53 & 24.58 & 35.13
    & 47.31 & 54.20 & \textbf{72.45} & 65.10 \\

    viterbi
    & 46.77 & 58.31 & 50.78 & 63.51
    & 42.67 & 45.26 & 44.39 & \textbf{64.28} \\

    \midrule
    \textbf{Average}
    & 51.77 & 54.27 & 49.47 & 49.51
    & 40.43 & 46.56 & 56.55 & \textbf{63.27} \\
    \bottomrule
\end{tabular*}

\vspace{0.5cm}

\captionof{table}{Per-design POCI precision (\%) across evaluated models
and EDA tools, averaged over 25 runs with design space sizes
ranging from 50\% to 100\%. Bold values indicate the highest
precision for each design.}
\label{table_poci_precision_per_design}

\renewcommand{\arraystretch}{1.15}
\setlength{\tabcolsep}{3pt}

\begin{tabular*}{\textwidth}{@{\extracolsep{\fill}}l*{8}{c}@{}}
    \toprule
    \textbf{Design}
    & \textbf{Baseline}
    & \textbf{MFL-E2E}
    & \textbf{Baseline}
    & \textbf{MFL-E2E}
    & \textbf{VitisHLS}
    & \textbf{VivadoPSYN}
    & \textbf{PLFM}
    & \textbf{MFL-HH} \\

    & $G_{\text{hw}}$
    & $G_{\text{hw}}$
    & $G_{\text{sw}}$
    & $G_{\text{sw}}$
    &
    &
    & $G_{\text{hw}},G_{\text{sw}}$
    & $G_{\text{hw}},G_{\text{sw}}$ \\
    \midrule

    aes
    & 17.31 & 23.64 & 27.05 & 23.97
    & \textbf{68.56} & 68.20 & 37.21 & 42.76 \\

    bfs-bulk
    & 30.51 & \textbf{59.69} & 49.32 & 54.22
    & 23.90 & 50.68 & 39.25 & 49.42 \\

    bfs-queue
    & 45.36 & \textbf{85.34} & 22.15 & 46.94
    & 38.13 & 65.42 & 71.04 & 68.16 \\

    fft-stride
    & 26.20 & 15.63 & 19.79 & 9.55
    & \textbf{43.99} & 36.09 & 23.73 & 35.25 \\

    gemm-bulk
    & 61.90 & 69.86 & 53.54 & 40.71
    & 63.67 & 70.14 & 67.06 & \textbf{74.11} \\

    gemm-ncubed
    & 57.49 & 49.55 & 43.90 & 42.20
    & 69.10 & \textbf{70.38} & 53.45 & 70.13 \\

    md-knn
    & 28.59 & 52.04 & 23.40 & 21.81
    & \textbf{80.78} & 52.27 & 25.44 & 63.24 \\

    needwun
    & 28.97 & 30.92 & 17.37 & 25.62
    & 34.15 & 37.02 & 27.36 & \textbf{49.73} \\

    sort-merge
    & 42.84 & 44.85 & 55.49 & \textbf{95.74}
    & 79.12 & 56.67 & 85.30 & 74.96 \\

    sort-radix
    & 34.09 & 44.86 & 60.88 & \textbf{64.99}
    & 64.15 & 62.45 & 42.17 & 60.59 \\

    spmv-crs
    & 20.37 & 34.40 & 32.69 & 29.80
    & 52.12 & \textbf{80.44} & 39.13 & 63.35 \\

    spmv-ellpack
    & 62.06 & 54.68 & 49.65 & 60.12
    & 69.25 & 72.86 & 63.19 & \textbf{75.64} \\

    stencil2d
    & 48.68 & 67.27 & 62.54 & 70.74
    & \textbf{72.25} & 70.13 & 63.33 & 65.23 \\

    stencil3d
    & 17.45 & 17.61 & 48.17 & 64.06
    & 35.28 & 52.24 & \textbf{68.06} & 63.02 \\

    viterbi
    & 38.42 & 57.63 & 37.31 & 46.70
    & 56.30 & 60.55 & 55.45 & \textbf{70.01} \\

    \midrule
    \textbf{Average}
    & 37.35 & 47.20 & 40.22 & 46.48
    & 56.72 & 60.37 & 50.74 & \textbf{61.70} \\
    \bottomrule
\end{tabular*}

\par
\endgroup

\vspace{0.5cm}


\begingroup

\captionof{table}{Per-design average IGD across evaluated models
and EDA tools, averaged over 10 runs with varying design space
sizes ranging from 41\% to 99\%. Bold values indicate the lowest
IGD for each design.}
\label{table_igd_per_design}

\renewcommand{\arraystretch}{1.15}
\setlength{\tabcolsep}{3pt}

\begin{tabular*}{\textwidth}{@{\extracolsep{\fill}}l*{8}{c}@{}}
    \toprule
    \textbf{Design}
    & \textbf{Baseline}
    & \textbf{MFL-E2E}
    & \textbf{Baseline}
    & \textbf{MFL-E2E}
    & \textbf{VitisHLS}
    & \textbf{VivadoPSYN}
    & \textbf{PLFM}
    & \textbf{MFL-HH} \\

    & $G_{\text{hw}}$
    & $G_{\text{hw}}$
    & $G_{\text{sw}}$
    & $G_{\text{sw}}$
    &
    &
    & $G_{\text{hw}},G_{\text{sw}}$
    & $G_{\text{hw}},G_{\text{sw}}$ \\
    \midrule

    aes
    & 0.21338 & \textbf{0.12307} & 0.51842 & 0.33681
    & 2.67295 & 0.32253 & 0.20667 & 0.16950 \\

    bfs-bulk
    & 1.15509 & \textbf{0.74326} & 2.59223 & 3.61204
    & 2.66177 & 6.51248 & 1.01823 & 0.76678 \\

    bfs-queue
    & 113.23663 & 14.98050 & 20.96932 & 24.76870
    & 603.83879 & 19.31139 & 232.69224 & \textbf{6.73805} \\

    fft-stride
    & 0.39578 & 0.25130 & 0.69670 & 0.75519
    & 29.53589 & 20.56072 & \textbf{0.18719} & 0.19776 \\

    gemm-bulk
    & 0.12317 & 0.14699 & 0.22789 & 0.10922
    & 0.45766 & \textbf{0.08829} & 0.09685 & 0.17256 \\

    gemm-ncubed
    & 0.14653 & 0.05878 & 0.09632 & \textbf{0.05097}
    & 0.14269 & 0.05303 & 0.10906 & 0.09429 \\

    md-knn
    & 0.10942 & \textbf{0.02775} & 0.32003 & 0.22442
    & 0.27841 & 0.08429 & 0.04210 & 0.06227 \\

    needwun
    & 0.11511 & 0.08029 & 0.37414 & 0.09175
    & 0.30058 & 0.20726 & \textbf{0.03445} & 0.06040 \\

    sort-merge
    & 3.61853 & 0.95078 & 1.88517 & 2.40978
    & 57.80543 & 18.36906 & 0.74539 & \textbf{0.55017} \\

    sort-radix
    & 0.26930 & 0.29332 & 0.31551 & \textbf{0.23608}
    & 1.87970 & 0.46307 & 0.33026 & 0.44152 \\

    spmv-crs
    & 0.64342 & 0.54823 & 1.73792 & 0.57989
    & 29.43750 & 7.51908 & 0.51181 & \textbf{0.42785} \\

    spmv-ellpack
    & 0.55943 & 0.20887 & 0.14373 & 0.66111
    & 0.57493 & 0.15650 & 0.13872 & \textbf{0.12329} \\

    stencil2d
    & 0.08335 & 0.10444 & 0.05403 & 0.05290
    & 0.07642 & \textbf{0.04497} & 0.09035 & 0.06593 \\

    stencil3d
    & 0.26621 & 0.18282 & 0.51581 & 0.31866
    & 0.42574 & 0.31970 & \textbf{0.07207} & 0.07629 \\

    viterbi
    & 0.05128 & 0.03780 & 0.17643 & 0.11218
    & 0.11922 & 0.16001 & 0.13050 & \textbf{0.02499} \\

    \midrule
    \textbf{Average}
    & 8.06578 & 1.24921 & 2.04158 & 2.28798
    & 48.68051 & 4.94483 & 15.76039 & \textbf{0.66478} \\
    \bottomrule
\end{tabular*}

\par
\endgroup

\vspace{0.5cm}


\begingroup

\captionof{table}{Ablation study on the contribution of lower-fidelity QoR
predictions within MFL-E2E ($G_{\text{hw}}$), evaluated using
MAPE (\%) on transformed targets.}
\label{Table_Ablation_Fidelity}

\setlength{\tabcolsep}{4pt}
\renewcommand{\arraystretch}{1.15}
\small

\begin{tabularx}{\textwidth}{@{}cl|*{7}{>{\centering\arraybackslash}X}|*{3}{>{\centering\arraybackslash}X}@{}}
\toprule
\textbf{Scenario}
& \textbf{PIMP MLPs Input}
& \textbf{LUT}
& \textbf{FF}
& \textbf{DSP}
& \textbf{BRAM}
& \textbf{CP}
& \textbf{CC}
& $\boldsymbol{T}_{\textbf{exe}}$
& $\boldsymbol{\overline{\textbf{Res}}}$
& $\boldsymbol{\overline{\textbf{Per}}}$
& $\boldsymbol{\overline{\textbf{All}}}$ \\
\midrule

1
& $\boldsymbol{z}_{\text{hw}}$
& 3.02
& 3.00
& 9.73
& 2.54
& 9.29
& 1.38
& 1.39
& 4.57
& 4.02
& 4.34 \\

2
& $\boldsymbol{z}_{\text{hw}} \Vert \hat{\boldsymbol{y}}_{\text{hls}}$
& \underline{2.88}
& \underline{2.88}
& 9.14
& 2.54
& 8.95
& \underline{1.07}
& 1.22
& 4.36
& 3.75
& 4.10 \\

3
& $\boldsymbol{z}_{\text{hw}} \Vert \hat{\boldsymbol{y}}_{\text{psyn}}$
& 2.89
& 2.90
& \underline{9.04}
& \underline{2.41}
& \underline{8.77}
& 1.10
& \underline{1.21}
& \underline{4.31}
& \underline{3.69}
& \underline{4.05} \\

4
& $\boldsymbol{z}_{\text{hw}} \Vert \hat{\boldsymbol{y}}_{\text{hls}}
\Vert \hat{\boldsymbol{y}}_{\text{psyn}}$
& \textbf{2.74}
& \textbf{2.71}
& \textbf{8.43}
& \textbf{1.91}
& \textbf{8.71}
& \textbf{0.96}
& \textbf{1.10}
& \textbf{3.95}
& \textbf{3.59}
& \textbf{3.79} \\

\bottomrule
\end{tabularx}

\par
\endgroup

\end{strip}

\subsection{Ablation Study: Contribution of Fidelity-Specific QoR Modeling}
This ablation study aims to investigate the individual and joint 
contributions of lower-fidelity QoR modeling to PIMP QoR prediction 
within the proposed MFL framework. In particular, we consider 
MFL-E2E ($G_{\text{hw}}$), which exhibits the greatest improvement 
from MFL among the evaluated models relying on a single CDFG 
representation. Following the overall architecture illustrated in 
Fig.~4 of the main manuscript, we evaluate four scenarios with 
different combinations of graph-derived features and predicted 
lower-fidelity QoR vectors, including a baseline scenario that 
relies solely on the CDFG representation without incorporating 
lower-fidelity QoR predictions. These scenarios are defined as follows:

These scenarios allow us to assess the individual and joint 
contributions of lower-fidelity QoR predictions and investigate 
whether their integration provides complementary information for 
PIMP QoR prediction. The results of this ablation study are reported 
in Table~\ref{Table_Ablation_Fidelity}. For ease of comparison, 
the results of Scenarios 1 and 4, corresponding to the CDFG-only 
baseline and the complete MFL-E2E ($G_{\text{hw}}$) model, are 
reproduced from Tables~I and II of the main manuscript, respectively.

Compared with the CDFG-only baseline, Scenarios 2 and 3 reduce 
the overall average MAPE by 5.53\% and 6.68\%, respectively, 
demonstrating the individual contributions of HLS and PSYN QoR 
modeling to PIMP QoR prediction. The hierarchical integration adopted in Scenario 4 
enables PSYN QoR modeling to benefit from predicted HLS QoR 
features by exploiting cross-stage relationships, ultimately improving PIMP QoR 
prediction accuracy across all seven metrics.

\subsection{Node Feature Encoding}
\label{sec_node_feature_encoding}
we utilize three different node encoders for 
each CDFG representation ($G_{\text{sw}}$ and $G_{\text{hw}}$): 
(i) categorical embedding, (ii) linear projection, and 
(iii) linear projection with MLP-based adaptive feature weighting. 
The results reported in the main manuscript correspond to the 
best-performing encoder selected for each CDFG representation.

Let $\boldsymbol{x}_v \in \mathbb{R}^{d_{\text{in}}}$ denote 
the input feature vector of node $v$, where $d_{\text{in}}$ 
is the input feature dimension. Each encoder maps 
$\boldsymbol{x}_v$ into an initial node representation 
$\boldsymbol{h}_v^{(0)} \in \mathbb{R}^{d_{\text{emb}}}$, 
where $d_{\text{emb}}$ denotes the node embedding dimension.

\subsubsection{Categorical Embedding Encoder}

This encoder independently maps each categorical node feature 
into a continuous latent representation using a dedicated 
learnable embedding table. Let $C_i$ denote the cardinality 
of the $i$-th categorical feature and 
$\boldsymbol{E}_i \in 
\mathbb{R}^{C_i \times d_{\text{emb}}}$ 
denote its corresponding embedding matrix. The initial node 
representation is obtained by summing the individual feature 
embeddings as follows:

\begin{equation}
\boldsymbol{h}_v^{(0)} =
\sum_{i=1}^{d_{\text{in}}}
\boldsymbol{E}_i[x_{v,i}],
\label{eq_categorical_encoder}
\end{equation}

\noindent where $x_{v,i}$ denotes the categorical index of 
the $i$-th feature of node $v$. This approach enables the model 
to learn feature-specific representations without imposing 
an artificial ordinal relationship among categorical values.

\subsubsection{Linear Projection Encoder}

The linear projection encoder directly maps the input node 
features into the latent embedding space through a learnable 
affine transformation:

\begin{equation}
\boldsymbol{h}_v^{(0)} =
\boldsymbol{W}_{\text{enc}}\boldsymbol{x}_v
+ \boldsymbol{b}_{\text{enc}},
\label{eq_linear_encoder}
\end{equation}

\noindent where 
$\boldsymbol{W}_{\text{enc}} \in 
\mathbb{R}^{d_{\text{emb}} \times d_{\text{in}}}$ 
and $\boldsymbol{b}_{\text{enc}} \in 
\mathbb{R}^{d_{\text{emb}}}$ 
are learnable weights and biases, respectively. This encoder 
provides a computationally lightweight mechanism for jointly 
projecting input node features into a common latent space.

\subsubsection{MLP-Based Adaptive Feature Weighting Encoder}
Inspired by learnable feature masking mechanisms, 
this encoder incorporates an MLP-based adaptive feature weighting 
module before linear projection. Unlike the conventional linear 
encoder, this approach enables the model to dynamically adjust 
the contribution of individual input features based on the 
feature vector of each node.

The feature weighting vector 
$\boldsymbol{m}_v \in \mathbb{R}^{d_{\text{in}}}$ 
is computed as

\begin{equation}
\boldsymbol{m}_v =
\phi\left(
\boldsymbol{W}_2
\sigma\left(
\boldsymbol{W}_1\boldsymbol{x}_v+\boldsymbol{b}_1
\right)
+\boldsymbol{b}_2
\right),
\label{eq_feature_weighting}
\end{equation}

\noindent where 
$\boldsymbol{W}_1 \in 
\mathbb{R}^{d_{\text{hid}} \times d_{\text{in}}}$,
$\boldsymbol{W}_2 \in 
\mathbb{R}^{d_{\text{in}} \times d_{\text{hid}}}$,
and $\boldsymbol{b}_1$ and $\boldsymbol{b}_2$ are learnable 
parameters. Here, $d_{\text{hid}}$ denotes the hidden dimension 
of the feature weighting MLP, $\sigma(\cdot)$ denotes the ReLU 
activation function, and $\phi(\cdot)$ denotes the output 
activation function.

\begin{figure}[!t]
    \centering
    \includegraphics[width=\columnwidth]{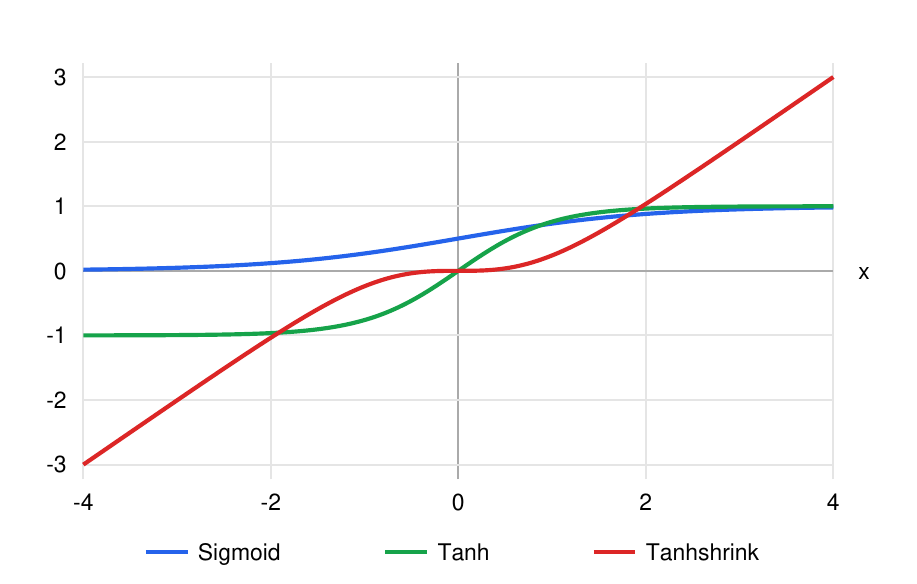}
    \caption{Comparison of activation functions considered for 
    MLP-based adaptive feature weighting.}
    \label{fig_feature_weighting_activations}
\end{figure}

The input features are subsequently reweighted through 
element-wise multiplication:

\begin{equation}
\widetilde{\boldsymbol{x}}_v =
\boldsymbol{x}_v \odot \boldsymbol{m}_v,
\label{eq_feature_reweighting}
\end{equation}

\noindent where $\odot$ denotes the Hadamard product. The 
reweighted feature vector is then projected into the latent 
embedding space as

\begin{equation}
\boldsymbol{h}_v^{(0)} =
\boldsymbol{W}_{\text{enc}}
\widetilde{\boldsymbol{x}}_v
+\boldsymbol{b}_{\text{enc}}.
\label{eq_feature_weighting_encoder}
\end{equation}

The hidden dimension $d_{\text{hid}}$ and the output activation 
function $\phi(\cdot)$ are treated as tunable hyperparameters. 
Specifically, we consider Sigmoid, Tanh, and Tanhshrink 
activation functions, enabling different feature weighting 
behaviors. While Sigmoid restricts feature weights to $(0,1)$, 
Tanh allows signed feature weights within $(-1,1)$, and 
Tanhshrink enables unrestricted signed feature weighting, 
allowing both feature attenuation and amplification. These 
alternatives provide different degrees of flexibility in 
learning node-dependent feature importance.

Figure~\ref{fig_feature_weighting_activations} illustrates the 
comparison of the three activation functions considered for 
adaptive feature weighting, highlighting their distinct output 
ranges and feature weighting behaviors. While Sigmoid and Tanh 
provide bounded feature weights, Tanhshrink enables unbounded 
signed feature weighting, allowing both feature attenuation 
and amplification.

\section{Source Code and Dataset Availability}
\label{sec_source_code}

The complete source code of the proposed MFL-HLS framework, 
along with the MFL-HLS dataset, model architectures, training 
and fine-tuning procedures, DSE algorithms, and evaluation 
scripts, is publicly available at:

\begin{center}
\url{https://github.com/pouya-taghipour/MF-HLS}
\end{center}
The framework is implemented in Python using PyTorch and 
PyTorch Geometric (PyG). All required Python libraries and 
their corresponding versions are specified in the 
\texttt{requirements.txt} file provided in the repository. 
The software dependencies used in our experimental 
environment are listed below:

\begin{verbatim}
torch==2.7.1
torch_geometric==2.7.0
torch_scatter==2.1.2+pt27cu126
torchmetrics==1.0.3
dgl==0.9.0
matplotlib==3.3.4
numpy==2.4.4
pandas==1.5.2
psutil==5.9.0
pynvml==11.5.0
scikit_learn==1.0.2
seaborn==0.13.2
termcolor==3.3.0
colorama==0.4.6
tqdm==4.64.1
\end{verbatim}

The required dependencies can be installed using the 
following command:

\begin{verbatim}
pip install -r requirements.txt
\end{verbatim}

Further information regarding the framework implementation, 
dataset organization, model configurations, hyperparameter 
settings, and instructions for reproducing the experimental 
results is provided in the GitHub repository.

\end{document}